\documentclass[11pt]{article}

\usepackage{fullpage}

\usepackage[utf8]{inputenc}
\usepackage[T1]{fontenc}
\usepackage{url}
\usepackage{booktabs}
\usepackage{amsfonts}
\usepackage{nicefrac}
\usepackage{microtype}
\usepackage{xcolor}
\usepackage{tabularx}
\newcolumntype{C}{>{\centering\arraybackslash}X}
\makeatletter
\newcommand{\setword}[2]{\phantomsection#1\def\@currentlabel{\unexpanded{#1}}\label{#2}}
\makeatother
\usepackage{enumerate}

\usepackage{times}
\usepackage{tikz}
\usepackage{mathtools}
\usepackage{amsthm}
\usepackage{amssymb}
\usepackage{bbm}
\usepackage{verbatim}
\usepackage{xspace}
\usepackage{todonotes}
\usepackage{amsfonts,mathrsfs,color}
\usepackage{xcolor}
\usepackage{graphicx}
\usepackage{booktabs}
\usepackage{nicefrac}
\usepackage{mdframed}
\usepackage{contour}
\contourlength{0.1pt}
\contournumber{10}

\usepackage[
  backend=biber,
  style=alphabetic,
  maxbibnames=10,
  maxalphanames=3,
  minalphanames=3,
  natbib=true,
  url=false,
  doi=false]{biblatex}
\bibliography{references}

\usepackage{multirow}
\usepackage[ruled,linesnumbered,noend]{algorithm2e}
\SetKwComment{Comment}{/* }{ */}
\SetKwProg{Fn}{function}
\SetAlFnt{\relax}
\SetAlCapFnt{\relax}
\SetAlCapNameFnt{\relax}
\SetAlCapHSkip{0pt}
\usepackage{tikz}
\usepackage{xcolor}
\usepackage{multicol}

\newcommand{\declarecolor}[2]{\definecolor{#1}{RGB}{#2}\expandafter\newcommand\csname #1\endcsname[1]{\textcolor{#1}{##1}}}
\declarecolor{White}{255, 255, 255}
\declarecolor{Black}{0, 0, 0}
\declarecolor{Maroon}{128, 0, 0}
\declarecolor{Coral}{255, 127, 80}
\declarecolor{Red}{182, 21, 21}
\declarecolor{LimeGreen}{50, 205, 50}
\declarecolor{DarkGreen}{0, 80, 0}
\declarecolor{Purple}{146, 42, 158}
\declarecolor{Navy}{0, 0, 128}
\declarecolor{LightBlue}{84, 101, 202}
\usepackage{hyperref}
\hypersetup{
    colorlinks,
    citecolor=DarkGreen,
    linkcolor=LightBlue}
\usepackage[noabbrev, capitalise, nameinlink]{cleveref}

\usepackage{enumerate}

\newtheorem{definition}{Definition}
\newtheorem{theorem}{Theorem}
\newtheorem*{theorem*}{Theorem}
\newtheorem{lemma}{Lemma}
\newtheorem{fact}{Fact}
\newtheorem{corollary}{Corollary}
\newtheorem{example}{Example}

\newtheorem{proposition}{Proposition}

\usepackage{pifont}

\DeclareMathOperator*{\argmin}{argmin}
\DeclareMathOperator*{\argmax}{argmax}

\def\+#1{\mathcal{#1}}
\def\-#1{\mathbb{#1}}

\newcommand{\AutoAdjust}[3]{{\mathchoice{ \left #1 #2  \right #3}{#1 #2 #3}{#1 #2 #3}{#1 #2 #3}}}

\newcommand{\InNorms}[1]{\AutoAdjust{\|}{#1}{\|}}
\renewcommand{\part}[2]{\frac{\partial #1}{\partial #2}}

\newcommand{\R}{\mathbbm{R}}

\newcommand{\KL}{\mathrm{KL}}

\newcommand{\boldzero}{\boldsymbol{0}}

\newcommand{\ind}{\mathbbm{1}}

\newcommand{\bbe}{\mathbf{e}}

\newcommand{\bbg}{\mathbf{g}}
\newcommand{\bbp}{\mathbf{p}}
\newcommand{\bbq}{\mathbf{q}}
\newcommand{\bbx}{\mathbf{x}}
\newcommand{\bby}{\mathbf{y}}

\newcommand{\bbv}{\mathbf{v}}
\newcommand{\bbr}{\mathbf{r}}
\newcommand{\bbw}{\mathbf{w}}
\newcommand{\bbz}{\mathbf{z}}

\foreach \x in {A,...,Z}{\expandafter\xdef\csname m\x\endcsname{\noexpand\mathbf{\x}}}
\foreach \x in {a,...,t,v,w,x,y,z}{\expandafter\xdef\csname m\x\endcsname{\noexpand\mathbf{\x}}}

\usepackage{xcolor}

\title{Unifying Fisher Market Equilibria and Lindahl Equilibria through Joint Production\thanks{The research reported in this paper was completed when GPT-5.6 was still the latest model available to us. Subsequent revisions have focused on improving the exposition, with assistance from GPT-6 and GPT-6.3. The authors take full responsibility for the content of the paper.}}
\date{}
\author{
Yixin Tao\thanks{ITCS, Key Laboratory of Interdisciplinary Research of Computation and Economics, Shanghai University of Finance and Economics. Email: \texttt{taoyixin@mail.shufe.edu.cn}} \\
\and Yidan Xing\thanks{Shanghai Jiao Tong University. Email: \texttt{katexing@sjtu.edu.cn}}\\
\and
Weiqiang Zheng\thanks{Yale University. Email: \texttt{weiqiang.zheng@yale.edu}}
}

\begin{document}
\begin{titlepage}
\maketitle
\begin{abstract}
We study market equilibrium in mixed-good markets that contain both private goods and public goods. While Tao and Zheng (STOC 2026) established a duality between Fisher market equilibrium for private goods and Lindahl equilibrium for public goods, they left open the mixed-good setting.

In this work, we propose Fisher-Lindahl equilibrium for mixed-good markets that unifies both Fisher market equilibrium and Lindahl equilibrium. By introducing general convex production costs, we can reduce a mixed-good market to either a pure private-good market or a pure public-good market. We then study the characterization, computation, and market dynamics for equilibrium in markets with general production, which are largely open even in pure-good settings.

We extend the Eisenberg–Gale convex program to pure-good markets with convex production costs, and then to mixed-good markets using our reductions. For concave homogeneous utilities, our convex formulation characterizes all equilibrium allocations. We also show that every equilibrium allocation lies in a generalization of the core that accounts for producer profit.

We extend proportional response dynamics (PRD) to markets with convex production costs that converge to Fisher-Lindahl equilibrium under both CES utilities and gross substitutes utilities. We analyze the convergence rate of PRD through a generalized Shmyrev program.

Finally, we characterize equilibrium allocations in markets with both goods and chores. We show that even with two buyers and linear utilities, joint production can rule out the existence of the equilibrium.
\end{abstract}
\end{titlepage}
\pagebreak
\setcounter{tocdepth}{1}
{\small
\tableofcontents
}
\pagebreak
\section{Introduction}
\label{sec:introduction}
Market equilibrium is a fundamental research area at the intersection of theoretical computer science and economics. In the most basic model, we have a set of $N$ buyers and $M$ goods. Each buyer has a budget $B_i$ and a utility function $u_i$. A market equilibrium is a price system under which supply meets demand through agents' decentralized optimization.

A classic notion of market equilibrium is the \emph{Fisher market equilibrium} for the allocation of private goods~\citep{fisher1892mathematical}. The Fisher market equilibrium assumes a unit supply of each private good, and aims to find common prices $\mp$ and personalized allocations $\{\mx_i\}$ such that (1) for every buyer $i$, the allocation $\mx_i$ maximizes their utility subject to the price $\mp$ and the budget constraint $B_i$; (2) the market clears, \emph{i.e.,} every good is fully allocated. The Fisher market equilibrium has numerous applications in the fair allocation of goods, data markets, etc. Moreover, we have a fairly complete understanding of Fisher market equilibrium, thanks to a long line of work settling its existence, computation, and distributed dynamics of the Fisher market equilibrium (see \Cref{sec:related-work} for a detailed review).

Another classic notion is the \emph{Lindahl equilibrium} for allocating public goods~\citep{lindahl1919just, foley1970lindahl}. Here, public goods are \emph{non-rival} and can be seen as public projects (\emph{e.g.,} hospitals and public education). The Lindahl equilibrium provides a solution in which every buyer agrees on a single public allocation. More formally, the Lindahl equilibrium aims to find a common allocation $\mx$ (\emph{e.g.,} how much fund should go to each public projects) and personalized prices (taxes) $\{\mp_i\}$ so that (1) every buyer $i$ is satisfied with the allocation $\mx$ under their personalized price $\mp_i$, \emph{i.e.,} $\mx$ maximizes their utility under price $\mp_i$ and the budget constraint $B_i$; (2) the allocation $\mx$ maximizes the profit of a public-good producer with unit production costs: $\mx \in \argmax_{\mx \in \-R^m_{+}} \{\sum_i \mp_i^\top \mx - \InNorms{\mx}_1\}$. A notable property of Lindahl equilibrium is that the equilibrium allocation always lies in the \emph{core}~\citep{foley1970lindahl}, so that no coalition of agents can deviate and achieve higher utility. Due to its desirable properties, the Lindahl equilibrium has many applications in the fair allocation of goods and has received extensive attention in core-stable committee selection. Compared with the Fisher market equilibrium, the Lindahl equilibrium has been studied far less, yet recent work has made significant advances in our understanding of it~\citep{fain2016core,kroer2026computing, tao2025fisher}. In particular, the very recent work by~\citet{tao2025fisher} presents a unified duality framework for Fisher market equilibrium and Lindahl equilibrium. They show that under mild assumptions on the utility functions, every public goods market can be converted to a \emph{dual} private goods Fisher market with dual utilities, and there is a one-to-one duality correspondence between the Lindahl equilibria and the Fisher market equilibria. Their duality characterization enables one to transform results on the existence, computation, and distributed dynamics from the Fisher setting to the Lindahl setting.

However, we argue that our understanding of the relationship between the Fisher market equilibrium and the Lindahl equilibrium remains incomplete and restricted to special cases.
\begin{itemize}
    \item[1.] \emph{General convex production costs.} Fisher market equilibrium and the Lindahl equilibrium mentioned above implicitly assume specific production cost functions. In the Fisher market equilibrium, it is often assumed that each good has a unit supply. This corresponds to the special case where the production cost is the convex feasible region function: the cost of producing goods $\mx$ is $G(\mx) = 0$ if $\mx \in [0,1]^M$ and  $G(\mx) = +\infty$ otherwise. In the Lindahl equilibrium, it is assumed that every public good has unit cost, \emph{i.e.,} $G(\mx) = \InNorms{\mx}_1$. However, in many applications, the production cost is a more general convex function. As another motivation, general production costs also capture many models studied in the literature, such as Fisher markets with \emph{quasi-linear buyers}: while in the standard model the budget has no value to the buyer, in the quasi-linear case, each buyer's utility is the sum of the value derived from the allocation and the remaining budget. We show that the Fisher market with quasi-linear buyers could be modeled as a standard Fisher market with a convex production cost function (see \cref{prop:numeraire-augmentation}). For the Fisher market equilibrium, a few studies examine special cases such as homogeneous production costs and convex feasible regions. For the Lindahl equilibrium, most studies focus on the unit cost case. The market equilibrium setting with general convex production cost functions is largely open in both the private-goods and public-goods settings.

    \item[2.] \emph{Mixed-good market.} We note that both the Fisher market equilibrium and the Lindahl equilibrium work for economies with \emph{pure} private goods or public goods. In the real world, however, the economy is often \emph{mixed}, containing both private and public goods. For example, urban transportation consists of both private and public modes. Every person allocates their budget both for purchasing private transportation (\emph{e.g.,} cars and bicycles) and supplying public transportation (\emph{e.g.,} buses and subways) via taxation. In fact, the original model of \citep{foley1970lindahl} includes both public and private goods and is more general than the pure private- or pure public-goods case. However, our understanding of the mixed-good market is very limited. \citet{tao2025fisher} explicitly asks: \emph{``whether such a mixed economy can be reduced to an equivalent private-goods-only (Fisher) market is an interesting question."}
\end{itemize}

Motivated by the limitations of existing works, we are interested in the following question:
\begin{quote}
    \emph{Can we characterize and compute equilibrium in a market with both private and public goods and a general production cost?}
\end{quote}

In this work, we address this question through a unified framework for market equilibrium with both private goods and public goods and a general convex production cost function. In what follows, we first introduce the notion of mixed-good markets with general production costs and the \emph{Fisher-Lindahl equilibrium}\footnote{As we mentioned, \citet{foley1970lindahl} studied market with both private and public goods and called the equilibrium simply Lindahl equilibrium. However, usually Lindahl equilibrium only refers to the pure public-good setting. We choose the name Fisher-Lindahl equilibrium to emphasize that we study markets with both private and public goods.}, a generalization of both the Fisher market equilibrium and the Lindahl equilibrium.

\paragraph{Mixed-good markets and mixed Fisher-Lindahl equilibrium}

We formalize this problem as a mixed Fisher--Lindahl economy with production.  There are \(N\) buyers, \(M\) private goods, and \(K\) public goods.  Buyer \(i\), with budget \(B_i>0\), receives a private bundle \(\bbx_i\in\mathbb{R}^M_+\) and consumes the common public bundle \(\bby\in\mathbb{R}^K_+\).  Buyer \(i\)'s utility is \(u_i(\bbx_i,\bby)\).  The defining feature is that buyers evaluate both their own rival bundles and the common public bundle, while the producer produces them jointly.

A Fisher--Lindahl equilibrium consists of an allocation \(((\bbx_i)_i,\bby)\), a common private-good price \(\bbp\), and personalized public-good prices \((\bbq_i)_i\). The price \(\bbp\) is common because private goods are rival as in the Fisher market setting; the prices \((\bbq_i)_i\) are personalized since public goods are non-rival as in the pure Lindahl equilibrium setting. An equilibrium satisfies the following two conditions that ensure supply meets demand.

On the consumer side, we require for each buyer $i$, the allocation $(\mx_i, \my)$ is the utility-maximizing bundle under budget $B_i$. More specifically, for each $i \in N$
\begin{equation}
    (\bbx_i,\bby)\in
    \arg\max_{\bbx_i',\bby'\ge 0}
    \left\{
        u_i(\bbx_i',\bby'):
        \langle \bbp,\bbx_i'\rangle+\langle \bbq_i,\bby'\rangle\le B_i
    \right\}.
    \label{eq:intro-buyer}
\end{equation}

On the producer side, we assume a general production function, represented by a convex cost function \(G:\mathbb{R}^M_+\times\mathbb{R}^K_+\to\mathbb{R}\cup\{+\infty\}\).  We write \(\bar{\bbx}:=\sum_{i=1}^N \bbx_i\) for aggregate private production and \(\bar{\bbq}:=\sum_{i=1}^N \bbq_i\) for the aggregate public-good price received by the producer. The value \(G(\bar{\bbx},\bby)\) is the cost of producing the aggregate private output \(\bar{\bbx}\) and the public bundle \(\bby\); the value \(+\infty\) excludes technologically infeasible plans. This formulation generalizes both the unit-supply Fisher markets and unit-cost public-project models.  It allows the cost of private-good output to depend on public-good output, and conversely.  It can represent shared inputs, capacity constraints, joint production, nonseparable costs, and feasibility restrictions.  In the transportation example, \(G\) captures the interaction among road capacity, public transit capacity, land use, and operating constraints. Equilibrium requires $(\bar{\bbx}, \bby)$ is the production plan that maximizes the producer's profit given the prices $(\mp, \bar{\mq})$ and the production cost function $G$:
\begin{equation}
    (\bar{\bbx},\bby)\in
    \arg\max_{\bar{\bbx}',\bby'\ge 0}
    \left\{
        \langle \bbp,\bar{\bbx}'\rangle+\langle \bar{\bbq},\bby'\rangle-G(\bar{\bbx}',\bby')
    \right\}.
    \label{eq:intro-producer}
\end{equation}
An allocation $((\mx_i)_i, \my)$ and prices $(\mp, (\mq_i)_i)$ is a Fisher-Lindahl equilibrium if and and if they satisfy both \eqref{eq:intro-buyer} and \eqref{eq:intro-producer}

We illustrate the Fisher-Lindahl equilibrium using the following example consisting of one private good and one public good and a joint production constraint.
\begin{example}[One private good and one public good]\label{ex:intro-mixed}
\normalfont
There are two buyers each with a budget of \$6, one private good, and one public good.
The producer can supply at most $4$ units in total, at a cost of \$1 per unit of either good. Equivalently, the production cost is $G(x, y) = x+ y$ if $x \ge 0, y \ge 0,  x + y \le 4$; $G(x, y) = + \infty$ otherwise. Let \(x_i\) be buyer~\(i\)'s share of the private good and \(y\) the quantity of the public good that both buyers consume. Their utilities are \(u_1(x_1,y)=3x_1+y\) and \(u_2(x_2, y)=y\).

It is not hard to verify that the allocation $(x_1, x_2, y) = (1, 0, 3)$ with prices $(p, q_1, q_2) = (3, 1, 2)$ is an equilibrium.
The three public units bring the producer \(3\times(\$1+\$2)=\$9\), and the private unit brings in another \$3. Each unit of either good yields a profit of \$2. The allocation \((x_1,x_2,y)=(1,0,3)\) uses all four units of capacity and hence maximizes profit at these prices. It also gives both buyers an optimal bundle.
\end{example}

\subsection{Our Results}
We address the characterization and computation of Fisher-Lindahl equilibrium in markets with both private goods and public goods. Our results are as follows with a more detailed overview in later sections.
\begin{itemize}
    \item \textbf{Reductions to Fisher and Lindahl markets (\Cref{sec:reductions}).}
    We first show that we can always reduce a mixed-good market to a market with only private goods (\Cref{thm:privatization-equivalence}) or only public goods (\Cref{thm:publicization-equivalence}) while preserving all equilibrium allocations. Theorem~1 thus answers the question of Tao and Zheng~\cite{tao2025fisher} if we allow general convex production costs in the Fisher market.

    In fact, Foley~\cite{foley1970lindahl} already used a similar reduction to prove the existence of a Lindahl equilibrium in an economy with endowments. Following Foley, we introduce a private copy of each public good for each buyer and require the producer to supply all copies of the same good in equal quantities. In our setting with fixed budgets, we incorporate this constraint into the production cost function. As a result, even if each public good has unit cost, we cannot directly apply existing results for Fisher markets with unit supply.  We remark that the work of \citet{tao2025fisher} presents a duality-based reduction between Fisher and Lindahl equilibrium that circumvents this difficulty. However, their reduction only works for pure-good market.

    \item \textbf{Equilibrium with convex production costs (\Cref{sec:convex production}).}
    Equipped with the reductions, we propose a convex program characterization of Fisher-Lindahl equilibrium. Specifically, for homogeneous utilities, we extend the Eisenberg-Gale program~\citep{eisenberg1959consensus, eisenberg1961aggregation} and provide a convex program whose solutions characterize all the Fisher-Lindahl equilibrium allocations. We then study the core stability of Fisher-Lindahl equilibrium, generalizing results in the pure-good markets.

    To compute Fisher-Lindahl equilibrium, we generalize the proportional response dynamics (PRD) to markets with general convex production costs. We analyze the convergence of PRD by extending the Shmyrev program~\citep{shmyrev2009algorithm} to mixed markets with general convex production costs and prove $O(1/T)$ convergence rate for CES utilities. We also show the convergence of PRD under gross substitutes utilities.

    \item \textbf{Markets with goods and chores (\Cref{sec:chores}).}
    Finally, we extend our model to markets with both goods and chores. The same public activity may be a good for one buyer and a chore for another. In equilibrium, one buyer may therefore pay for the very activity that the other is paid to accept.

For fixed supplies of divisible private items, \citet{bogomolnaia2017competitive} show that a competitive equilibrium with equal incomes always exists when utilities are continuous, concave, and homogeneous of degree one. The common income may be positive, zero, or negative. We show that this existence result does not extend to mixed-good markets with convex production costs. In fact, we construct an instance in which no equilibrium exists for any of the three income signs.

We then characterize Fisher--Lindahl equilibrium allocations for each income sign. For positive incomes, we give a sufficient condition for equilibrium existence and characterize all equilibrium allocations by an extension of our Eisenberg--Gale program. For zero incomes, we give necessary and sufficient conditions for prices to support a given allocation. For negative incomes, we derive a nonconvex analogue of the Eisenberg--Gale program whose first-order support conditions characterize all equilibrium allocations.
\end{itemize}

\subsubsection{Reduction from a mixed-good market to a private-good/public-good market}\label{sec:reductions}
We answer the question of~\citet{tao2025fisher} by reducing a mixed market to a Fisher market. We also give a reduction to a Lindahl market. We adopt the assumptions of~\cref{sec:model}. In particular, prices are nonnegative and utilities are continuous, concave, nonnegative, nondecreasing and locally nonsatiated.

\begin{theorem*}[Two reductions, informal]
A mixed market can be reduced to either a Fisher market or a Lindahl market while preserving convex production costs and equilibrium allocations.
\end{theorem*}

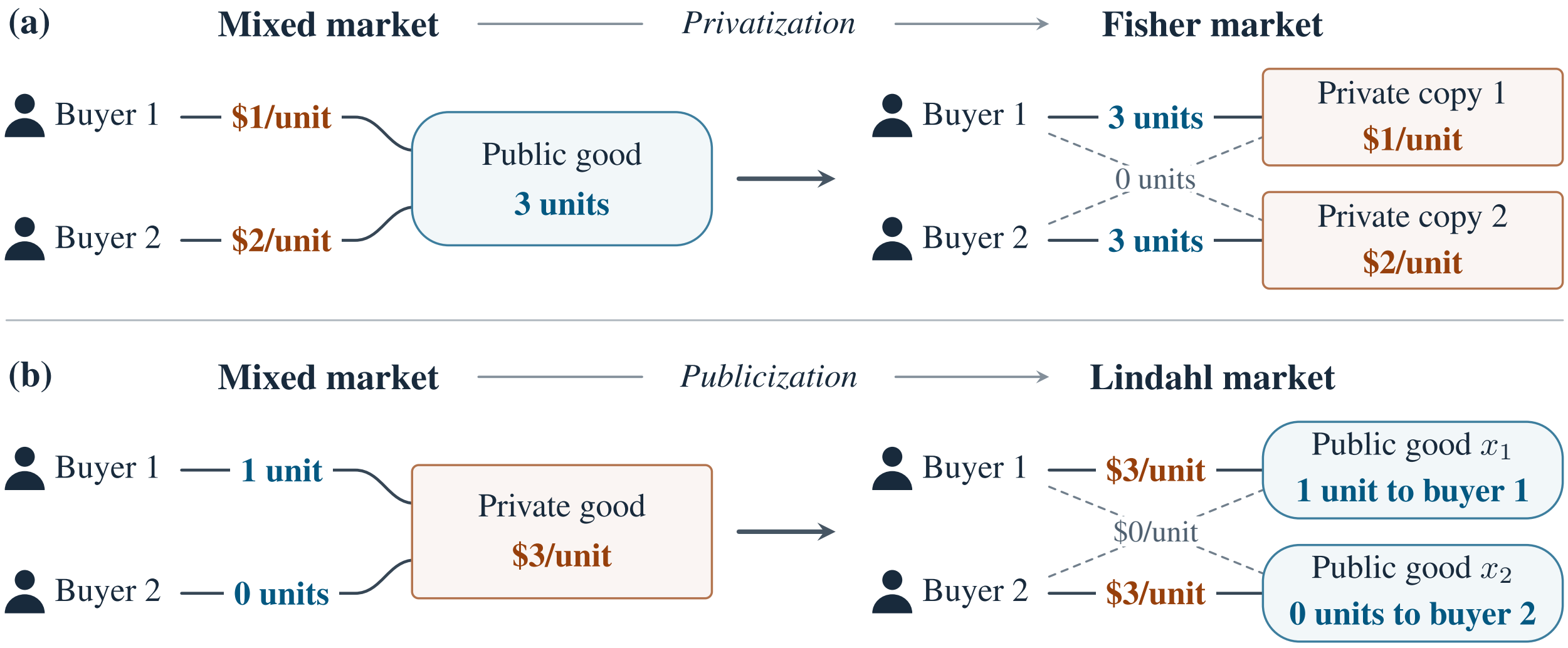
\begin{figure}[!t]
\centering
\begingroup
\definecolor{flInk}{RGB}{24,42,60}\ignorespaces
\definecolor{flGray}{RGB}{78,95,111}\ignorespaces
\definecolor{flPrice}{RGB}{151,64,12}\ignorespaces
\definecolor{flQty}{RGB}{3,88,129}\ignorespaces
\begin{tikzpicture}[
  x={\dimexpr\linewidth/469\relax},y=-1pt,
  every node/.style={inner sep=0pt,outer sep=0pt,text=flInk,font=\small},
  head/.style={font=\normalsize\bfseries},
  pub/.style={draw=flQty!77,fill=flQty!5,rounded corners=11pt,line width=.65pt,align=center,minimum width=90pt,minimum height=29pt},
  pri/.style={draw=flPrice!73,fill=flPrice!5,rounded corners=2pt,line width=.65pt,align=center,minimum width=90pt,minimum height=29pt},
  line/.style={line width=.88pt,draw=flInk!87},
  zero/.style={fill=white,inner xsep=1.8pt,inner ysep=.8pt,text=flGray,font=\footnotesize},
  crosszero/.style={dash pattern=on 2pt off 2pt,draw=flGray!80,line width=.62pt},
  edgeprice/.style={fill=white,text=flPrice,font=\small\bfseries,inner xsep=3pt,inner ysep=1pt},
  edgeqty/.style={fill=white,text=flQty,font=\small\bfseries,inner xsep=3pt,inner ysep=1pt},
  line join=round,line cap=round,>=stealth
]
\newcommand{\flBuyer}[3]{\begin{scope}[shift={(#1,#2)}]
   \fill[flInk] (6,-4) circle[radius=3pt];
   \fill[flInk] (0,6) arc[start angle=180,end angle=0,x radius=6pt,y radius=5.7pt] -- cycle;
   \node[anchor=west] at (15,0) {Buyer #3};
 \end{scope}}
\newcommand{\flBase}[3]{
 \node[head,anchor=west] at (1,6) {(#1)};
 \node[head] at (97,6) {Mixed market};
 \node[head] at (362,6) {#3 market};
 \node[font=\small\itshape] at (229,6) {#2};
 \draw[flGray!70,->,line width=.7pt] (142,6)--(191,6) (267,6)--(313,6);
 \flBuyer{0}{34}{1}\flBuyer{0}{71}{2}
 \flBuyer{260}{34}{1}\flBuyer{260}{71}{2}
 \draw[line] (53,34)--(105,34) to[out=0,in=180] (123,44);
 \draw[line] (53,71)--(105,71) to[out=0,in=180] (123,61);
 \draw[flInk!80,->,line width=1.35pt] (220,52.5)--(249,52.5);
 \draw[line] (313,34)--(377,34) (313,71)--(377,71);
 \draw[crosszero] (313,39)--(377,65) (313,66)--(377,40);
}
\flBase{a}{Privatization}{Fisher}
\node[pub,minimum height=40pt] at (167,52.5) {Public good\\[3pt]\textcolor{flQty}{\textbf{3 units}}};
\node[edgeprice] at (83,34) {\$1/unit};
\node[edgeprice] at (83,71) {\$2/unit};
\node[pri] at (422,34) {Private copy 1\\[2pt]\textcolor{flPrice}{\textbf{\$1/unit}}};
\node[pri] at (422,71) {Private copy 2\\[2pt]\textcolor{flPrice}{\textbf{\$2/unit}}};
\node[edgeqty] at (345,34) {3 units};
\node[edgeqty] at (345,71) {3 units};
\node[zero] at (345,52.5) {0 units};
\draw[flGray!45,line width=.55pt] (0.5,95)--(467,95);
\begin{scope}[shift={(0,106)}]
 \flBase{b}{Publicization}{Lindahl}
 \node[pri,minimum height=40pt] at (167,52.5) {Private good\\[3pt]\textcolor{flPrice}{\textbf{\$3/unit}}};
 \node[edgeqty] at (83,34) {1 unit};
 \node[edgeqty] at (83,71) {0 units};
 \node[pub] at (422,34) {Public good \(x_1\)\\[2pt]\textcolor{flQty}{\textbf{1 unit to buyer 1}}};
 \node[pub] at (422,71) {Public good \(x_2\)\\[2pt]\textcolor{flQty}{\textbf{0 units to buyer 2}}};
 \node[edgeprice] at (345,34) {\$3/unit};
 \node[edgeprice] at (345,71) {\$3/unit};
\node[zero] at (345,52.5) {\$0/unit};
\end{scope}
\end{tikzpicture}\endgroup\par
\setlength{\abovecaptionskip}{2pt}
\small
\caption{The two reductions in~\cref{ex:intro-mixed}. Boxes show common prices or quantities. Each pair of copies costs \$1 to produce. Dashed lines indicate zero purchases in (a) and zero prices in (b).}
\label{fig:intro-reductions}
\end{figure}

\noindent\textbf{From a mixed market to a Fisher market.}\quad
In~\cref{ex:intro-mixed}, buyer~2 pays twice as much per public unit as buyer~1. How can a Fisher market reproduce these personalized payments when both buyers face a common price list? Following~\citet{foley1970lindahl}, we introduce two private copies of the public good, one for each buyer: buyer~\(i\)'s utility depends on their holdings of copy~\(i\) in exactly the same way it originally depended on~\(y\), and does not depend on the other copy. Both buyers may purchase either copy at the posted prices, \$1 for copy~1 and \$2 for copy~2 (\cref{fig:intro-reductions}(a)), yet buyer~2 has no use for the cheaper copy~1.

On the supply side, because public output is shared, the producer must supply the copies in equal quantities (in pairs in this two-buyer example). In general, we assign infinite cost to unequal supplies of the copies of a given public good and apply the original cost function whenever all copies are supplied equally. Restricting the cost function to this linear subspace preserves convexity.

We call this reduction \emph{privatization}: for each public good~\(k\), buyer~\(i\)'s copy carries the personalized price~\(q_{ik}\). Because unequal supplies incur infinite cost, any finite-cost plan supplies every copy of good~\(k\) in a common quantity~\(y_k\). Doing so matches the cost of~\(y_k\) public units while earning~\(\sum_{i = 1}^{N} q_{ik}\) per unit, yielding the same profit as in the mixed market (\cref{thm:privatization-equivalence}).

Privatization also allows us to apply our existence theorem for Fisher markets (\cref{thm:fisher-production-existence}) directly to mixed markets. Consequently, under the assumptions of~\cref{sec:model}, a mixed equilibrium exists even when utilities are not homogeneous.

\par\ifdefined\Needspace\Needspace{10\baselineskip}\fi
\noindent\textbf{From a mixed market to a Lindahl market.}\quad
In~\cref{ex:intro-mixed}, buyer~1 receives the entire private unit while buyer~2 receives none. How can a Lindahl market reproduce this allocation when both buyers must agree on every quantity? The public decision becomes \emph{who gets how much}: letting~\(x_1\) and~\(x_2\) denote the private shares assigned to buyers~1 and~2, we treat each buyer's share as a separate public good. Both buyers choose the entire vector~\((x_1, x_2, y)\), though only buyer~\(i\) consumes~\(x_i\), while the producer supplies~\(x_1 + x_2\) private units and~\(y\) public units at cost~\(G(x_1 + x_2, y)\). We call this reduction \emph{publicization}.

In~\cref{fig:intro-reductions}(b), each buyer pays \$3 per unit of their own share and zero for the other's, while still paying \$1 and \$2, respectively, per unit of the original public good. Buyer~2 wants~\(x_2 = 0\) and~\(y = 3\), and agreeing to~\(x_1 = 1\) affects neither their utility nor their bill; likewise, buyer~1 agrees to~\(x_2 = 0\). The producer still earns \$3 per private unit regardless of the recipient.

A Lindahl equilibrium, however, need not price both shares alike. If buyer~2's price for~\(x_2\) drops to \$2, buyer~2 still wants no private units and selling to buyer~1 still earns \$3 per unit, so the same production plan remains optimal, whereas the mixed market requires a single common price. In general, assigning a unit of a private good to a buyer earns the sum of all buyers' prices for that assignment; taking the maximum such sum (here \$3) as the good's common price yields a mixed equilibrium (\cref{thm:publicization-equivalence}).

\medskip\noindent\textbf{Team goods.}\quad
Privatization and publicization also work when an entire team shares a unit. Suppose a coach divides her time among teams, with each player on just one team. An hour spent with one team is unavailable to the others, yet each player on that team receives the full hour. In a \emph{team-good} equilibrium, the players split an hourly fee common to all teams.

Both reductions extend to this setting: publicization treats each team's hours as a public good and preserves equilibrium allocations (\cref{lem:team-publicization-equivalence}), and privatization works here as well.

\subsubsection{Market equilibrium with general convex production}\label{sec:convex production}

We next use the reductions to find equilibrium allocations without first solving for prices. Suppose utilities are \emph{homogeneous of degree one}, so scaling a buyer's entire bundle scales utility proportionally. For a general convex cost \(G\), we extend the Eisenberg--Gale program~\citep{eisenberg1959consensus,eisenberg1961aggregation} to Lindahl markets by subtracting production cost from the budget-weighted sum of log utilities (\cref{thm:pure-lindahl-planner}). Costs need not be homogeneous.

Publicization gives the mixed program below. The cost depends on total private output and counts each public quantity once. Substituting the common quantity for all copies under privatization gives the same objective.

\begin{theorem*}[Equilibrium allocations, informal]
Suppose utilities are homogeneous of degree one. Assume some allocation gives all buyers positive utility and has strictly positive aggregate output in the relative interior of the domain of \(G\). The solutions of~\eqref{eq:intro-mixed-planner} are exactly the mixed equilibrium allocations (\cref{cor:mixed-planner-publicization}). We take \(\log 0=-\infty\).
\begin{equation}
    \max_{\substack{\bbx_i\ge 0,\ i\in[N]\\\bby\ge 0}}
    \left\{
        \sum_{i=1}^N B_i\log u_i(\bbx_i,\bby)
        -G\left(\sum_{i=1}^N\bbx_i,\bby\right)
    \right\}.
    \label{eq:intro-mixed-planner}
\end{equation}
\end{theorem*}

The optimality conditions of~\eqref{eq:intro-mixed-planner} also give us equilibrium prices. At an optimal allocation, a supergradient of \(B_i\log u_i\) gives buyer~\(i\)'s supporting values in dollars per unit. We can choose these vectors jointly so that the following prices support the producer's choice of output. (i)~For a \emph{public good}, each buyer's value gives their personalized price. Everyone shares the unit, so the producer receives the \emph{sum} of the values. (ii)~A \emph{private good} can go to any buyer at the same cost. We take the \emph{highest} value as its common price. Every recipient attains it.

Each buyer thus pays their own supporting values on the units they consume. Scaling buyer~\(i\)'s bundle by \(t\) adds \(B_i\log t\) to their term in~\eqref{eq:intro-mixed-planner}. The derivative at \(t=1\) is \(B_i\), so every supporting vector values the bundle at exactly \(B_i\).

\paragraph{Core stability.}
Classical Fisher and Lindahl equilibrium allocations lie in the \emph{core}. No coalition can use its resources to make all its members strictly better off. In a fixed-supply Fisher market, a coalition gets its budget share of each supply. In a unit-cost Lindahl market, it can pool its budget to produce public goods.

Suppose we keep only public goods but allow a general convex cost \(G\). A natural rule would let a coalition \emph{block} an allocation if its budget covers the cost of producing a bundle that every member strictly prefers. Even one buyer could then claim the entire production capacity. The next example shows that the core can be empty.

\begingroup
\newtheorem*{example*}{\cref{ex:cost-feasible-blocking-failure}}
\begin{example*}[Two public goods with a shared capacity constraint]
\normalfont
Two buyers, each with budget \(1\), consume the same bundle \(\bby\) of two public goods. Buyer~\(i\) values only good~\(i\), with utility \(u_i(\bby)=y_i\). The cost is \(G(\bby)=y_1+y_2\) if \(y_1+y_2\le 1\) and \(+\infty\) otherwise.

The bundle \((1/2,1/2)\) is a Lindahl equilibrium allocation. At personalized prices \((2,0)\) for buyer~1 and \((0,2)\) for buyer~2, each can afford at most half a unit of the good they value. The producer earns \(2-1=1\) per unit of either good, so any output with \(y_1+y_2=1\) maximizes profit.

Yet at production cost, buyer~1 alone can afford \((1,0)\) and buyer~2 alone can afford \((0,1)\). Every feasible allocation gives some buyer \(i\) utility \(y_i<1\), so that buyer can block by producing one unit of good~\(i\).
\end{example*}
\endgroup

At the equal split the buyers pay \(2\) for output that costs \(1\). The difference is the scarcity rent on capacity. The cost test lets either buyer claim the entire capacity without covering any of that rent.

To account for scarce capacity, we compare the \emph{surplus} of two plans, where surplus is budget minus production cost. In the mixed market, let \(B\) be the total budget and \(\bbz=(\bar{\bbx},\bby)\) the output at the allocation being tested. A coalition \(S\) with budget \(B(S)=\sum_{i\in S}B_i\) proposes a private bundle \(\bbx'_i\) for each member and a public bundle \(\bby'\) for all of them. Counting each public good once, the required output is \(\bbz'=(\sum_{i\in S}\bbx'_i,\bby')\).

\ifdefined\Needspace\Needspace{9\baselineskip}\fi
Can the coalition afford its proposal? We let \(S\) choose a scale \(\beta\in(0,1]\), which need not equal its budget share. If \(\bbz'\) is a fraction \(\beta\) of a feasible plan, the full plan must produce \(\bbz'/\beta\). We scale up the coalition's budget in the same proportion and require the resulting surplus to cover the current surplus.
\[
    \underbrace{\frac{B(S)}{\beta}-G\!\left(\frac{\bbz'}{\beta}\right)}_{\text{surplus of the scaled plan}}
    \;\ge\;
    \underbrace{\vphantom{\left(\frac{\bbz'}{\beta}\right)}B-G(\bbz)}_{\text{current surplus}}.
\]
The coalition blocks if the inequality holds for some \(\beta\) and every member strictly prefers the proposed consumption \((\bbx'_i,\bby')\) to their current bundle. Feasible allocations admitting no such block form the \emph{surplus-inclusive proportional weak core} (\cref{def:proportional-core}).

Multiplying the inequality by \(\beta\) shows that the coalition must cover its share of both the full plan's cost and the current surplus. At the equal split in~\cref{ex:cost-feasible-blocking-failure}, producing more than half a unit requires more than half the capacity. A buyer acting alone would have to cover more than half the cost of one unit and more than half the scarcity rent. Together these exceed the buyer's budget of \(1\).

\begin{theorem*}[Core stability, informal]
Every mixed equilibrium allocation lies in the surplus-inclusive proportional weak core, even without homogeneity of utilities or production costs (\cref{thm:proportional-core}).
\end{theorem*}

In a \emph{fixed-supply Fisher market}, we recover the usual core guarantee. No coalition can make all its members strictly better off than at equilibrium by redistributing its budget share of each good. Production is free within the supply limits, so the surplus test requires \(\beta\le B(S)/B\). Since \(\bbz'/\beta\) must respect those limits, \(S\) can use at most the fraction \(B(S)/B\) of each good's supply. Taking \(\beta=B(S)/B\) allows the full share.

In a \emph{unit-cost Lindahl market} without capacity constraints, we recover the usual weak-core guarantee. No coalition can use its pooled budget to produce a public bundle that every member strictly prefers to the equilibrium bundle. Here the surplus test reduces to \(\sum_k y'_k\le B(S)\). More generally, suppose \(G\) is homogeneous of degree one and every positive multiple of a feasible output is feasible. Profit scales with output, so equilibrium profit is zero. Buyers exhaust their budgets, so the surplus is also zero. Since \(\beta G(\bbz'/\beta)=G(\bbz')\), the test reduces to \(G(\bbz')\le B(S)\)~(\cref{cor:homogeneous-cost-zero-profit}).

\paragraph{Proportional response with production.}
To solve~\eqref{eq:intro-mixed-planner} directly, a planner would need to know all the buyers' utilities and the production cost. We study how a market can approach equilibrium when each buyer submits only bids and observes only the quantities they receive.

In \emph{proportional response dynamics}, buyers use this round's quantities to revise next round's bids. With linear utilities, each buyer bids in proportion to the utility obtained from each good~\citep{Zhang2011,birnbaum2011distributed,kroer2025computing,tao2025fisher}. The producer in turn translates the bids into quantities.

Suppose two buyers bid \$1 and \$2 on a good and no one else bids. In a fixed-supply Fisher market the two buyers receive one third and two thirds of the supply, respectively. In a unit-cost Lindahl market their contributions finance three units and both consume all three. These rules work one good at a time. How should the producer respond when a convex cost \(G\) links the quantities of different goods?

\medskip\noindent\emph{The producer's response.}\quad
Buyer~\(i\) divides \(B_i\) between bids \(b_{ij}\) on private goods and contributions \(c_{ik}\) to public goods, so \(\sum_j b_{ij}+\sum_k c_{ik}=B_i\). Each round the producer solves the following problem exactly, omitting zero-weight terms.
\begin{equation}
    \max_{\bbx_1,\ldots,\bbx_N,\bby\ge 0}
    \left\{
       \sum_{i,j} b_{ij}\log x_{ij}
       +\sum_k \Bigl(\sum_i c_{ik}\Bigr)\log y_k
       -G\Bigl(\sum_i\bbx_i,\bby\Bigr)
    \right\}.
    \label{eq:intro-response}
\end{equation}
The resulting output maximizes profit at prices we can infer from bids and quantities. For each funded good, the producer's unit price is the sum of the bids divided by the quantity supplied. With all other prices set to zero, the output solves~\eqref{eq:intro-producer}. The rule also recovers both benchmarks:
\begin{itemize}
\setlength{\itemsep}{1pt}
\item \emph{Fisher markets.} For a funded good with fixed supply \(s_j\), the rule gives \(x_{ij}=s_j  \cdot b_{ij}/\sum_\ell b_{\ell j}\).
\item \emph{Lindahl markets.} With independent unit costs, the producer maximizes \((\sum_i c_{ik})\log y_k-y_k\) for each public good~\(k\), giving \(y_k=\sum_i c_{ik}\).
\end{itemize}

\bigskip\noindent\emph{The buyers' response.}\quad
We retain the updates for constant elasticity of substitution (CES) utilities from fixed-supply Fisher markets~\citep{cheung2018dynamics} and unit-cost Lindahl markets~\citep{tao2025fisher}. Write \(\rho_i\) for the power on quantities in buyer~\(i\)'s CES sum. For \(0<\rho_i\le1\), next round's bids are proportional to current quantities times marginal utilities, giving the linear rule at \(\rho_i=1\). For \(-\infty\le\rho_i<0\), including Leontief, buyers divide their own bids by the quantities received on valued goods. They compute demand at these prices, personalized for public goods, and bid the implied expenditures next round.

With either update, proportional response converges in the following sense.

\begin{theorem*}[Convergence of proportional response, informal]
Suppose the feasibility condition for~\eqref{eq:intro-mixed-planner} holds, all CES exponents have the same nonzero sign, and buyers initially spend positive amounts on exactly the goods they value. At any limit point of spending under exact updates, at least one solution to the producer's problem is an equilibrium allocation. For positive exponents, every solution is.
\end{theorem*}

\smallskip\noindent\textbf{A generalized Shmyrev program.}\quad
Our proof extends the Shmyrev program~\citep{shmyrev2009algorithm} to mixed markets with general convex production costs. We reformulate the Eisenberg--Gale program~\eqref{eq:intro-mixed-planner} in terms of the bids that buyers update each round. For any given bids, the Shmyrev objective combines a term determined by the buyers' preferences and bids with the optimal value of the producer's problem above. The Shmyrev objective gap is \(O(1/T)\) after \(T\) rounds and decays geometrically if all exponents lie in \((0,1)\) or all in \((-\infty,0)\). These bounds also hold for team goods.

\bigskip\noindent\textbf{Gross substitutes.}\quad
We next study convergence of the allocations and expenditures themselves, allowing for nonhomogeneous utilities. Following~\citet{cheung2025proportional}, buyers scale marginal utilities to obtain prices at which they demand their current bundles, then bid the implied expenditures next round. The producer's rule stays the same. Under the gross substitutes assumptions of~\cref{sec:gs}, both sequences converge to their equilibrium values.

\subsubsection{Markets with chores}\label{sec:chores}
So far every item has been a good and all prices have been nonnegative. Yet a public activity may benefit one buyer and harm another. A buyer who regards the activity as a \emph{chore} may have to be paid to accept it.

For fixed supplies of divisible private items, \citet{bogomolnaia2017competitive} prove that a competitive division with equal incomes always exists for continuous, concave utilities homogeneous of degree one. Prices may be negative, and the common income may be positive, zero or negative. We extend their definition to public activities and production. Buyers can now face prices of opposite signs for the same activity. The producer receives the sum of these prices.

We retain the utility assumptions just stated and the production assumptions of~\cref{sec:model}, including compact cost sublevel sets. We drop the requirement that some feasible allocation make everyone better off than consuming nothing. A common sign \(\sigma\) and a positive weight \(B_i\) determine buyer~\(i\)'s income \(\sigma B_i\).

\begingroup
\setlength{\abovedisplayskip}{5pt}
\setlength{\belowdisplayskip}{5pt}
\setlength{\abovedisplayshortskip}{3pt}
\setlength{\belowdisplayshortskip}{4pt}
\newtheorem*{signeddefinition}{Definition}
\newtheorem*{signedexample}{Example}
\begin{signeddefinition}[Signed Fisher--Lindahl equilibrium]
\normalfont
Fix the weights \(B_i>0\). A signed equilibrium consists of a feasible allocation \(((\bbx_i)_i,\bby)\), common private prices \(\bbp\in\mathbb R^M\), personalized public prices \(\bbq_i\in\mathbb R^K\) and a common income sign \(\sigma\in\{+1,0,-1\}\) satisfying the following conditions.
\setlength{\topsep}{3pt}\begin{itemize}
\setlength{\itemsep}{2pt}
\item \emph{Buyers.} For each buyer~\(i\), \((\bbx_i,\bby)\) maximizes \(u_i(\bbx,\bbv)\) over all nonnegative bundles subject to
\[
 e_i(\bbx,\bbv):=\langle\bbp,\bbx\rangle+\langle\bbq_i,\bbv\rangle\le \sigma B_i.
\]
Among maximizers, the buyer minimizes net expenditure \(e_i\) (payments minus compensation).
\item \emph{Producer.} Supplying \((\bar{\bbx},\bby)\) maximizes profit at prices \((\bbp,\sum_i\bbq_i)\) in~\eqref{eq:intro-producer}.
\end{itemize}
\end{signeddefinition}

\noindent
When the maximum utility is zero, bundles attaining it can differ in cost. The buyer must then choose a bundle with the lowest net expenditure.

For goods alone, our existence theorem applies under the assumptions of~\cref{sec:model}. Must an equilibrium still exist with goods and chores? The next example shows how joint production can rule out all three income signs even when zero output is feasible.

\begin{signedexample}[Joint production]
\normalfont
Two buyers have weights \(B_1=B_2=1\). At zero cost, the producer can supply a public activity at any level \(0\le y\le1\), always together with \(y\) units of a private good. Both buyers experience the activity at level \(y\) and divide the private output, so \(x_1+x_2=y\). Their utilities are \(u_1=y\) and \(u_2=x_2-y\). Even if buyer~2 receives all the private output, it just offsets the harm from the activity.

Suppose first that each buyer has an income of \$1. The producer must supply the two items together, but buyers can demand them separately. At any finite private price \(p\), buyer~2 could afford a little of the private good and no activity. This gives positive utility, yet \(x_2\le y\) in every feasible allocation.

Now suppose that both buyers have zero income or both have negative income. Buyer~1's price \(q_1\) for the activity must be positive, since otherwise buyer~1 could always demand more at no extra cost. In buyer~2's demand problem, adding one unit of each item leaves utility unchanged. If \(p+q_2<0\), doing so would reduce net expenditure, contrary to the tie-breaking rule. Hence \(p+q_2\ge0\).

The producer therefore earns \(q_1+(p+q_2)>0\) per pair and supplies one unit of each item. The buyers would have to pay this positive sum between them, yet their combined income is nonpositive. Thus no signed equilibrium exists.
\end{signedexample}

\noindent\textbf{When does an equilibrium exist?}\quad
In the example, buyer~2 would gain from consuming the private good alone, yet joint production rules out any allocation with \(u_2>0\). For positive income, we give a sufficient condition for existence and show how to find all equilibrium allocations by convex programming.

\setlength{\topsep}{4pt}
\begin{itemize}
\item \emph{Positive income (\(\sigma=+1\)).} Let \(A_+\) consist of the buyers who can attain positive utility from some nonnegative bundle, ignoring production constraints. In equilibrium, each buyer in \(A_+\) must receive positive utility and every other buyer must receive zero utility.

For each buyer, consider the set of nonnegative allocations that meet that buyer's utility requirement. Also consider the set of nonnegative allocations the producer can supply at finite cost. If the relative interiors of all these sets have a point in common, a positive-income equilibrium exists.

Under the same condition, the positive-income equilibrium allocations are exactly the maximizers of a convex program (\cref{thm:sl-positive-characterization}). We retain the log terms of the Eisenberg--Gale program~\eqref{eq:intro-mixed-planner} for buyers in \(A_+\) and impose a zero-utility constraint for each remaining buyer. Writing \(u_i=u_i(\bbx_i,\bby)\), we obtain
\[
 \max_{\bbx_1,\ldots,\bbx_N,\bby\ge0}
 \Bigl\{ \sum_{i\in A_+} B_i\log u_i-G(\bar{\bbx},\bby)\Bigr\}
 \quad\text{s.t.}\quad u_i>0\ (i\in A_+),\qquad u_i=0\ (i\notin A_+).
\]
\end{itemize}

\ifdefined\Needspace\Needspace{8\baselineskip}\fi
\noindent
What if income is zero or negative? In the example, producing nothing gives both buyers zero utility. Yet at zero income, any prices at which both buyers would choose to consume nothing induce the producer to supply one unit of each item.

\begin{itemize}
\setlength{\itemsep}{5pt}
\item \emph{Zero income (\(\sigma=0\)).} A feasible allocation arises in equilibrium if and only if some prices satisfy the producer's condition~\eqref{eq:intro-producer} and the following requirements for every buyer. Each buyer obtains zero utility at zero net expenditure, can gain utility only by making a net payment, and can receive a net payment only by losing utility (\cref{thm:sl-zero-income-characterization}).

\item \emph{Negative income (\(\sigma=-1\)).} In equilibrium, each buyer~\(i\) earns \(B_i\) net and has utility \(u_i<0\). We show that the \emph{first-order support conditions} of the following program characterize all negative-income equilibrium allocations (\cref{thm:sl-negative-characterization}).
\[
 \min_{\bbx_1,\ldots,\bbx_N,\bby\ge0}
 \Bigl\{ \sum_{i=1}^N B_i\log(-u_i)+G(\bar{\bbx},\bby)\Bigr\}
 \quad\text{s.t.}\quad u_i<0\quad(i\in[N]).
\]
The program is generally nonconvex, and an equilibrium allocation need not even be a local minimum.
\end{itemize}
\endgroup

\subsection{Related Work}
\label{sec:related-work}

This paper connects several literatures that are usually developed separately: Lindahl equilibrium for public goods, Fisher markets and Nash-welfare convex programs, public-project models, fair division with goods and chores, and market dynamics.

\paragraph{Public goods and Lindahl prices.}
The Lindahl price system studies public-good provision through personalized prices, meaning buyer-specific cost shares for the same commonly consumed public bundle \citep{lindahl1919just}.  Samuelson's formulation of pure public expenditure provides the classical efficiency benchmark for public-good economies \citep{samuelson1954pure}.  Foley's general-equilibrium treatment gives a canonical formulation of Lindahl equilibrium and relates it to the core, where the core is the set of allocations that no coalition can block using its own resources \citep{foley1970lindahl}.

Recent work in economics and algorithmic game theory has used Lindahl, Nash-product, and core ideas to study public decisions and public projects.  \citet{conitzer2017fair} study fairness in public decision making, while \citet{bogomolnaia2005collective} analyze collective choice under dichotomous preferences.  In participatory budgeting, \citet{fain2016core} study core stability, and \citet{kroer2025computing, aktaş2026lindahlequilibriumcapstheory} compute Lindahl equilibria for public goods with and without funding caps.  \citet{brandl2022funding} and \citet{brandt2023balanced} connect public-project funding to Nash-product and Lindahl-type rules, and \citet{10.1093/restud/rdaf043} propose pseudo-Lindahl equilibrium as a collective-choice rule.  \citet{airiau2023portioning} study portioning with ordinal preferences, which is another public-allocation model in which fairness and efficiency are central.  These works typically focus on public projects, collective alternatives, or unit-cost public-good provision.  Our model keeps the Lindahl price system but allows a general convex production cost, so the producer side is not summarized only by a unit-cost support condition.

\paragraph{Fisher markets, Nash welfare, and private-good production.}
Fisher markets allocate private goods among buyers with fixed budgets.  Their central convex-programming foundation is the Eisenberg--Gale program, which is closely related to Nash bargaining and Nash social welfare \citep{eisenberg1959consensus,nash1950bargaining,cole2017convex}.  Shmyrev's expenditure formulation provides an alternative representation in spending variables rather than directly in quantities and prices \citep{shmyrev2009algorithm}.  These convex programs have generated a large algorithmic literature on equilibrium computation, structural properties, and approximation, including primal--dual methods, Leontief and piecewise-linear utilities, auction algorithms, constrained Fisher markets, infinite-dimensional markets, market abstraction, and continuity or approximation results \citep{codenotti2004efficient,devanur2008market,vazirani2012notion,nesterov2018computation,megiddo2007continuity,garg2022approximating,gao2023infinite,kroer2019computing,jalota2023fisher}.

Private-good production and richer feasibility constraints have also been studied in market-equilibrium computation.  \citet{jain2005market} study markets with homothetic, quasi-concave utilities and compact convex sets of feasible production plans, while \citet{jain2006equilibria} focus on production described by a feasible region rather than by an explicit cost function.  Product-mix auctions and arctic-auction models also incorporate richer private-good feasibility or production constraints \citep{klemperer2018productmix,vazirani2025arctic,garg2026strongly,garg2026convexcosts}.  These models are related on the production side, but they do not include personalized Lindahl prices for commonly consumed public goods.  Other recent work broadens the Fisher-market viewpoint toward incentives, applications, and computational limits, including strategic behavior, first-price pacing equilibria, consumer-theoretic characterizations, satiation, and hardness or inapproximability results \citep{CT2009, chen2012incentive,branzei2014fisher,CPY2017,conitzer2022pacing,goktas2021consumer,garg2024satiation,deligkas2024constant,deligkas2026fisher}.

\paragraph{Mixed manna, chores, and signed utilities.}
Fair division traditionally studies the allocation of private resources and the welfare or envy properties of the resulting allocation \citep{moulin2004fair,amanatidis2022fair}.  A central point of departure is the seminal work of \citet{bogomolnaia2017competitive}, which introduced competitive division of mixed manna.  A mixed-manna instance permits goods, bads, and coordinates whose sign depends on the agent.

Subsequent work studies equilibrium computation and approximation for chores and mixed fair division, where a chore is a coordinate that lowers utility and may require compensation rather than payment \citep{garg2020computing,chaudhury2022competitive,boodaghians2022polynomial,branzei2024algorithms,chaudhury2024competitive,liu2024mixed,chaudhury2026tatonnement}.  Public chores, such as siting burdens or undesirable collective projects, add a public-good analogue of this issue \citep{elkind2025not,tao2025fisher}.  Our signed-utility extension is related to this work, but it preserves the mixed private--public Lindahl accounting: private coordinates clear through common prices, public coordinates are consumed in common, and the producer faces aggregate prices.

\paragraph{Market dynamics and proportional response.}
Market dynamics study how decentralized updates converge to equilibrium.  Classical t\^atonnement is a price-adjustment process in which prices rise when demand exceeds supply and fall when supply exceeds demand.  Its stability has a long history, including the Arrow--Hurwicz and Arrow--Block--Hurwicz analyses, Uzawa's work, and Scarf's instability examples \citep{ArrowHurwicz1958,ABH1959,Uzawa1960,scarf60}.  The algorithmic literature has revisited these questions for Fisher and exchange markets, including fast t\^atonnement, dynamics beyond gross substitutes, homothetic Fisher markets, and recent convergence results for linear Fisher markets \citep{CF2008,CCD2013,goktas2023tatonnement,nan2025convergence}.

Proportional response is a different decentralized rule: each buyer reallocates her budget in proportion to the current contribution of each good to her utility.  It has been studied extensively in Fisher markets and related exchange economies \citep{WZ2007,Zhang2011,cheung2018dynamics,dvijotham2022convergence}.  On the public-good side, \citet{kroer2025computing} and \citet{tao2025fisher} study Lindahl-type dynamics under unit-cost public projects.  Our dynamics show that the Fisher and Lindahl proportional-response rules can be viewed as the same buyer-side update combined with different producer responses: fixed private supply yields proportional splitting, linear public-good cost yields aggregate public provision, and a general convex cost \(G\) yields the producer-response problem in the Shmyrev program.

\paragraph{Gross substitutes and demand-based convergence.}
Gross substitutes is a demand condition under which raising the prices of some goods does not reduce demand for goods whose prices are unchanged.  In classical general-equilibrium theory, gross substitutability was used as a condition under which t\^atonnement dynamics are stable and converge toward equilibrium \citep{ArrowHurwicz1958,ABH1959}.  It later became central in matching, auction, and Walrasian-equilibrium theory \citep{fisher1972gross,kelso1982job,polterovich1983gross,gul1999walrasian}.  Algorithmic work uses this structure to design auction and price-adjustment methods for markets with weak gross-substitute demands \citep{garg2004auction,garg2023auction}.  More recent work studies proportional-response dynamics under gross substitutes \citep{cheung2025proportional}.  In our setting, gross substitutes enters on the buyer side of a pure Lindahl economy with production.  The producer response first maps aggregate expenditures into a public bundle; buyers then compute corresponding personalized prices, meaning prices under which the supplied bundle is exactly their Marshallian demand.  This gives a demand-theoretic extension of the CES proportional-response analysis.

\paragraph{Concurrent work.} In concurrent work, \citet{zhang2026interior} give a convex program for mixed markets with linear costs of public provision and develop interior-point methods for approximating Lindahl equilibria. Our program~\eqref{eq:intro-mixed-planner} allows general convex costs of jointly producing private and public goods. We also establish privatization and publicization, core stability, analyze the convergence of proportional response dynamics, and characterize equilibria in markets with both goods and chores.

\paragraph{Roadmap.}
\cref{sec:model} introduces the mixed Fisher--Lindahl economy with convex production.  \Cref{sec:privatization-publicization} develops the privatization and publicization equivalences.  Publicization is especially important for the rest of the paper: once rival private goods are represented as recipient-indexed public commodities, many questions about the mixed economy can be studied in a pure public-good Lindahl economy with production and then translated back to the mixed or team-good formulation.  Accordingly, several later results are stated first for public goods with production.  \Cref{sec:planner} gives the planner characterization, \cref{sec:core} studies production-sensitive core stability, \cref{sec:shmyrev} develops CES Shmyrev reformulations and proportional-response dynamics, and \cref{sec:gs} gives a demand-based convergence analysis under gross substitutes. \Cref{sec:signed-lindahl-production} extends the framework to signed Lindahl economies with goods, chores, and sign-dependent utilities. The appendices contain existence and proof details.

\section{Preliminaries}
\label{sec:model}
\label{sec:preliminaries}

There are \(N\) buyers, \(M\) rival private goods, and \(K\) public goods. Buyers are indexed by \(i\in[N]:=\{1,\ldots,N\}\), private goods by \(j\in[M]\), and public goods by \(k\in[K]\). Buyer \(i\) has an exogenous budget \(B_i>0\), receives a private bundle \(\bbx_i=(x_{ij})_{j\in[M]}\in\R_+^M\), and consumes the common public bundle \(\bby=(y_k)_{k\in[K]}\in\R_+^K\). We write \(\bar{\bbx}:=\sum_{i=1}^N \bbx_i\), with components \(\bar x_j:=\sum_{i=1}^N x_{ij}\), for aggregate private output. All vector inequalities are componentwise.

\paragraph{Preferences.}
Buyer \(i\)'s utility from the produced goods is represented by \(u_i:\R_+^M\times\R_+^K\to\R_+\). Unless otherwise stated, \(u_i\) is continuous, concave, coordinatewise nondecreasing, locally nonsatiated, and not identically zero. Local nonsatiation means that, for every \((\bbx,\bby)\in\R_+^M\times\R_+^K\) and every relative neighborhood of \((\bbx,\bby)\) in \(\R_+^{M+K}\), there exists \((\bbx',\bby')\in U\) such that \(u_i(\bbx',\bby')>u_i(\bbx,\bby)\).

To define individual demand, let \(\bbz_i:=(\bbx_i,\bby)\in\R_+^{M+K}\) denote buyer \(i\)'s mixed private--public consumption vector.
At nonnegative mixed prices \({(\bbp,\bbq)\in\R_+^M\times\R_+^K}\) and buyer \(i\)'s budget \(B_i>0\), the Marshallian demand correspondence is
\begin{equation}
\label{eq:marshallian-demand}
\mathcal D_i(\bbp,\bbq)
:=
\argmax_{\bbx_i\ge0,\;\bby\ge0}
\left\{
u_i(\bbx_i,\bby):
\langle \bbp,\bbx_i\rangle+\langle \bbq,\bby\rangle\le B_i
\right\}.
\end{equation}
When this correspondence is a singleton, its value is denoted by \(D_i(\bbp,\bbq)\).

A utility function is \emph{homogeneous} if it is homogeneous of degree one:
\begin{equation}
\label{eq:homogeneous-utility}
u_i(\lambda\bbx_i,\lambda\bby)
=
\lambda u_i(\bbx_i,\bby)
\qquad
\text{for every }\lambda\ge0.
\end{equation}
For a differentiable homogeneous utility, Euler's identity gives \(\langle\nabla_{\bbx_i}u_i(\bbx_i,\bby),\bbx_i\rangle+\langle\nabla_{\bby}u_i(\bbx_i,\bby),\bby\rangle=u_i(\bbx_i,\bby)\). An analogous identity holds for every supporting supergradient when \(u_i\) is not differentiable.

\paragraph{Production.}
Let \(\mathcal C:=\R_+^M\times\R_+^K\) denote the nonnegative producer domain. Production is represented by a proper, lower-semicontinuous, convex cost function \(G:\R^{M+K}\to\R\cup\{+\infty\}\), with \(\operatorname{dom}G\cap\mathcal C\ne\emptyset\). For \((\bar{\bbx},\bby)\in\mathcal C\), the value \(G(\bar{\bbx},\bby)\) is the cost of jointly providing the aggregate private bundle \(\bar{\bbx}\) and the public bundle \(\bby\); the value \(+\infty\) represents technological infeasibility. Values outside \(\mathcal C\) have no direct economic role, but the ambient definition gives the technology subdifferential its standard meaning. The cost function need not be separable and may capture shared inputs, capacity constraints, or other technological interactions between private- and public-good provision.

\subsection{Mixed Fisher--Lindahl Equilibrium With Production}
Private goods have a common price vector \(\bbp\in\R_+^M\), while buyer \(i\) faces a personalized Lindahl price vector \(\bbq_i\in\R_+^K\) for the public goods. The aggregate public-good price received by the producer is \(\bar{\bbq}:=\sum_{i=1}^N \bbq_i\). Aggregate expenditure satisfies \(\sum_{i=1}^N(\langle \bbp,\bbx_i\rangle+\langle \bbq_i,\bby\rangle)=\langle \bbp,\bar{\bbx}\rangle+\langle\bar{\bbq},\bby\rangle\). When useful, we write \(P_j:=p_j\bar x_j\) and \(Q_k:=\bar q_k y_k\) for aggregate expenditure on private good \(j\) and public good \(k\), respectively.

\begin{definition}[Mixed Fisher--Lindahl equilibrium]
\label{def:equilibrium}
\label{def:mixed-equilibrium}
A tuple \(\mathcal E=\bigl((\bbx_i^*)_{i=1}^N,\bby^*,\bbp^*,(\bbq_i^*)_{i=1}^N\bigr)\), where \(\bbp^*\in\R_+^M\) and \(\bbq_i^*\in\R_+^K\), is a \emph{mixed Fisher--Lindahl equilibrium with production} if the following conditions hold.

\begin{enumerate}[(i)]
\item For every buyer \(i\),
\begin{equation}
\label{eq:equilibrium-buyer-optimality}
(\bbx_i^*,\bby^*)
\in
\argmax_{\bbx_i\ge0,\;\bby\ge0}
\left\{
u_i(\bbx_i,\bby):
\langle \bbp^*,\bbx_i\rangle
+
\langle \bbq_i^*,\bby\rangle
\le B_i
\right\}.
\end{equation}

\item Writing \(\bar{\bbx}^*:=\sum_{i=1}^N \bbx_i^*\) and \(\bar{\bbq}^*:=\sum_{i=1}^N \bbq_i^*\),
\begin{equation}
\label{eq:equilibrium-producer-optimality}
(\bar{\bbx}^*,\bby^*)
\in
\argmax_{\boldsymbol{\xi}\ge0,\;\boldsymbol{\eta}\ge0}
\left\{
\langle \bbp^*,\boldsymbol{\xi}\rangle
+
\langle\bar{\bbq}^*,\boldsymbol{\eta}\rangle
-
G(\boldsymbol{\xi},\boldsymbol{\eta})
\right\}.
\end{equation}
\end{enumerate}
\end{definition}

Private-good market clearing is incorporated through \(\bar{\bbx}^*=\sum_i \bbx_i^*\). Public-good market clearing is different: every buyer consumes the same vector \(\bby^*\), and the producer supplies that vector once rather than supplying the sum of individual public-good demands. This mixed Fisher--Lindahl equilibrium notion is the baseline model used in the rest of the paper.

Throughout the paper, we impose two standing regularity conditions. The compactness condition below is used both for equilibrium existence and to ensure attainment of the producer-response problems considered later.\footnote{Appendix~\ref{app:existence} gives a self-contained existence proof for Fisher markets with convex production. The pure Lindahl, mixed Fisher--Lindahl, and team-good cases then follow by privatization, so we do not repeat separate existence proofs.}
Let \(B:=\sum_i B_i\).
First, for some
\(
\boldsymbol{\zeta}
\in
\operatorname{ri}(\operatorname{dom}G)
\cap
\operatorname{ri}(\mathcal C),
\)
assume
\[
\mathcal K_{\boldsymbol{\zeta}}
:=
\left\{
\bbz\in\mathcal C:
G(\bbz)\le G(\boldsymbol{\zeta})+B
\right\}
\]
is compact.
This condition rules out technologies under which production can become arbitrarily large while remaining within the cost range relevant to the economy's aggregate budget.
By convexity, it suffices to impose compactness for one such reference sublevel: this implies compactness of every finite cost sublevel of \(G\) over \(\mathcal C\).
Second, assume there exist \(\bbx_i^0\in\R_+^M\), \(i\in[N]\), and \(\bby^0\in\R_+^K\) such that, with \(
\bbz^0
:=
\left(
\sum_i \bbx_i^0,\bby^0
\right),
\)
\[
\bbz^0\in\operatorname{dom}G\cap\mathcal C,
\qquad
G(\bbz^0)<G(\boldsymbol{\zeta})+B,
\qquad
u_i(\bbx_i^0,\bby^0)> u_i(\boldsymbol{0}, \boldsymbol{0})
\quad\text{for every }i\in[N].
\]
This condition ensures that the budget-relevant production region contains a feasible allocation that strictly improves every buyer over zero consumption.
Both conditions hold in the benchmark models: fixed-supply Fisher markets have compact feasible production sets, while for unit-cost Lindahl production \(G(\bby)=\sum_k y_k\), every finite cost sublevel is bounded.

\paragraph{Pure Fisher Market With Production.}
The mixed model contains the usual pure Fisher case as the special case without public goods.  In this case, buyers consume only rival private bundles \(\bbx_i\in\R_+^M\), buyer \(i\)'s utility is \(u_i:\R_+^M\to\R_+\), and production is described by \(G:\R^M\to\R\cup\{+\infty\}\).  Buyers face a common private-good price vector \(\bbp\in\R_+^M\), and the producer supplies the aggregate private bundle \(\bar{\bbx}:=\sum_i\bbx_i\).
\begin{definition}[Pure Fisher Market]
\label{def:pure-fisher-equilibrium}
A tuple \(\mathcal E=((\bbx_i^*)_{i=1}^N,\bbp^*)\) is a \emph{pure Fisher equilibrium with production} if the following conditions hold.

\begin{enumerate}[(i)]
\item \noprotrusion For every buyer \(i\),
\[
\bbx_i^*
\in
\argmax_{\bbx_i\ge0}
\left\{
u_i(\bbx_i):
\langle \bbp^*,\bbx_i\rangle
\le B_i
\right\}.
\]

\item \noprotrusion Writing \(\bar{\bbx}^*:=\sum_{i=1}^N\bbx_i^*\),
\[
\bar{\bbx}^*
\in
\argmax_{\boldsymbol{\xi}\ge0}
\left\{
\langle \bbp^*,\boldsymbol{\xi}\rangle
-
G(\boldsymbol{\xi})
\right\}.
\]
\end{enumerate}
\end{definition}

\paragraph{Pure Lindahl Equilibrium With Production.}
The mixed model contains the usual pure Lindahl case as the special case without rival private goods. In this case, buyers consume only the common public bundle \(\bby\in\R_+^K\), buyer \(i\)'s utility is \(u_i:\R_+^K\to\R_+\), and production is described by \(G:\R^K\to\R\cup\{+\infty\}\). Buyer \(i\) faces a personalized public-good price vector \(\bbq_i\in\R_+^K\), while the producer receives the aggregate price \(\bar{\bbq}:=\sum_i \bbq_i\).

\begin{definition}[Pure Lindahl equilibrium]
\label{def:pure-equilibrium}
A tuple \(\mathcal E=\bigl(\bby^*,(\bbq_i^*)_{i=1}^N\bigr)\) is a \emph{pure Lindahl equilibrium with production} if the following conditions hold.

\begin{enumerate}[(i)]
\item For every buyer \(i\),
\begin{equation}
\label{eq:pure-demand}
\bby^*
\in
\argmax_{\bby\ge0}
\left\{
u_i(\bby):
\langle \bbq_i^*,\bby\rangle
\le B_i
\right\}.
\end{equation}

\item Writing \(\bar{\bbq}^*:=\sum_{i=1}^N\bbq_i^*\),
\begin{equation}
\label{eq:pure-producer}
\bby^*
\in
\argmax_{\boldsymbol{\eta}\ge0}
\left\{
\langle\bar{\bbq}^*,\boldsymbol{\eta}\rangle
-
G(\boldsymbol{\eta})
\right\}.
\end{equation}
\end{enumerate}
\end{definition}

\paragraph{Application: Budgeted Quasilinear Preferences and Arctic Auctions with Production.}
Budgeted quasilinear preferences fit the mixed-good framework by treating retained budget as an additional private numeraire.
Let \(v_i:\R_+^M\times\R_+^K\to\R\)
denote buyer \(i\)'s utility from the private and public goods in the market, and let \(s_i\ge0\) denote her retained budget. Given prices \(\bbp\) and \(\bbq_i\), buyer \(i\) solves
\[
\max_{\bbx_i,\bby,s_i\ge 0}
\left\{
v_i(\bbx_i,\bby)+s_i:
\langle\bbp,\bbx_i\rangle+\langle\bbq_i,\bby\rangle+s_i\le B_i
\right\}.
\]
This budgeted quasilinear buyer problem can be represented within the mixed framework by treating \(s_i\) as an additional private good. Define
\[
\widetilde{\bbx}_i:=(\bbx_i,s_i),\qquad
\widetilde u_i((\bbx_i,s_i),\bby):=v_i(\bbx_i,\bby)+s_i,\qquad
\widetilde G((\boldsymbol{\xi},\sigma),\boldsymbol{\eta})
:=G(\boldsymbol{\xi},\boldsymbol{\eta})+\sigma.
\]
The added numeraire good has unit marginal utility and unit production cost.

\begin{proposition}[Numeraire augmentation]
\label{prop:numeraire-augmentation}
The budgeted quasilinear economy described above is represented by a mixed Fisher--Lindahl economy with \(M+1\) private goods, \(K\) public goods, utilities \((\widetilde u_i)_{i\in[N]}\), and production cost \(\widetilde G\).
\end{proposition}

Let \(r\) denote the common price of the added numeraire good. The main idea of the proof is to show that, in any equilibrium of the augmented economy with \(\sum_i s_i>0\), the numeraire price must satisfy \(r=1\), whereas in any equilibrium with \(\sum_i s_i=0\), it must satisfy \(r\leq 1\).

\begin{proof}
\noprotrusion The augmented primitives have the mixed private–public commodity structure, and $\widetilde G$ is convex since
\(
    \widetilde G((\boldsymbol{\xi},\sigma),\boldsymbol{\eta})
    =G(\boldsymbol{\xi},\boldsymbol{\eta})+\sigma.
\)
Let $\widetilde{\bbp}=(\bbp,r)$ be the augmented private-good price, where $r\ge 0$ is the price of the numeraire. Writing $\bar{\bbq}:=\sum_i\bbq_i$, the producer's profit is
\[
    \langle\bbp,\boldsymbol{\xi}\rangle
    +\langle\bar{\bbq},\boldsymbol{\eta}\rangle
    -G(\boldsymbol{\xi},\boldsymbol{\eta})
    +(r-1)\sigma .
\]
Hence $r>1$ makes producer profit unbounded, while $r<1$ forces
$\sigma=0$. In the latter case, market clearing gives $s_i=0$ for
every buyer. Such an equilibrium can be supported instead at $r=1$:
each buyer's budget set only shrinks when $r$ is raised to one, while her equilibrium bundle has $s_i=0$, and producer optimality is
preserved. Thus every augmented equilibrium allocation can be
supported with $r=1$.
At $r=1$, buyer $i$ solves
\(
    \max_{\bbx_i,\bby,s_i\ge 0}
    \left\{
        v_i(\bbx_i,\bby)+s_i:
        \langle\bbp,\bbx_i\rangle
        +\langle\bbq_i,\bby\rangle+s_i
        \le B_i
    \right\},
\)
which is exactly the budgeted quasilinear demand problem. Moreover,
the producer objective is independent of $\sigma$ and reduces to
\(
    \langle\bbp,\boldsymbol{\xi}\rangle
    +\langle\bar{\bbq},\boldsymbol{\eta}\rangle
    -G(\boldsymbol{\xi},\boldsymbol{\eta}),
\)
the original production problem. Hence, with $r=1$ and $\sigma=\sum_i s_i$, equilibrium conditions in the two economies
coincide under the numeraire augmentation.
\end{proof}

This same augmentation captures the buyer side of Arctic Auctions \citep{klemperer2018productmix,vazirani2025arctic,garg2026strongly,garg2026convexcosts}. In that interpretation, \(\bbx_i\) is the bundle allocated to buyer \(i\), \(v_i(\bbx_i,\bby)\) is her value from the allocated market goods and any common public component, and \(s_i\) is returned or unspent money. Convex production costs, product-mix constraints, and other producer-side feasibility restrictions are represented by the cost function \(G\). Proposition~\ref{prop:numeraire-augmentation} therefore shows that budgeted quasilinear Arctic-auction environments with convex production are not separate from the present framework: after adjoining the numeraire as one private good, they are mixed Fisher--Lindahl economies with production.

\section{Privatization and Publicization}
\label{sec:privatization-publicization}

This section shows how the private and public structure of consumption can be re-encoded through production. We develop two equilibrium-allocation-preserving constructions, \emph{privatization} and \emph{publicization}, that represent a mixed-good economy with production as either a pure Fisher economy or a pure Lindahl economy with production. Privatization encodes common public consumption through the production cost, while publicization encodes private-good rivalry through aggregation in production. The latter also provides a pure Lindahl representation of \emph{team-good economies}, in which goods are shared within teams but rival across teams, thereby extending the framework beyond the usual private--public dichotomy.

\subsection{Privatizing Public Goods}
\label{sec:privatization}

Starting from the mixed Fisher--Lindahl market with production, privatization yields a pure Fisher market as follows:
\begin{itemize}
    \item The original private goods remain private goods;
    \item Each public good is replaced by \(N\) buyer-indexed private copies, one for each buyer.
\end{itemize}
Formally, for the \(N\) buyer-indexed private copies, write \(\mY=(\mY^1,\ldots,\mY^N)\in\R_+^{NK}\), where \(\mY^i=(Y^i_1,\ldots,Y^i_K)\in\R_+^K\) denotes the vector of public-good copies associated with buyer \(i\). For \(\bby\in\R_+^K\), write \(\Delta(\bby):=(\bby,\ldots,\bby)\in\R_+^{NK}\).
The privatized economy is therefore a Fisher market with production consisting of the \(M\) original private goods and \(NK\) buyer-indexed copies of the \(K\) public goods.

Our privatization can be viewed as a convex-cost reformulation of Foley's buyer-specific copy construction~\citep{foley1970lindahl}: consumer-specific copies of public goods are introduced, and equality across copies is enforced by assigning finite production cost only to equal-copy profiles.

\paragraph{The Privatization Map.}

Let \(\widetilde u_i\) and \(\widetilde G\) denote, respectively, buyer \(i\)'s utility and the production cost in the privatized economy. For aggregate output \(\boldsymbol{\xi}\) of the original private goods and a vector of buyer-specific public-good copies \(\mY\), define
\begin{equation}
\label{eq:privatization-map}
\widetilde u_i(\bbx_i,\mY):=u_i(\bbx_i,\mY^i),
\qquad
\widetilde G(\boldsymbol{\xi},\mY):=
\begin{cases}
G(\boldsymbol{\xi},\boldsymbol{\eta}),
& \text{if }\mY=\Delta(\boldsymbol{\eta})\text{ for some }\boldsymbol{\eta}\in\R^K_+,\\
+\infty,
& \text{otherwise}.
\end{cases}
\end{equation}
At an equilibrium allocation, \(\boldsymbol{\xi}\) is identified with $\bar{\bbx}:=\sum_{i=1}^N \bbx_i$.
Thus \(\widetilde u_i\) preserves buyer \(i\)'s preferences over her original private bundle and her own public-good block, while \(\widetilde G\) preserves the original production cost when all buyer-indexed copy blocks coincide and rules out any other copy profile. In particular, on the nonnegative producer domain, \(\widetilde G(\boldsymbol{\xi},\mY)<+\infty\) only if \(\mY=\Delta(\boldsymbol{\eta})\) for some \(\boldsymbol{\eta}\in\R_+^K\).

The transformation preserves the regularity properties of \(u_i\) and \(G\).
In particular, \(\widetilde u_i\) remains continuous, concave, coordinatewise nondecreasing, and locally nonsatiated whenever \(u_i\) has these properties.
Moreover, \(\widetilde G\) is proper, lower semicontinuous, and convex whenever \(G\) has these properties. This follows directly from
the definition of \(\widetilde G\): the set of equal-copy profiles is closed and convex, and on this set \(\widetilde G\) is simply \(G\) under the linear identification \((\boldsymbol{\xi},\boldsymbol{\eta})\mapsto(\boldsymbol{\xi},\Delta(\boldsymbol{\eta}))\). The standing compact-sublevel condition is preserved under the same identification.

Applying Definition~\ref{def:pure-fisher-equilibrium} to the transformed primitives \((\widetilde u_i)_{i=1}^N\) and \(\widetilde G\) gives the following specialization.
Since buyer \(i\) values only her own copy block, any positive holding of another buyer's copy block at equilibrium must have zero price and can be reassigned to its designated recipient without changing buyer optimality or aggregate production. Hence, without loss of generality, buyer \(i\)'s demand is restricted to \((\bbx_i, \mY^i)\), with zero demand for all other copy blocks.

\begin{definition}[Privatized Fisher equilibrium with production]
\label{def:privatized-fisher-equilibrium}
An allocation \((\bbx_i^*,\mY^{i,*})_{i=1}^N\), a price vector \(\bbp^*\in\R_+^M\) for the original private goods, and price vectors \(\bbr_i^*\in\R_+^K\) for the buyer-indexed private copies of public goods form a privatized Fisher equilibrium with production if the following conditions hold.

\begin{enumerate}[(i)]
\item For every buyer \(i\),
\begin{equation}
\label{eq:privatized-buyer}
(\bbx_i^*,\mY^{i,*})
\in
\argmax_{\bbx_i\ge0,\;\mY^{i}\ge0}
\left\{
u_i(\bbx_i,\mY^{i}):
\langle \bbp^*,\bbx_i\rangle
+
\langle \bbr_i^*,\mY^{i}\rangle
\le B_i
\right\}.
\end{equation}

\item Writing \(\bar{\bbx}^*:=\sum_i\bbx_i^*\), the producer satisfies the Fisher production condition over aggregate original private output \(\bar{\bbx}\) and buyer-indexed copy outputs \((\mY^{i})_{i=1}^N\):
\begin{equation}
\label{eq:privatized-producer}
\left(\bar{\bbx}^*,(\mY^{i,*})_{i=1}^N\right)
\in
\argmax_{\bar{\bbx}\ge0,\;\mY^{i}\ge0,\;i\in[N]}
\left\{
\langle \bbp^*,\bar{\bbx}\rangle
+
\sum_{i=1}^N\langle \bbr_i^*,\mY^{i}\rangle
-
\widetilde G(\bar{\bbx},(\mY^{i})_{i=1}^N)
\right\}.
\end{equation}
\end{enumerate}
\end{definition}

\begin{theorem}[Privatization equivalence]
\label{thm:privatization-equivalence}
The mixed Fisher--Lindahl market and the privatized Fisher market have the following equilibrium correspondence.
\begin{enumerate}[(i)]
\item If \(\bigl((\bbx_i^*)_{i=1}^N,\bby^*,\bbp^*,(\bbq_i^*)_{i=1}^N\bigr)\) is a mixed Fisher--Lindahl equilibrium, then setting \(\mY^{i,*}:=\bby^*\) and \(\bbr_i^*:=\bbq_i^*\) gives a privatized Fisher equilibrium.

\item \noprotrusion If \(\bigl((\bbx_i^*,\mY^{i,*})_{i=1}^N,\bbp^*,(\bbr_i^*)_{i=1}^N\bigr)\) is a privatized Fisher equilibrium, then there exists \(\bby^*\in\R_+^K\) such that \(\mY^{i,*}=\bby^*\) for every \(i\in[N]\), and \(\bigl((\bbx_i^*)_{i=1}^N,\bby^*,\bbp^*,(\bbr_i^*)_{i=1}^N\bigr)\) is a mixed Fisher--Lindahl equilibrium.
\end{enumerate}
\end{theorem}

\begin{proof}
To prove (i), we first consider a mixed equilibrium and set \(\mY^{i,*}:=\bby^*\), \(\bbr_i^*:=\bbq_i^*\).  Buyer optimality in \eqref{eq:privatized-buyer} is exactly mixed buyer optimality in \eqref{eq:equilibrium-buyer-optimality}.  We verify producer optimality.
Let \(\bar{\bbq}^*:=\sum_i\bbq_i^*\). Now fix any \((\bar{\bbx},(\mY^i)_i)\) with finite privatized cost \(\widetilde G(\bar{\bbx},\mY)\), where \(\bar{\bbx}\) is the aggregate output of the original private goods and \(\mY^i\) is the output of buyer \(i\)'s public-good copies. By \eqref{eq:privatization-map}, there exists \(\boldsymbol{\eta}\in\R_+^K\) such that \(\mY^i=\boldsymbol{\eta}\) for every \(i\) and
\(
\widetilde G(\bar{\bbx},\mY)=G(\bar{\bbx},\boldsymbol{\eta}).
\)
Hence the privatized producer objective at this production plan equals
\(
\langle \bbp^*,\bar{\bbx}\rangle
+
\sum_i\langle \bbq_i^*,\boldsymbol{\eta}\rangle
-
G(\bar{\bbx},\boldsymbol{\eta})
=
\langle \bbp^*,\bar{\bbx}\rangle
+
\langle\bar{\bbq}^*,\boldsymbol{\eta}\rangle
-
G(\bar{\bbx},\boldsymbol{\eta}).
\)
Mixed producer optimality bounds this expression by \(\langle \bbp^*,\bar{\bbx}^*\rangle+\langle\bar{\bbq}^*,\bby^*\rangle-G(\bar{\bbx}^*,\bby^*)\), which equals the privatized producer objective at \((\bar{\bbx}^*,\Delta(\bby^*))\) by the definition of \(\widetilde G\). This proves privatized producer optimality and hence the first direction.

Conversely, to prove (ii), consider a privatized Fisher equilibrium. Since the original production cost has a finite point in the nonnegative producer domain, \eqref{eq:privatization-map} gives a finite-cost feasible production plan for the privatized producer. The equilibrium producer therefore cannot choose a production plan with infinite cost. Hence, by \eqref{eq:privatization-map}, there exists \(\bby^*\in\R_+^K\) such that \(\mY^{i,*}=\bby^*\) for every \(i\in[N]\) and
\(
\widetilde G(\bar{\bbx}^*,(\mY^{i,*})_i)=G(\bar{\bbx}^*,\bby^*).
\)
Write \(\bar{\bbr}^*:=\sum_i\bbr_i^*\).
We first verify buyers' optimality. Fix buyer \(i\). By finite production cost, the equilibrium copy block \(\mY^{i,*}\) is exactly \(\bby^*\). Therefore the privatized buyer problem \eqref{eq:privatized-buyer}, with \(\bbr_i^*\) identified as buyer \(i\)'s personalized public-good price, is exactly the mixed buyer problem. Thus \((\bbx_i^*,\bby^*)\) is mixed-buyer optimal at prices \((\bbp^*,\bbr_i^*)\).
It remains to verify mixed producer optimality. For any \((\bar{\bbx},\boldsymbol{\eta})\ge0\), the diagonal copy profile \(\Delta(\boldsymbol{\eta})\) satisfies
\(
\widetilde G(\bar{\bbx},\Delta(\boldsymbol{\eta}))
=
G(\bar{\bbx},\boldsymbol{\eta}).
\)
Moreover, since
\(
\sum_i\langle\bbr_i^*,\mY^{i,*}\rangle
=
\langle\bar{\bbr}^*,\bby^*\rangle,
\)
privatized producer optimality then implies
\[
\langle \bbp^*,\bar{\bbx}^*\rangle
+
\langle\bar{\bbr}^*,\bby^*\rangle
-
G(\bar{\bbx}^*,\bby^*)
\ge
\langle \bbp^*, \bar{\bbx}\rangle
+
\langle\bar{\bbr}^*,\boldsymbol{\eta}\rangle
-
G(\bar{\bbx},\boldsymbol{\eta}).
\]
Thus \((\bar{\bbx}^*,\bby^*)\) solves the mixed producer problem at aggregate public price \(\bar{\bbr}^*\). Together with mixed buyer optimality, this proves the second direction.
\end{proof}

\subsection{Publicizing Private Goods}
\label{sec:publicization}

Publicization reverses the representation used above. Private allocations are buyer-specific, whereas a pure Lindahl economy uses a single common allocation vector. We transform the commodity space as follows:
\begin{itemize}
\item The original public goods remain common public goods;
\item Each original private good is replaced by \(N\) buyer-indexed public coordinates, one for each buyer.
\end{itemize}
Formally, for these buyer-indexed public coordinates, write
\(
\mZ=(\mZ^1,\ldots,\mZ^N)\in\R_+^{NM},
\)
where \(\mZ^i=(Z^i_j)_{j\in[M]} \in\R_+^M\) records the amount of the original private goods assigned to buyer \(i\). The publicized output is \((\mZ,\bby)\), where the original public bundle \(\bby\) is retained as a common public-good bundle.
The publicized economy is therefore a Lindahl market with production consisting of the \(K\) original public goods and \(NM\) recipient-indexed coordinates for the original \(M\) private goods.

\paragraph{The Publicization Map.}
The transformed utility and production cost are defined as follows.
Let \(\widehat u_i\) and \(\widehat G\) denote, respectively, buyer \(i\)'s utility and the production cost in the publicized economy. For the original public bundle \(\bby\) and recipient-indexed public coordinates \(\mZ=(\mZ^1,\ldots,\mZ^N)\in\R_+^{NM}\), define
\begin{equation}
\label{eq:publicization-map}
\widehat u_i(\mZ,\bby) \triangleq u_i(\mZ^i,\bby),
\qquad
\widehat G(\mZ,\bby)
\triangleq
G\left(\sum_{h=1}^N \mZ^h,\bby\right).
\end{equation}
Thus \(\widehat u_i\) depends only on buyer \(i\)'s own recipient block and the common public bundle, while \(\widehat G\) first aggregates the recipient blocks and then evaluates the original production cost.
The transformation preserves the relevant regularity properties. In particular, \(\widehat u_i\) remains continuous, concave, coordinatewise nondecreasing, and locally nonsatiated whenever \(u_i\) has these properties. Moreover, since the aggregation map
\(
(\mZ,\bby)\longmapsto
\left(\sum_{h=1}^N\mZ^h,\bby\right)
\)
is linear, properness, lower semicontinuity, and convexity of \(G\) are inherited by \(\widehat G\).

At the production level, the two transformations treat recipient-indexed coordinates differently: privatization implements all public-copy blocks through one common bundle, whereas publicization sums the private-good blocks to preserve rivalry.

\paragraph{Price Constructions.}
The price correspondence under publicization is less direct than the quantity correspondence. Each recipient-indexed coordinate may carry personalized Lindahl prices in the publicized economy, whereas each original rival good has a single common Fisher price.
Let \(\widehat{\bbq}_i \in \R_+^{NM+K} \) denote buyer \(i\)'s full publicized Lindahl price vector: it contains prices for all buyer-indexed private-good coordinates and prices for the original public-good coordinates. We adopt the following two price transformations to prove the equilibrium correspondence.

\emph{Forward lift.} A mixed price system \((\bbp,(\bbq_i)_i)\) lifts directly to the publicized economy: buyer \(i\) faces the original private-good price only on her own recipient block and zero prices on the other recipient blocks:
\begin{equation}
\label{eq:direct-publicization-lift}
\widehat{\bbp}_i^{\,h}:=
\begin{cases}
\bbp, & h=i,\\
\boldzero, & h\ne i,
\end{cases}
\qquad
\widehat{\bbq}_i
:=
\bigl((\widehat{\bbp}_i^{\,h})_{h=1}^N,\bbq_i\bigr).
\end{equation}
Under this lift, buyer \(i\)'s publicized budget problem coincides with her mixed-market problem after identifying \(\mZ^i=\bbx_i\).

\emph{Reverse projection.} Starting from a general publicized Lindahl price system, we recover one common price for each original private good. Write
\(
\widehat{\bbq}_i
=
\bigl((\boldsymbol{\lambda}_i^h)_{h=1}^N,\bbr_i\bigr),
\
\boldsymbol{\Lambda}^h:=\sum_i\boldsymbol{\lambda}_i^h,
\)
where \(\boldsymbol{\Lambda}^h\) is the aggregate publicized price on block \(h\). We define the projected mixed prices by
\begin{equation}
\label{eq:projected-publicization-prices}
p_j:=\max_{h\in[N]}[\boldsymbol{\Lambda}^h]_j,
\qquad
\bbq_i:=\bbr_i .
\end{equation}
The projection assigns to each original private good the largest aggregate publicized price among its recipient-indexed coordinates.

\begin{theorem}[Publicization equivalence]
\label{thm:publicization-equivalence}
\label{thm:publicization-forward}
\label{thm:publicization-converse}
Under the identification \(\bbx_i=\mZ^i\), the mixed economy and its publicization have the same equilibrium allocations.
\begin{enumerate}[(i)]
\item If \(\bigl((\bbx_i^*)_{i=1}^N,\bby^*,\bbp^*,(\bbq_i^*)_{i=1}^N\bigr)\) is a mixed Fisher--Lindahl equilibrium, then \(\mZ^{i,*}:=\bbx_i^*\), together with the directly lifted prices \eqref{eq:direct-publicization-lift}, is a pure Lindahl equilibrium with production for the publicized economy \eqref{eq:publicization-map}.
\item If \(\bigl((\mZ^*,\bby^*),(\widehat{\bbq}_i^*)_{i=1}^N\bigr)\) is a pure Lindahl equilibrium with production for the publicized economy, then \(\bigl((\mZ^{i,*})_{i=1}^N,\bby^*,\bbp^*,(\bbq_i^*)_{i=1}^N\bigr)\), with projected prices given by \eqref{eq:projected-publicization-prices}, is a mixed Fisher--Lindahl equilibrium.  Moreover, the same publicized allocation is supported by the direct lift of these projected mixed prices.
\end{enumerate}
\end{theorem}

The key observation is that, since \(\widehat G\) depends on the recipient blocks only through their sum, reallocating a fixed aggregate private output across blocks changes revenue but not cost. Producer optimality therefore requires every positively supplied coordinate to attain the maximal aggregate price among the corresponding blocks, which justifies the price projection in \eqref{eq:projected-publicization-prices}.

\begin{proof}[Proof of \cref{thm:publicization-equivalence}]
Consider first the direct lift.  Under \eqref{eq:direct-publicization-lift}, buyer \(i\)'s publicized expenditure on \((\mZ,\bby)\) is \(\langle\bbp^*,\mZ^i\rangle+\langle\bbq_i^*,\bby\rangle\), because all blocks \(h\ne i\) have zero personalized price for buyer \(i\).  Since \(\widehat u_i(\mZ,\bby)=u_i(\mZ^i,\bby)\), buyer \(i\)'s publicized budget problem coincides with the mixed buyer problem after identifying \(\mZ^i=\bbx_i\).  The aggregate publicized price on every buyer-indexed private-good block is \(\bbp^*\), so the publicized producer objective is the mixed producer objective evaluated at the aggregate output \((\sum_h \mZ^h,\bby)\).  Therefore mixed buyer optimality and mixed producer optimality imply pure Lindahl optimality in the publicized economy.

For the converse, consider a publicized equilibrium and write \(\widehat{\bbq}_i^*=((\boldsymbol{\lambda}_i^{h,*})_{h=1}^N,\bbr_i^*)\).  Set \(\boldsymbol{\Lambda}^{h,*}:=\sum_i\boldsymbol{\lambda}_i^{h,*}\), define \(\bbp^*\) by \eqref{eq:projected-publicization-prices}, and set \(\bbq_i^*:=\bbr_i^*\).  Fix a buyer \(i\).  Since buyer \(i\)'s utility depends only on \(\mZ^i\) and \(\bby\), any bundle \((\bbx,\bbv)\) with \(\langle\boldsymbol{\lambda}_i^{i,*},\bbx\rangle+\langle \bbr_i^*,\bbv\rangle\le B_i\) can be embedded in the publicized budget set by assigning \(\bbx\) to buyer \(i\)'s block, assigning zero to all other buyer-indexed blocks, and assigning \(\bbv\) to the original public bundle.  Thus \((\mZ^{i,*},\bby^*)\) solves the reduced problem \(\max_{\bbx,\bbv\ge0}\{u_i(\bbx,\bbv):\langle\boldsymbol{\lambda}_i^{i,*},\bbx\rangle+\langle \bbr_i^*,\bbv\rangle\le B_i\}\).  Local nonsatiation implies that both the full publicized budget and this reduced budget bind at equilibrium.  Hence the reduced expenditure equals \(B_i\):
\[
\langle\boldsymbol{\lambda}_i^{i,*},\mZ^{i,*}\rangle+\langle \bbr_i^*,\bby^*\rangle=B_i.
\]
The full publicized expenditure is the reduced expenditure plus \(\sum_{h\ne i}\langle\boldsymbol{\lambda}_i^{h,*},\mZ^{h,*}\rangle\).  Since all prices and quantities are nonnegative and the full budget also equals \(B_i\), the cross charges must vanish:
\begin{equation}
\label{eq:publicization-cross-charges-zero}
\langle\boldsymbol{\lambda}_i^{h,*},\mZ^{h,*}\rangle=0
\qquad\text{for every }h\ne i .
\end{equation}

Next consider producer optimality.  Let \(\mR^*:=\sum_i \bbr_i^*\) and \(\bar{\bbx}^*:=\sum_h \mZ^{h,*}\).  For a fixed aggregate private output \(\boldsymbol{\xi}\), the maximum publicized revenue over all decompositions of \(\boldsymbol{\xi}\) is
\[
\max_{\substack{\mZ^h\ge0\\ \sum_h \mZ^h=\boldsymbol{\xi}}}
\sum_h\langle\boldsymbol{\Lambda}^{h,*},\mZ^h\rangle
=
\langle \bbp^*,\boldsymbol{\xi}\rangle,
\]
because each coordinate \(\xi_j\) can be assigned to a buyer-indexed block attaining the maximum in \eqref{eq:projected-publicization-prices}.  At the equilibrium aggregate output \(\bar{\bbx}^*\), the allocation \(\mZ^*\) attains this maximum; otherwise the producer could keep \(\bar{\bbx}^*\) and \(\bby^*\) fixed, change only the distribution of \(\bar{\bbx}^*\) across buyer-indexed blocks, and strictly increase revenue without changing cost.  Hence \(\sum_h\langle\boldsymbol{\Lambda}^{h,*},\mZ^{h,*}\rangle=\langle \bbp^*,\bar{\bbx}^*\rangle\).  Pure producer optimality in the publicized economy therefore implies, for every \((\boldsymbol{\xi},\boldsymbol{\eta})\ge0\),
\[
\langle \bbp^*,\bar{\bbx}^*\rangle+\langle \mR^*,\bby^*\rangle-G(\bar{\bbx}^*,\bby^*)
\ge
\langle \bbp^*,\boldsymbol{\xi}\rangle+\langle \mR^*,\boldsymbol{\eta}\rangle-G(\boldsymbol{\xi},\boldsymbol{\eta}).
\]
Equivalently, \((\bar{\bbx}^*,\bby^*)\) solves the mixed producer problem at prices \((\bbp^*,\mR^*)\).  Since \(\mR^*=\sum_i \bbr_i^*=\sum_i \bbq_i^*\), this is the mixed producer condition.

It remains to verify buyer optimality at the projected private price \(\bbp^*\).  Since \(p_j^*=\max_h[\boldsymbol{\Lambda}^{h,*}]_j\) and \(\boldsymbol{\Lambda}^{i,*}=\sum_\ell\boldsymbol{\lambda}_\ell^{i,*}\), we have \(\bbp^*\ge\boldsymbol{\lambda}_i^{i,*}\) coordinatewise.  Moreover, if \(Z^{i,*}_j>0\), then the producer-revenue equality above gives \([\boldsymbol{\Lambda}^{i,*}]_j=p_j^*\), while \eqref{eq:publicization-cross-charges-zero} gives \([\boldsymbol{\lambda}_\ell^{i,*}]_j=0\) for every \(\ell\ne i\).  Hence \([\boldsymbol{\lambda}_i^{i,*}]_j=p_j^*\) on the support of \(\mZ^{i,*}\).  Thus
\(\langle \bbp^*,\mZ^{i,*}\rangle=\langle\boldsymbol{\lambda}_i^{i,*},\mZ^{i,*}\rangle\).  The equilibrium bundle \((\mZ^{i,*},\bby^*)\) is therefore affordable at \((\bbp^*,\bbq_i^*)\).  Conversely, every bundle affordable at \((\bbp^*,\bbq_i^*)\) is affordable in the reduced problem because \(\bbp^*\ge\boldsymbol{\lambda}_i^{i,*}\) and \(\bbq_i^*=\bbr_i^*\).  Reduced optimality then implies mixed buyer optimality.

The direct-lift statement in part (ii) follows from the mixed equilibrium just established.  Under the directly lifted prices constructed from \((\bbp^*,(\bbq_i^*)_i)\), buyer \(i\)'s publicized problem coincides with the mixed buyer problem, and the publicized producer objective coincides with the mixed producer objective evaluated at \((\sum_h \mZ^h,\bby)\).  Hence the same allocation \((\mZ^*,\bby^*)\) is supported by the directly lifted prices.
\end{proof}

\subsection{Team-Good Economies}
\label{subsec:team-goods}

The publicization construction suggests a natural extension from buyer-specific to group-specific allocations. Rivalry of the original private goods is preserved because the corresponding blocks enter the production cost only through their sum. Keeping this production structure, we may instead allow several buyers to share the same assigned block. This corresponds to a \emph{team good}: a good that is shared within the receiving team but rival across teams.

A team-good economy can be formally defined as follows. Let \(\mathcal A=\{A_1,\ldots,A_L\}\) be a fixed partition of the buyer set, and let \(g(i)\in[L]\) denote buyer \(i\)'s team. For each team \(\tau\in[L]\), let \(\mZ^\tau=(Z^\tau_j)_{j\in[M]}\in\R_+^M\)
denote the bundle assigned to that team.
All buyers \(i\) with \(g(i)=\tau\) consume \(\mZ^\tau\), while different teams compete for aggregate production because the cost depends on \(\sum_{\tau=1}^L\mZ^\tau\).
Buyer \(i\)'s utility is thus \(u_i(\mZ^{g(i)},\bby)\), where \(\bby\in\R_+^K\) denotes the ordinary public goods, and the producer cost is \(G(\sum_{\tau=1}^L \mZ^\tau,\bby)\).

The corresponding price system has two layers. First, each team good has a common scarcity price \(\bbp\in\R_+^M\), received by the producer for a unit of the good regardless of which team receives it. Then within each team \(\tau\), this common price is decomposed into personalized Lindahl shares \((\boldsymbol{\theta}_i)_{i:g(i)=\tau}\), satisfying \(\sum_{i:g(i)=\tau}\boldsymbol{\theta}_i=\bbp\). Buyer \(i\) pays only the personalized share \(\boldsymbol{\theta}_i\) for the bundle assigned to her team, together with the personalized public-good price \(\bbq_i\) for \(\bby\).

\begin{definition}[Team-good equilibrium]
\label{def:team-good-equilibrium}
A tuple
\[
\mathcal E_{\mathcal A}
:=
\bigl((\mZ^{\tau,*})_{\tau=1}^L,\bby^*,\bbp^*,(\boldsymbol{\theta}_i^*,\bbq_i^*)_{i=1}^N\bigr),
\]
where \(\bbp^*\in\R_+^M\) is a common team-good price, \(\boldsymbol{\theta}_i^*\in\R_+^M\) is buyer \(i\)'s personalized share of that price for the team goods assigned to buyer \(i\)'s team, and \(\bbq_i^*\in\R_+^K\) is buyer \(i\)'s personalized price vector for the common public goods, is a \emph{team-good equilibrium with production} if the following conditions hold.

\begin{enumerate}[(i)]
\item Personalized team-good prices add up to the common team-good price within every team:
\begin{equation}
\label{eq:team-good-price-aggregation}
\sum_{i:g(i)=\tau}\boldsymbol{\theta}_i^*=\bbp^*
\qquad
\text{for every }\tau\in[L].
\end{equation}

\item For every buyer \(i\),
\begin{equation}
\label{eq:team-good-buyer}
(\mZ^{g(i),*},\bby^*)
\in
\argmax_{\bbz\ge0,\;\bbv\ge0}
\left\{
u_i(\bbz,\bbv):
\langle\boldsymbol{\theta}_i^*,\bbz\rangle+\langle \bbq_i^*,\bbv\rangle\le B_i
\right\}.
\end{equation}

\item Writing \(\bar{\bbq}^*:=\sum_i\bbq_i^*\), the producer satisfies
\begin{equation}
\label{eq:team-good-producer}
((\mZ^{\tau,*})_{\tau=1}^L,\bby^*)
\in
\argmax_{\substack{\mW^\tau\ge0,\;\tau\in[L]\\ \bbv\ge0}}
\left\{
\sum_{\tau=1}^L\langle \bbp^*,\mW^\tau\rangle
+
\langle\bar{\bbq}^*,\bbv\rangle
-
G\left(\sum_{\tau=1}^L \mW^\tau,\bbv\right)
\right\}.
\end{equation}
\end{enumerate}
\end{definition}

\paragraph{Publicized Lindahl Representation.}
Publicization provides an equivalent pure Lindahl representation of the primitive team-good equilibrium, avoiding direct treatment of its two-layer price system. To obtain it, treat each team-specific coordinate \(Z^\tau_j\) as a public commodity. The publicized economy has utility and cost
\begin{equation}
\label{eq:team-publicization-map}
\widehat u_i^{\mathcal A}(\mZ,\bby):=u_i(\mZ^{g(i)},\bby),
\qquad
\widehat G^{\mathcal A}(\mZ,\bby):=G\left(\sum_{\tau=1}^L \mZ^\tau,\bby\right).
\end{equation}
Within-team sharing is therefore represented on the consumption side, whereas rivalry across teams remains encoded on the production side through the aggregate \(\sum_\tau \mZ^\tau\).

As in \cref{thm:publicization-equivalence}, a team-good price system lifts to the publicized economy by assigning buyer $i$ the price $\boldsymbol{\theta}_i$ on her own team block, zero on all other team blocks, and $\bbq_i$ on the common public goods:
\begin{equation}
\label{eq:team-direct-publicization-lift}
\boldsymbol{\lambda}_i^\tau
:=
\begin{cases}
\boldsymbol{\theta}_i, & \tau=g(i),\\
\boldzero, & \tau\neq g(i),
\end{cases}
\qquad
\widehat{\bbq}_i^{\mathcal A}
:=
\bigl((\boldsymbol{\lambda}_i^\tau)_{\tau=1}^L,\bbq_i\bigr).
\end{equation}
Under this lift, buyer $i$'s expenditure is $\langle\boldsymbol{\theta}_i,\mZ^{g(i)}\rangle +\langle\bbq_i,\bby\rangle$, while the aggregate price on every team block $\tau$ is $\sum_{i:g(i)=\tau}\boldsymbol{\theta}_i=\bbp$.
Hence the publicized producer faces the same common scarcity price on each team block as in the primitive team-good economy.

\begin{lemma}[Team-good publicization equivalence]
\label{lem:team-publicization-equivalence}
The team-good economy and the publicized pure Lindahl economy defined in \eqref{eq:team-publicization-map} have the same equilibrium allocations.
\end{lemma}

The forward price correspondence is given by \eqref{eq:team-direct-publicization-lift}. Conversely, for a publicized price system with aggregate price $\boldsymbol{\Lambda}^{\tau,*}$ on team block $\tau$, the common team-good price is recovered coordinatewise by \(
    p_j^*:=\max_{\tau\in[L]}[\boldsymbol{\Lambda}^{\tau,*}]_j,
\)
and there exist personalized within-team Lindahl shares $\boldsymbol{\theta}_i^*$ summing to $\bbp^*$ on every team that support the same allocation.
The detailed proof and construction of the shares are given in Appendix~\ref{app:team-publicization}.

\section{Planner Characterization of Equilibrium}
\label{sec:planner}

This section gives a planner characterization of mixed Fisher–Lindahl equilibria with convex production. We first establish the result for pure Lindahl economies and then transfer it to mixed-good economies through publicization. The resulting program retains the weighted Nash-welfare objective while incorporating the convex production cost directly.

\paragraph{Pure Lindahl Economy with Production. }

In a pure Lindahl economy, every buyer consumes the same public-good vector \(\bby\in\R_+^K\), and the producer supplies that vector at cost \(G(\bby)\).
Throughout this section, utilities are homogeneous of degree one: \(u_i(\lambda\bby)=\lambda u_i(\bby)\) for every buyer \(i\) and every \(\lambda\ge0\).

Importantly, the production cost \(G\) need not be homogeneous. Homogeneity of $u_i$ is used on the buyer side to convert supporting utility supergradients into personalized monetary prices consistent with the buyers' budgets. On the producer side, convexity of \(G\) is sufficient: the aggregate Lindahl price must support the constrained production problem through the subdifferential of \(G\) and the normal cone of the nonnegative production domain. This asymmetry leads to the following \emph{cost-adjusted weighted Nash program}
\begin{equation}
\label{eq:pure-planner}
\max_{\bby\in\R_+^K}
\left\{
\sum_{i=1}^N B_i\log u_i(\bby)-G(\bby)
\right\},
\end{equation}
where \(\log0:=-\infty\). Let \(\mathcal C_L:=\R_+^K\) denote the nonnegative producer domain in the pure Lindahl case.
We say that the \emph{pure planner Slater condition} holds if there exists \(\bby^0\in\R_+^K\) such that
\[
u_i(\bby^0)>0 \quad \text{for every } i\in[N],
\qquad
\bby^0\in\operatorname{ri}(\operatorname{dom}G)\cap\operatorname{ri}(\mathcal C_L).
\]
This is the standard relative-interior qualification used in the KKT characterization of \eqref{eq:pure-planner}.

\begin{theorem}[Pure Lindahl planner characterization]
\label{thm:main}
\label{thm:pure-lindahl-planner}
Assume homogeneous utilities and the pure planner Slater condition stated above. For any feasible \(\bby^*\in\R_+^K\), \space
the following are equivalent:
\begin{enumerate}
\item \(\bby^*\) solves \eqref{eq:pure-planner};
\item there exist personalized Lindahl price vectors \(\bbq_1^*,\dots,\bbq_N^*\in\R_+^K\) such that \(\bigl(\bby^*,(\bbq_i^*)_{i=1}^N\bigr)\) is a pure Lindahl equilibrium with production.
\end{enumerate}
\end{theorem}

Under either condition, \(u_i(\bby^*)>0\) for every \(i\). The proof identifies the KKT conditions of \eqref{eq:pure-planner} with buyer and producer optimality. Homogeneity converts utility supergradients into personalized Lindahl prices with the appropriate budget normalization. Their aggregate $\bar{\bbq}^*:=\sum_i\bbq_i^*$ satisfies
\[
\bar{\bbq}^*\in \partial G(\bby^*)+N_{\R_+^K}(\bby^*),
\]
which is exactly the producer's profit-maximization condition. Conversely, buyer and producer optimality recover the same KKT system. The details are given in Appendix~\ref{app:planner-kkt}.

\paragraph{Mixed-Good Economy with Production.}

We now transfer \cref{thm:pure-lindahl-planner} through publicization. Recall from \cref{sec:publicization}
that the publicized economy has common allocation $(\mZ,\bby)$, utilities
\(
\widehat u_i(\mZ,\bby)=u_i(\mZ^i,\bby)\) and cost \(\widehat G(\mZ,\bby)
=
G\!\left(\sum_{i=1}^N \mZ^i,\bby\right).
\)
Under the identification $\mZ^i=\bbx_i$, its planner program becomes
\begin{equation}
\label{eq:planner}
\max_{\substack{\bbx_i\in\R_+^M,\; i\in[N]\\ \bby\in\R_+^K}}
\left\{
\sum_{i=1}^N B_i\log u_i(\bbx_i,\bby)
-
G\!\left(\sum_{i=1}^N \bbx_i,\bby\right)
\right\}.
\end{equation}

Thus private outputs enter the production cost through their aggregate \(\sum_{i=1}^N \bbx_i\), whereas the common public bundle \(\bby\) is produced only once.
Publicization also transfers the relative-interior qualification required by \cref{thm:pure-lindahl-planner}. We say that the \emph{mixed planner Slater condition} holds if there exists a mixed allocation $((\bbx_i^0)_{i=1}^N,\bby^0)$ such that, writing $\bar{\bbx}^0:=\sum_{i=1}^N\bbx_i^0$,
\[
u_i(\bbx_i^0,\bby^0)>0 \quad \text{for every } i\in[N],
\qquad
(\bar{\bbx}^0,\bby^0)
\in
\operatorname{ri}(\operatorname{dom}G)
\cap
\operatorname{ri}(\R_+^{M+K}).
\]
This condition implies the pure planner Slater condition after publicization.

\begin{corollary}[Mixed Fisher--Lindahl planner characterization]
\label{cor:mixed-planner-publicization}
In the mixed Fisher--Lindahl economy of \cref{sec:model}, assume homogeneous utilities and the mixed planner Slater condition stated above. For any feasible \((\bbx^*,\bby^*)\), the following are equivalent:
\begin{enumerate}
\item \((\bbx^*,\bby^*)\) solves \eqref{eq:planner}
\item there exist a common private-good price vector \(\bbp^*\in\R_+^M\) and personalized public-good price vectors \(\bbq_1^*,\dots,\bbq_N^*\in\R_+^K\) such that \(\bigl((\bbx_i^*)_{i=1}^N,\bby^*,\bbp^*,(\bbq_i^*)_{i=1}^N\bigr)\) is a mixed Fisher--Lindahl equilibrium with production.
\end{enumerate}
\end{corollary}

\begin{proof}
Under the identification $\mZ^i=\bbx_i$, the mixed planner problem
\eqref{eq:planner} is exactly the pure planner problem of the publicized
economy.
It remains to verify the pure planner Slater condition. Fix any
$\varepsilon\in(0,1)$ and define
\(
\widetilde{\mZ}^i
:=
(1-\varepsilon)\bbx_i^0
+
\varepsilon\frac{\bar{\bbx}^0}{N}.
\)
Then
\(
\sum_{i=1}^N\widetilde{\mZ}^i=\bar{\bbx}^0.
\)
Since
\(
(\bar{\bbx}^0,\bby^0)
\in
\operatorname{ri}(\R_+^{M+K}),
\)
we have $\bar{\bbx}^0\gg0$ and $\bby^0\gg0$, and hence
$\widetilde{\mZ}^i\gg0$ for every $i$. Therefore
\(
(\widetilde{\mZ},\bby^0)
\in
\operatorname{ri}(\R_+^{NM+K}).
\)
Moreover, by concavity and nonnegativity,
\(
\widehat u_i(\widetilde{\mZ},\bby^0)
=
u_i(\widetilde{\mZ}^i,\bby^0)
\ge
(1-\varepsilon)u_i(\bbx_i^0,\bby^0)
>0
\ \text{for every }i.
\)
Let
\(
A(\mZ,\bby)
:=
\left(\sum_{i=1}^N\mZ^i,\bby\right).
\)
Then $A$ is surjective and linear and
$\operatorname{dom}\widehat G=A^{-1}(\operatorname{dom}G)$.
For a surjective linear map,
\(
\operatorname{ri}\!\left(A^{-1}(C)\right)
=
A^{-1}(\operatorname{ri}C)
\)
for every nonempty convex set $C$. Since
\(
A(\widetilde{\mZ},\bby^0)
=
(\bar{\bbx}^0,\bby^0)
\in
\operatorname{ri}(\operatorname{dom}G),
\)
it follows that
\(
(\widetilde{\mZ},\bby^0)
\in
\operatorname{ri}(\operatorname{dom}\widehat G).
\)
Thus the pure planner Slater condition holds for the publicized economy.
By \cref{thm:pure-lindahl-planner}, its planner optima are exactly its
pure Lindahl equilibrium allocations. By
\cref{thm:publicization-equivalence}, these are exactly the mixed
Fisher--Lindahl equilibrium allocations under the identification
$\bbx_i=\mZ^i$.
\end{proof}

\paragraph{Applications: Team-Goods and Arctic Auctions.}
We record two direct consequences of the planner characterization for models represented through publicization.

\emph{Team goods.}
The team-publicized economy in \eqref{eq:team-publicization-map} is a pure Lindahl economy with production. Thus \cref{thm:pure-lindahl-planner} applies once the corresponding relative-interior condition is verified.
We use the following \emph{team planner Slater condition}: there exists \((\mZ^0,\bby^0)\) such that
\[
u_i(\mZ^{g(i),0},\bby^0)>0 \quad \text{for every } i\in[N],
\qquad
\left(\sum_{\tau=1}^L \mZ^{\tau,0},\bby^0\right)
\in
\operatorname{ri}(\operatorname{dom}G)
\cap
\operatorname{ri}(\R_+^{M+K}).
\]

\begin{corollary}[Team-good planner characterization]
\label{cor:team-goods-planner}
Consider the team-good economy of \cref{def:team-good-equilibrium}. Assume homogeneous utilities and the team planner Slater condition stated above. Then the solutions of
\begin{equation}
\label{eq:team-planner}
\max_{\substack{\mZ^\tau\in\R_+^M,\;\tau\in[L]\\ \bby\in\R_+^K}}
\left\{
\sum_{i=1}^N B_i\log u_i(\mZ^{g(i)},\bby)
-
G\left(\sum_{\tau=1}^L \mZ^\tau,\bby\right)
\right\}
\end{equation}
are exactly the allocations that can be supported as team-good Lindahl equilibria with production.
In such an equilibrium, there is a common team-good price \(\bbp^*\) and personalized shares satisfying
\(
\sum_{i:g(i)=\tau}\boldsymbol{\theta}_i^*=\bbp^*
\
\text{for every } \tau\in[L].
\)
\end{corollary}

\begin{proof}
\noprotrusion Apply \cref{thm:pure-lindahl-planner} to the team-publicized economy
in~\eqref{eq:team-publicization-map}. The Slater transfer is the mixed-good
argument with the $N$ recipient blocks replaced by the $L$ team blocks:
writing $\bar{\mZ}^0:=\sum_{\tau=1}^L \mZ^{\tau,0}$, fix any
$\varepsilon\in(0,1)$ and set
\(
    \widetilde{\mZ}^{\tau}
    :=
    (1-\varepsilon)\mZ^{\tau,0}
    +\varepsilon\bar{\mZ}^0/L .
\)
The same strict-positivity and relative-interior arguments as in the proof of \cref{cor:mixed-planner-publicization}, applied to $(\mZ,\bby)\mapsto(\sum_{\tau}\mZ^\tau,\bby)$, establish the pure planner Slater condition.
The result follows from \cref{thm:pure-lindahl-planner} and \cref{lem:team-publicization-equivalence}.
\end{proof}

\emph{Arctic Auctions with Convex Production.}
As in \cref{sec:model}, embed an Arctic Auctions instance by adjoining retained numeraire $s_i$ as a private good, with \(
\widetilde u_i((\bbx_i,s_i),\bby)
=
v_i(\bbx_i,\bby)+s_i,
\)
and
\(
\widetilde G((\boldsymbol{\xi},\sigma),\boldsymbol{\eta})
=
G(\boldsymbol{\xi},\boldsymbol{\eta})+\sigma.
\)
We use the following \emph{augmented planner Slater condition}: there exists
$(\bbx^0,s^0,\bby^0)$ such that
\[
v_i(\bbx_i^0,\bby^0)+s_i^0>0,\quad s_i^0>0
\quad \text{for every } i\in[N],
\qquad
\left(\sum_{i=1}^N\bbx_i^0,\bby^0\right)
\in
\operatorname{ri}(\operatorname{dom}G)
\cap
\operatorname{ri}(\R_+^{M+K}).
\]

\begin{corollary}[Arctic Auctions with convex production]
\label{cor:arctic-auctions-production}
Consider an Arctic Auctions instance and its augmented mixed-good economy defined in \cref{sec:model}. Assume that each $v_i$ satisfies the maintained preference assumptions and is homogeneous of degree one, and that the augmented utility $v_i(\bbx_i,\bby)+s_i$ is nonnegative on the augmented consumption set. Assume also the augmented planner Slater condition. Then the solutions of
\begin{equation}
\label{eq:arctic-planner}
\max_{\substack{\bbx_i\in\R_+^M,\;s_i\ge0,\;i\in[N]\\ \bby\in\R_+^K}}
\left\{
\sum_{i=1}^N B_i\log\bigl(v_i(\bbx_i,\bby)+s_i\bigr)
-
G\left(\sum_{i=1}^N \bbx_i,\bby\right)
-
\sum_{i=1}^N s_i
\right\}
\end{equation}
are exactly the allocations that can be supported as equilibria of the augmented mixed Fisher--Lindahl economy with normalized numeraire price one.
\end{corollary}

\begin{proof}
Apply \cref{cor:mixed-planner-publicization} to the augmented economy with \(M+1\) private goods.
Its planner program is exactly \eqref{eq:arctic-planner}, since \(\sum_i s_i\) is the production cost of the added numeraire good. Hence its solutions are exactly the augmented equilibrium allocations, which by \cref{prop:numeraire-augmentation} are exactly those supportable with numeraire price one.
\end{proof}

\section{Core Stability with Convex Production}
\label{sec:core}

This section studies coalitional stability of mixed Fisher--Lindahl equilibria with convex production.
We first show that the most direct extension of the classical Lindahl blocking criterion can have an empty core under general production, and then introduce a production-sensitive notion that scales a coalition’s access to the technology. Detailed proofs are collected in Appendix~\ref{app:core-proofs}.

We use the weak-core convention: every member of a blocking coalition must be strictly better off. For a nonempty coalition \(S\subseteq[N]\), write \(B(S):=\sum_{i\in S}B_i,\) and let \(B:=\sum_{i=1}^N B_i.\)
A deviation by coalition \(S\) consists of private bundles \((\bbx_i')_{i\in S}\) and a common public bundle \(\bby'\). We write
\(
\bar{\bbx}_S':=\sum_{i\in S}\bbx_i'
\)
for the aggregate private output required by the deviation. A mixed allocation \(((\bbx_i)_{i=1}^N,\bby)\) is feasible if \(\bbx_i\in\mathbb R_+^M\), \(\bby\in\mathbb R_+^K\), and \(G(\bar{\bbx},\bby)<+\infty\), where \(\bar{\bbx}:=\sum_i\bbx_i\).

The standard Lindahl blocking test suggests the following natural cost-feasible extension: the deviation is affordable to coalition \(S\) whenever
\begin{equation}
\label{eq:cost-feasible-blocking-test}
G(\bar{\bbx}_S',\bby')\le B(S).
\end{equation}
When there are no private goods and \(G(\bby)=\langle\boldsymbol 1,\bby\rangle\), this is exactly the conventional Lindahl affordability condition. For general production, however, the coalition’s purchasing power shrinks from \(B\) to \(B(S)\), whereas its access to capacity constraints encoded by \(G\) does not shrink at all. The following example shows that, under this unscaled-access criterion, the resulting core may be empty.

\begin{example}[Failure of the direct cost-feasible extension]
\label{ex:cost-feasible-blocking-failure}
Let \(N=K=2\), \(B_1=B_2=1\), \(u_1(\bby)=y_1\), and \(u_2(\bby)=y_2\). Let
\(
C:=\{\bby\in\mathbb R_+^2:y_1+y_2\le 1\},
\)
and set \(G(\bby)=y_1+y_2\) for \(\bby\in C\) and \(G(\bby)=+\infty\) otherwise. Under \eqref{eq:cost-feasible-blocking-test}, every feasible allocation is blocked. Indeed, every \(\bby\in C\) has either \(y_1<1\) or \(y_2<1\). In the first case buyer \(1\) blocks with \(\bby'=(1,0)\); in the second, buyer \(2\) blocks with \(\bby'=(0,1)\). In either case the deviating singleton pays cost one and strictly improves.
\end{example}

\cref{ex:cost-feasible-blocking-failure} is the publicized analogue of the familiar Fisher-market obstruction: if every proper coalition retains access to the full aggregate capacity, it may receive more resources per member than in the original economy.
Nevertheless, the publicized economy admits the symmetric Lindahl equilibrium \(\bby^*=(1/2,1/2)\), supported by \(\bbq_1^*=(2,0)\) and \(\bbq_2^*=(0,2)\).
At these prices, the producer earns profit $\langle \bar{\bbq}^*, \bby^*\rangle - G(\bby^*) = 1$.
Thus the direct blocking test ignores both proportional access to scarce capacity and the scarcity rent generated by that capacity.

\paragraph{Surplus-inclusive proportional access.}
We account for both effects by letting a coalition $S$ choose a scale $\beta\in(0,1]$ and interpret its deviation $((\bbx_i')_{i\in S},\bby')$ as the $\beta$-share of the whole-economy production plan
\(
\left({\bar{\bbx}'_S}/\beta,{\bby'}/\beta\right),
\)
with corresponding whole-economy budget $B(S)/\beta$.
The scale \(\beta\) specifies technology access and need not equal \(B(S)/B\). We call budget minus production cost the \emph{surplus} of a plan and require the scaled plan's surplus to cover the benchmark surplus $B-G(\bar{\bbx},\bby)$ at the tested allocation.

\begin{definition}[Surplus-inclusive proportional weak core]
\label{def:proportional-block}
\label{def:proportional-core}
\label{def:mixed-proportional-core}
A feasible mixed allocation \(((\bbx_i)_{i=1}^N,\bby)\) lies in the \emph{surplus-inclusive proportional weak core} if there do not exist a nonempty coalition \(S\subseteq[N]\), private bundles \(\bbx_i'\in\mathbb R_+^M\) for \(i\in S\), a public bundle \(\bby'\in\mathbb R_+^K\), and a scale \(\beta\in(0,1]\) such that, with \(\bar{\bbx}_S':=\sum_{i\in S}\bbx_i'\),
\begin{equation}
\label{eq:proportional-core-block}
B-G(\bar{\bbx},\bby)
\le
\frac{B(S)}{\beta}
-G\!\left(\frac{\bar{\bbx}_S'}{\beta},\frac{\bby'}{\beta}\right),
\end{equation}
and
\(
u_i(\bbx_i',\bby')>u_i(\bbx_i,\bby)
\) for every \(i\in S\).
When such a coalition, deviation, and scale exist, we say that \(S\) surplus-inclusively proportionally blocks the tested allocation.
\end{definition}

Equivalently, after multiplying by \(\beta\), the coalition's payment includes the scaled production cost and a \(\beta\)-share of the benchmark surplus:
\begin{equation}
\label{eq:proportional-core-payment}
\beta G\!\left(\frac{\bar{\bbx}_S'}{\beta},\frac{\bby'}{\beta}\right)
+\beta\bigl(B-G(\bar{\bbx},\bby)\bigr)
\le B(S).
\end{equation}
At a mixed Fisher--Lindahl equilibrium, budget exhaustion gives
\(
B-G(\bar{\bbx}^*,\bby^*) = \langle \bbp^*, \bar{\bbx}^*\rangle + \langle \bar{\bbq}^*, \bby^*\rangle - G(\bar{\bbx}^*,\bby^*),
\)
so the benchmark surplus is exactly the equilibrium producer profit.
Since the coalition may choose any $\beta\in(0,1]$, membership rules out deviations at every fixed scale, including $\beta=1$ and the budget-share scale $\beta=B(S)/B$.

\paragraph{Recovery of classical core notions.}
The surplus-inclusive proportional weak core recovers the usual core in fixed-supply Fisher markets and the conventional weak-core blocking condition at unit-cost Lindahl equilibria.

\emph{Fixed-supply Fisher market.} Suppose \(K=0\) and \(G=I_{\mathcal X}\), where
\(\mathcal X\subseteq\mathbb R_+^M\) is closed and convex with
\(\boldsymbol 0\in\mathcal X\). For a feasible tested allocation,
\eqref{eq:proportional-core-block} holds at some
\(\beta\in(0,1]\) if and only if
\[
    \frac{\bar{\bbx}_S'}{\beta}\in\mathcal X
    \qquad\text{and}\qquad
    \beta B\le B(S).
\]
Writing \(\alpha_S:=B(S)/B\), convexity of \(\mathcal X\) and
\(\boldsymbol 0\in\mathcal X\) make this equivalent to
\(
    \bar{\bbx}_S'\in\alpha_S\mathcal X.
\)
In particular, for the standard Fisher market with supply
\(\mathbf s\in\mathbb R_+^M\),
\(\mathcal X=\{\bar{\bbx}:\boldsymbol 0\le\bar{\bbx}\le\mathbf s\}\),
and the condition becomes
\(
    \sum_{i\in S}\bbx_i'\le \alpha_S\mathbf s,
\)
the usual proportional supply condition.

\emph{Unit-cost Lindahl market.} Suppose $M=0$ and
\(
G(\bby)=\langle\mathbf{1},\bby\rangle.
\)
At a Lindahl equilibrium, zero producer profit and budget exhaustion give $B - G(\bby^*) = 0$. For linear cost, $G\!\left(\bby' / \beta \right) = G( \bby') / \beta$. Hence \eqref{eq:proportional-core-block}
holds for some $\beta\in(0,1]$ if and only if
\[
G(\bby')=\langle\mathbf{1},\bby'\rangle\le B(S).
\]
Thus, at a unit-cost Lindahl equilibrium, \cref{def:proportional-block} reduces exactly to the conventional weak-core condition.

\begin{theorem}[Surplus-inclusive proportional core stability]
\label{thm:proportional-core}
\label{cor:mixed-proportional-core}
Every mixed Fisher–Lindahl equilibrium allocation lies in the surplus-inclusive proportional weak core.
\end{theorem}

The proof is the standard price-support contradiction under general production. Strict improvement implies
\(
B(S) < \langle \bbp^*, {\bar \bbx}_S' \rangle + \langle {\bar \bbq} ^*, \bby' \rangle.
\)
Producer optimality applied to the scaled plan \((\bar \bbx'_S/\beta,\bby'/\beta)\), together with equilibrium affordability, gives the reverse weak inequality whenever \eqref{eq:proportional-core-block} holds. The argument does not rely on homogeneity.

\cref{thm:proportional-core} also yields stability under the direct cost-feasible criterion whenever equilibrium producer profit is nonpositive. Local nonsatiation implies budget exhaustion, so \(B-G(\bar{\bbx}^*,\bby^*)\le0\); hence any deviation with \(G(\bar{\bbx}'_S,\bby')\le B(S)\) satisfies \eqref{eq:proportional-core-block} at \(\beta=1\). This applies to the unit-cost Lindahl model and, more generally, to degree-one homogeneous production on a conic effective domain: scaling the equilibrium production plan by \(t>0\) scales producer profit by \(t\), so producer optimality forces zero profit.

\begin{corollary}[Nonpositive profit and homogeneous production]
\label{thm:zero-profit-cost-feasible}
\label{cor:zero-profit-cost-feasible}
\label{cor:homogeneous-cost-zero-profit}
Let
\(
    \mathcal E^*
    :=
    ((\bbx_i^*)_{i=1}^N,\bby^*,\bbp^*,(\bbq_i^*)_{i=1}^N)
\)
be a mixed Fisher--Lindahl equilibrium with production.
If producer profit is nonpositive, i.e.,
\[
    \langle\bbp^*,\bar{\bbx}^*\rangle
    +\langle\bar{\bbq}^{\,*},\bby^*\rangle
    -G(\bar{\bbx}^*,\bby^*)
    \le0,
\]
then there do not exist a nonempty coalition \(S\subseteq[N]\) and a
deviation \(((\bbx_i')_{i\in S},\bby')\) such that
\[
    G(\bar{\bbx}_S',\bby')\le B(S)
\qquad
\text{and}
\qquad
    u_i(\bbx_i',\bby')
    >
    u_i(\bbx_i^*,\bby^*)
    \text{ for every }i\in S.
\]

In particular, the same conclusion holds if the effective nonnegative producer domain
\(
    \operatorname{dom}(G+I_{\mathcal C})
\)
is a cone and the production cost \(G\) is homogeneous of degree one, \emph{i.e.},
\(
    G(\lambda\bar{\bbx},\lambda\bby)
    =
    \lambda G(\bar{\bbx},\bby)
\)
for every \(\lambda>0\) and every
\((\bar{\bbx},\bby)\in
\operatorname{dom}(G+I_{\mathcal C})\).
\end{corollary}

\paragraph{Team-good core stability.}
The same core notion extends naturally to team-good economies.
Recall that $\mathcal{A}=\{A_1,\ldots,A_L\}$ is the fixed partition of buyers into teams.
For a nonempty coalition $S\subseteq[N]$, let
\(
\mathcal{T}(S):=\{\tau\in[L]:S\cap A_\tau\neq\varnothing\}.
\)
The coalition inherits the partition induced by $\mathcal{A}$ on $S$: members of $S\cap A_\tau$ may separate from the remaining members of $A_\tau$ and share a new team bundle $\mW^\tau$, but buyers from different original teams cannot form a new sharing group.

Consider a feasible team-good allocation
\(
\bigl((\mZ^\tau)_{\tau=1}^L,\bby\bigr),
\
\bar \mZ:=\sum_{\tau=1}^L \mZ^\tau .
\)
A deviation by $S$ consists of team bundles $(\mW^\tau)_{\tau\in\mathcal{T}(S)}$ with $\mW^\tau\in\mathbb R_+^M$ for every $\tau\in\mathcal{T}(S)$, and a common public bundle $\bbv\in\mathbb R_+^K$.
Writing
\(
\bar \mW_S:=\sum_{\tau\in\mathcal{T}(S)}\mW^\tau,
\)
we say that $S$ surplus-inclusively proportionally blocks the allocation if,
for some $\beta\in(0,1]$,
\[
B-G(\bar \mZ,\bby)
\le
\frac{B(S)}{\beta}
-
G\left(
\frac{\bar \mW_S}{\beta},
\frac{\bbv}{\beta}
\right)
\quad \text{and} \quad
u_i(\mW^{g(i)},\bbv)>u_i(\mZ^{g(i)},\bby)
\ \
\text{for every }i\in S.
\]
A feasible team-good allocation lies in the
\emph{team-good surplus-inclusive proportional weak core} if no such blocking
coalition exists.

\begin{corollary}[Team-good core stability]
\label{cor:team-core-stability}
Every team-good equilibrium with production lies in the team-good
surplus-inclusive proportional weak core.
\end{corollary}

The conclusions of \cref{cor:zero-profit-cost-feasible} for nonpositive profit and homogeneous production carry over to team-good equilibria.
The proof follows the same price-support argument as \cref{thm:proportional-core}.
For each represented team $\tau$, the coalition's personalized team-good prices
satisfy
\(
\sum_{i\in S\cap A_\tau}\boldsymbol{\theta}_i^*
\le
\sum_{i\in A_\tau}\boldsymbol{\theta}_i^*
=
\bbp^*,
\)
while $\sum_{i\in S}\bbq_i^*\le\bar{\bbq}^*$.
Thus strict improvement yields the same coalition-expenditure lower bound as in the mixed economy, and producer optimality gives the corresponding upper bound for the scaled production plan.

\section{CES Shmyrev Programs and Proportional Response}
\label{sec:shmyrev}

We now study decentralized dynamics for computing equilibrium in mixed-good economies with production.
The dynamics operate in expenditure variables: at each iteration, current expenditures determine a production plan through a producer response step, after which buyers reallocate their budgets according to a proportional-response update.
We analyze the convergence of this process for constant-elasticity-of-substitution (CES) utilities.
Specifically, a buyer $i$ has CES utility
\begin{equation}
\label{eq:model-ces-utility}
u_i(\bbx_i,\bby)
=
\left(
\sum_{j=1}^M a_{ij}x_{ij}^{\rho_i}
+
\sum_{k=1}^K d_{ik}y_k^{\rho_i}
\right)^{1/\rho_i},
\qquad
\rho_i\in(-\infty,1]\setminus\{0\}.
\end{equation}
For notational clarity, we display only coordinates with strictly positive CES coefficients $a_{ij}$ and $d_{ik}$ in the main text; zero coefficients are omitted from the corresponding buyer's utility expression.
Appendix~\ref{app:ces-pure-proofs} gives the support-restricted formulation used after
publicization.
The case \(\rho_i=1\) gives linear utility, the normalized
limit $\rho_i\to0$ gives Cobb--Douglas utility, and we also include the formal endpoint \(\rho_i=-\infty\), interpreted as the Leontief utility
\[
u_i(\bbx_i,\bby)
=
{\min\!\left(
\{a_{ij}x_{ij}:j\in[M]\}
\cup
\{d_{ik}y_k:k\in[K]\}
\right)}.
\]
Every utility in this CES family is homogeneous of degree one.

We first derive an equivalent Shmyrev reformulation of the planner problem in expenditure variables.
For fixed aggregate expenditures, the quantity variables in this formulation are optimized by a producer problem; a maximizing production plan is exactly the producer response used in the dynamics.
The resulting expenditure iteration is mirror ascent when $\rho_i>0$ for every buyer and mirror descent when every buyer has either $\rho_i<0$ or $\rho_i=-\infty$.
In both regimes, the objective gap converges at rate $O(1/T)$, with constants independent of curvature parameters of $G$.
The convergence is geometric when $0<\rho_i<1$ for every buyer, and when $-\infty<\rho_i<0$ for every buyer.

\paragraph{Pure Lindahl analysis.} We first present the analysis in the pure Lindahl economy with production.
In this case, buyer \(i\)'s utility reduces to
\[
u_i(\bby)=\left(\sum_{k=1}^K d_{ik}y_k^{\rho_i}\right)^{1/\rho_i},
\]
with the same conventions above, including the Leontief endpoint \(u_i(\bby)=\min_{k\in[K]} d_{ik}y_k\).
Let \(\mc_i=(c_{ik})_{k\in[K]}\) denote buyer \(i\)'s expenditure vector, where \(c_{ik}\) is her contribution to public good \(k\), and define
\(
{\mathcal L_i:=\left\{\mc_i\in\R_+^K:\sum_{k=1}^K c_{ik}=B_i\right\}}
\)
and \(\mathcal L:=\prod_{i=1}^N\mathcal L_i\). Write \(Q_k(\mc):=\sum_{i=1}^N c_{ik}\) for aggregate expenditure on public good \(k\).
Publicization transfers the resulting formulations and convergence guarantees to mixed Fisher--Lindahl and team-good economies.

\subsection{Shmyrev-Type Reformulation with Production}
Shmyrev formulations provide equivalent expenditure-variable reformulations of equilibrium-characterizing planner programs and serve as the objectives for mirror-descent analyses of proportional response in Fisher and Lindahl markets~\cite{shmyrev2009algorithm,cheung2018dynamics,kroer2025computing}.
In our setting, the analogous reformulation follows from the entropy duality formula: for \(s_k\ge0\) not all zero,
\[
\log\!\left(\sum_k s_k\right)
=
\max_{\boldsymbol{\lambda}\in\Delta}
\left\{
\sum_k\lambda_k\log s_k
-
\sum_k\lambda_k\log\lambda_k
\right\},
\qquad
\Delta:=\left\{\boldsymbol{\lambda}\ge0:\sum_k\lambda_k=1\right\}.
\]

For a finite CES parameter $\rho_i$, apply this identity to $s_k=d_{ik}y_k^{\rho_i}$ and write $c_{ik}=B_i\lambda_k$.
Up to the constant $(B_i/\rho_i)\log B_i$, buyer $i$'s term $B_i\log u_i(y)$ can be written as
\(
-\frac1{\rho_i}\sum_k c_{ik}\log c_{ik}
+
\frac1{\rho_i}\sum_k c_{ik}\log d_{ik}
+
\sum_k c_{ik}\log y_k.
\)
For $\rho_i=-\infty$, the corresponding representation is obtained by minimizing $\sum_k c_{ik}\log(d_{ik}y_k)$ over $c_i\in\mathcal L_i$.
After summing over buyers, the quantity variables enter only through
\(
\sum_{k=1}^K Q_k(c)\log y_k.
\)
Thus, conditional on the aggregate expenditures, the quantity variables can be optimized out. Under convex production, this gives the term
\[
\sup_{\boldsymbol{\eta}\ge0}
\left\{
\sum_{k=1}^K Q_k(\mc)\log\eta_k-G(\boldsymbol{\eta})
\right\}.
\]
This term contains the entire dependence of the expenditure formulation on the production technology. In the benchmark Fisher and linear-cost Lindahl models the corresponding expenditure-to-quantity maps have closed forms;
under a general convex cost they are replaced by this producer optimization.
The standing compact-sublevel assumption guarantees that the supremum is finite and attained\footnote{The logarithmic term grows at most as \(B\log\|\boldsymbol{\eta}\|_1\), whereas convexity together with the compact production-sublevel condition forces \(G(\boldsymbol{\eta})\) to grow at least linearly outside a bounded set. Hence the producer-response objective tends to \(-\infty\) at infinity and, by upper semicontinuity, attains its finite maximum on a compact set.}.

We therefore define the pure Lindahl CES Shmyrev functional by
\begin{equation}
\label{eq:pure-ces-reduced-shmyrev}
\begin{aligned}
\Psi_{\mathrm{CES}}^L(\mc)
:={}&
-\sum_{i:\rho_i\neq-\infty}\sum_{k=1}^K
\frac{1}{\rho_i}c_{ik}\log c_{ik}
+\sum_{i:\rho_i\neq-\infty}\sum_{k=1}^K
\frac{1}{\rho_i}c_{ik}\log d_{ik}
+\sum_{i:\rho_i=-\infty}\sum_{k=1}^K
c_{ik}\log d_{ik} \\
&+\sup_{\boldsymbol{\eta}\ge0}
\left\{
\sum_{k=1}^K Q_k(\mc)\log\eta_k-G(\boldsymbol{\eta})
\right\}.
\end{aligned}
\end{equation}

When all \(\rho_i>0\), the buyer-side representation and the producer optimization are both maximizations and combine directly. When each buyer has either finite \(\rho_i<0\) or \(\rho_i=-\infty\), the buyer-side representation is a minimization, and the convex--concave structure permits the corresponding minimax interchange.

\begin{theorem}[Pure Lindahl CES Shmyrev reformulation]
\label{thm:pure-ces-shmyrev}
Assume the pure Slater condition in \cref{thm:pure-lindahl-planner}, and suppose that either \(\rho_i>0\) for every buyer \(i\), or each buyer has either finite \(\rho_i<0\) or \(\rho_i=-\infty\). Let
\[
C_{\mathrm{CES}}^L
:=
\sum_{i:\rho_i\neq-\infty}
\frac{B_i}{\rho_i}\log B_i.
\]
Up to the additive constant \(C_{\mathrm{CES}}^L\), the pure planner problem \eqref{eq:pure-planner} is equivalent to
\[
\begin{cases}
\displaystyle
\max_{\mc\in\mathcal L}\Psi_{\mathrm{CES}}^L(\mc),
& \rho_i>0 \text{ for every } i,\\[1ex]
\displaystyle
\min_{\mc\in\mathcal L}\Psi_{\mathrm{CES}}^L(\mc),
& \text{each buyer has either finite } \rho_i<0
  \text{ or } \rho_i=-\infty.
\end{cases}
\]
Moreover, let $\mc^\star$ be an optimal expenditure profile.
In the positive-CES regime, every maximizer of the producer optimization problem associated with $\mc^\star$ is planner-optimal.
In the negative-CES and Leontief regimes, there exists a planner-optimal maximizer of the producer optimization problem associated with $\mc^\star$.
\end{theorem}

\paragraph{Recovery of allocations from expenditures.}
In the positive-CES regime, both expenditures and production quantities are maximized, so every maximizing production bundle associated with an optimal expenditure profile is planner-optimal.
In the negative-CES and Leontief regimes, the reformulation instead minimizes over expenditures the value obtained by maximizing over production quantities.
Appendix~\ref{app:ces-pure-proofs} shows that every optimal expenditure profile admits a compatible maximizing production bundle with which it forms a saddle pair; this bundle is planner-optimal.
By the planner characterization of \cref{sec:planner}, such a bundle is a pure Lindahl equilibrium allocation with production, which we say is \emph{recovered} from the optimal expenditure profile.
We use the same recovery terminology after transforming quantities through publicization.

\subsection{Pure Lindahl CES Proportional Response}
\label{subsec:ces-pr}

We now turn the expenditure formulation into an iterative procedure.
Given $\mc^t\in\operatorname{ri}(\mathcal L)$, let
\(
Q_k^t:=Q_k(\mc^t)=\sum_{i=1}^N c_{ik}^t
\)
denote the aggregate expenditure on public good $k$ at iteration $t$.
The aggregate expenditures $Q^t$ determine a public bundle through a producer-response step, after which buyers redistribute their budgets using that bundle and its associated personalized prices.
Thus one iteration consists of a producer step followed by a buyer step.

\begin{description}
    \item[Producer response.]
    Given the aggregate expenditures \(Q^t=(Q_k^t)_{k\in[K]}\), choose
    \begin{equation}
    \label{eq:pure-lindahl-producer-response}
    \bby^t
    \in
    \argmax_{\bby\ge0}
    \left\{
    \sum_{k=1}^K Q_k^t\log y_k-G(\bby)
    \right\},
    \end{equation}
    where \(\bby^t\) is the resulting public-good bundle.
    Since $c^t\in\operatorname{ri}(\mathcal L)$, any producer response satisfies $y_k^t>0$ for every $k$. Define
    \(
    \widehat q_{ik}^t:=\frac{c_{ik}^t}{y_k^t},
    \)
    the personalized price corresponding to buyer \(i\)'s current expenditure on good \(k\).

    \item[Buyer response.]
    Each buyer \(i\) reallocates her budget \(B_i\) across the public goods according to
    \begin{equation}
    \label{eq:pure-lindahl-pr-update}
    c_{ik}^{t+1}
    =
    \begin{cases}
    \displaystyle
    B_i
    \frac{d_{ik}(y_k^t)^{\rho_i}}
    {\sum_{\ell=1}^K d_{i\ell}(y_\ell^t)^{\rho_i}},
    & \rho_i>0, \\[2.2ex]
    \displaystyle
    B_i
    \frac{
    \left(d_{ik}/(\widehat q_{ik}^t)^{\rho_i}\right)^{1/(1-\rho_i)}
    }{
    \sum_{\ell=1}^K
    \left(d_{i\ell}/(\widehat q_{i\ell}^t)^{\rho_i}\right)^{1/(1-\rho_i)}
    },
    & -\infty<\rho_i<0, \\[2.6ex]
    \displaystyle
    B_i
    \frac{\widehat q_{ik}^t/d_{ik}}
    {\sum_{\ell=1}^K \widehat q_{i\ell}^t/d_{i\ell}},
    & \rho_i=-\infty .
    \end{cases}
    \end{equation}
    In each case, \(\sum_{k=1}^K c_{ik}^{t+1}=B_i\), so \(\mc_i^{t+1}\in\mathcal L_i\).
\end{description}

The buyer step is the familiar CES proportional-response rule, while the production technology enters only through the map from aggregate expenditures $Q^t$ to the producer response $y^t$.
We next show that this iteration is exactly a mirror-ascent or mirror-descent step for $\Psi_{\mathrm{CES}}^L$.

\paragraph{Mirror descent and Bregman curvature.}
We use the standard relative-smoothness formulation of mirror descent.
Let $h$ be a convex reference function, differentiable on the relative interior of a convex domain $C$, and define
\[
D_h(\widetilde z\|z)
:=
h(\widetilde z)-h(z)
-\langle\nabla h(z),\widetilde z-z\rangle.
\]
For a differentiable objective $f$, write
\[
D_f(\widetilde z\|z)
:=
f(\widetilde z)-f(z)
-\langle\nabla f(z),\widetilde z-z\rangle.
\]
We call $f$ $L$-Bregman convex with respect to $D_h$ if
\[
0\le D_f(\widetilde z\|z)\le L D_h(\widetilde z\|z),
\]
and $(\sigma,L)$-strongly Bregman convex if the lower bound is strengthened to $\sigma D_h(\widetilde z\|z)$. Bregman concavity is defined by applying the same conditions to $-f$.
The corresponding mirror-descent step for minimizing $f$ is
\begin{equation}
\label{eq:md-template}
z^{t+1}\in
\argmin_{z\in C}
\left\{
\langle\nabla f(z^t),z-z^t\rangle
+
L\,D_h(z,z^t)
\right\}.
\end{equation}
with the analogous maximization form for mirror ascent.
We use the standard convergence guarantee below.

\begin{theorem}[Mirror-descent convergence]
\label{thm:md-convergence}
Let \(f\) be \(L\)-Bregman convex with respect to \(D_h\), and let \((\bbz^t)_{t\ge0}\) be generated by the mirror-descent update \eqref{eq:md-template}. Then the objective values are nonincreasing:
\[
f(\bbz^{t+1})\le f(\bbz^t)
\qquad\text{for all }t\ge0.
\]
Moreover, for any minimizer \(\bbz^*\in\argmin_C f\) and every \(T\ge1\),
\begin{equation}
\label{eq:md-plain-rate}
f(\bbz^T)-f(\bbz^*)
\le
\frac{L\,D_h(\bbz^*,\bbz^0)}{T}.
\end{equation}
If, in addition, \(f\) is \((\sigma,L)\)-strongly Bregman convex for some
\(0<\sigma<L\), then the optimality gap converges geometrically:
\begin{equation}
\label{eq:md-strong-rate}
f(\bbz^t)-f(\bbz^*)
\le
\frac{\sigma}
{\bigl(L/(L-\sigma)\bigr)^t-1}
\,D_h(\bbz^*,\bbz^0),
\qquad t\ge1.
\end{equation}

For an \(L\)-Bregman concave maximization problem, the same conclusions hold for the mirror-ascent update, with optimality gap \(f(\bbz^*)-f(\bbz^t)\).
\end{theorem}

\paragraph{KL geometry for the Shmyrev objective.}

We choose the mirror geometry so that the corresponding mirror step reproduces the proportional-response update.
For buyer $i$, let
\(
h_i(c_i):=\sum_{k=1}^K c_{ik}\log c_{ik}.
\)
On the budget simplex $\mathcal L_i$, the induced Bregman divergence is the
\emph{Kullback--Leibler} (KL) divergence
\[
\KL_i(\widetilde{\mc}_i\Vert\mc_i)
:=
\sum_{k=1}^K
\widetilde c_{ik}\log\frac{\widetilde c_{ik}}{c_{ik}}.
\]

For $\rho_i>0$, the nonlinear buyer-side term in $\Psi_{\mathrm{CES}}^L$ is $-(1/\rho_i)h_i(\mc_i)$, so we use
\begin{equation}
\label{eq:pure-ces-kl-positive}
D_+(\widetilde{\mc}\Vert\mc)
:=
\sum_{i=1}^N
\frac{1}{\rho_i}
\KL_i(\widetilde{\mc}_i\Vert\mc_i).
\end{equation}
By Danskin's theorem, a producer response $\bby^t$ contributes
$\log \bby_k^t$ to the derivative of the producer-response value with respect to aggregate expenditure on good $k$.
The first-order conditions of mirror ascent under $D_+$ therefore give $c_{ik}^{t+1}\propto d_{ik}(y_k^t)^{\rho_i}$, exactly the positive-CES proportional-response update.

For the negative-CES and Leontief regimes, the corresponding mirror-descent geometry is
\begin{equation}
\label{eq:pure-ces-kl-negative}
D_-(\widetilde{\mc}\Vert\mc)
:=
\sum_{i:\rho_i\neq-\infty}
\left(1-\frac{1}{\rho_i}\right)
\KL_i(\widetilde{\mc}_i\Vert\mc_i)
+
\sum_{i:\rho_i=-\infty}
\KL_i(\widetilde{\mc}_i\Vert\mc_i).
\end{equation}
With this choice, the mirror-descent first-order conditions reproduce the negative-CES and Leontief updates above.
It remains only to control the curvature of $\Psi_{\mathrm{CES}}^L$ relative to these KL geometries.

\begin{lemma}[Bregman curvature of the pure Lindahl Shmyrev objective]
\label{lem:pure-ces-curvature}
For any
\(\mc,\widetilde{\mc}\in\operatorname{ri}(\mathcal L)\),
\begin{equation}
\label{eq:pure-ces-curvature-bounds}
-\sum_{i:\rho_i\neq-\infty}
\frac{1}{\rho_i}
\KL_i(\widetilde{\mc}_i\Vert\mc_i)
\le
D_{\Psi_{\mathrm{CES}}^L}(\widetilde{\mc}\Vert\mc)
\le
\sum_{i:\rho_i\neq-\infty}
\left(1-\frac{1}{\rho_i}\right)
\KL_i(\widetilde{\mc}_i\Vert\mc_i)
+
\sum_{i:\rho_i=-\infty}
\KL_i(\widetilde{\mc}_i\Vert\mc_i).
\end{equation}
\end{lemma}

\cref{lem:pure-ces-curvature} gives the relative-curvature bounds needed below.
In the positive-CES regime, we have
\(
0\le
D_{-\Psi_{\mathrm{CES}}^L}(\widetilde{\mc}\Vert\mc)
\le
D_+(\widetilde{\mc}\Vert\mc),
\)
while in the negative-CES and Leontief regimes,
\(
0\le
D_{\Psi_{\mathrm{CES}}^L}(\widetilde{\mc}\Vert\mc)
\le
D_-(\widetilde{\mc}\Vert\mc).
\)
The other sides of the bounds yield strong Bregman convexity under the corresponding strict conditions on the CES parameters.
Importantly, no additional curvature parameter of the general convex cost $G$ enters these bounds.
Indeed, if $\mathcal V_G^L(\mQ)$ denotes the value of the producer optimization, then aggregate negative entropy $h(\mQ)=\sum_k Q_k\log Q_k$ satisfies that $h-\mathcal V_G^L$ is convex for every convex $G$.
Hence the Bregman curvature contributed by $\mathcal V_G^L$ is bounded by that of $h$, which is in turn controlled by the buyer-level KL divergences.

\begin{theorem}[Pure Lindahl CES proportional-response convergence]
\label{thm:pure-ces-pr-convergence}
Assume the conditions of \cref{thm:pure-ces-shmyrev}. Let
\(\mc^*\) be an optimal expenditure profile for the pure CES Shmyrev
program, and initialize \(\mc^0\in\operatorname{ri}(\mathcal L)\).

\begin{enumerate}
    \item[\rm (i)] \textbf{Positive CES.}
    Suppose \(\rho_i>0\) for every buyer \(i\), and generate the iterates
    by \eqref{eq:pure-lindahl-producer-response}-\eqref{eq:pure-lindahl-pr-update}. Then
    \(\Psi_{\mathrm{CES}}^L(\mc^t)\) is nondecreasing and, for every
    \(T\ge1\),
    \begin{equation}
    \label{eq:pure-ces-pr-rate-pos}
    \Psi_{\mathrm{CES}}^L(\mc^*)
    -
    \Psi_{\mathrm{CES}}^L(\mc^T)
    \le
    \frac{D_+(\mc^*\Vert\mc^0)}{T}.
    \end{equation}
    If moreover
    \(\rho_{\max}:=\max_i\rho_i<1\), then
    \begin{equation}
    \label{eq:pure-ces-pr-linear-rate-pos}
    \Psi_{\mathrm{CES}}^L(\mc^*)
    -
    \Psi_{\mathrm{CES}}^L(\mc^T)
    \le
    \frac{(1-\rho_{\max})\rho_{\max}^T}
         {1-\rho_{\max}^T}
    \,D_+(\mc^*\Vert\mc^0).
    \end{equation}

    \item[\rm (ii)] \textbf{Negative CES and Leontief.}
    Suppose each buyer has either finite \(\rho_i<0\) or     \(\rho_i=-\infty\), and generate the iterates by
    \eqref{eq:pure-lindahl-producer-response}-\eqref{eq:pure-lindahl-pr-update}. Then
    \(\Psi_{\mathrm{CES}}^L(\mc^t)\) is nonincreasing and, for every
    \(T\ge1\),
    \begin{equation}
    \label{eq:pure-ces-pr-rate-neg}
    \Psi_{\mathrm{CES}}^L(\mc^T)
    -
    \Psi_{\mathrm{CES}}^L(\mc^*)
    \le
    \frac{D_-(\mc^*\Vert\mc^0)}{T}.
    \end{equation}
    If, in addition, every \(\rho_i\) is finite and negative, let
    \[
    \rho_{\min}:=\min_i\rho_i,
    \qquad
    \theta_-:=\frac{-\rho_{\min}}{1-\rho_{\min}}\in(0,1).
    \]
    Then
    \begin{equation}
    \label{eq:pure-ces-pr-linear-rate-neg}
    \Psi_{\mathrm{CES}}^L(\mc^T)
    -
    \Psi_{\mathrm{CES}}^L(\mc^*)
    \le
    \frac{\theta_-^T}
         {(1-\rho_{\min})(1-\theta_-^T)}
    \,D_-(\mc^*\Vert\mc^0).
    \end{equation}
\end{enumerate}

Every accumulation point of \((\mc^t)\) is optimal for the pure CES Shmyrev program and therefore recovers a positive-utility pure Lindahl equilibrium allocation with production.
\end{theorem}

\begin{proof}
The proportional-response updates are the mirror-descent or mirror-ascent steps for \(\Psi_{\mathrm{CES}}^L\) with respect to \(D_-\) and \(D_+\), respectively.
By \cref{lem:pure-ces-curvature}, when all \(\rho_i>0\), \(-\Psi_{\mathrm{CES}}^L\) is \(1\)-Bregman convex with respect to \(\sum_i(1/\rho_i)\mathrm{KL}_i\).  If \(\rho_{\max}<1\), the same curvature bounds imply \((1-\rho_{\max},1)\)-strong Bregman convexity with respect to this divergence.  When each buyer has either finite \(\rho_i<0\) or \(\rho_i=-\infty\), \(\Psi_{\mathrm{CES}}^L\) is \(1\)-Bregman convex with respect to \(\sum_{i:\rho_i\neq-\infty}((\rho_i-1)/\rho_i)\mathrm{KL}_i+\sum_{i:\rho_i=-\infty}\mathrm{KL}_i\). If every \(\rho_i\) is finite and negative, it is \((1/(1-\rho_{\min}),1)\)-strongly Bregman convex with respect to this divergence.  The first-order conditions for the corresponding mirror descent steps give \eqref{eq:pure-lindahl-pr-update}. For \(\rho_i=-\infty\), the derivative of buyer \(i\)'s linear Leontief expenditure term is \(\log d_{ik}\), so the KL step gives \(c_{ik}^{t+1}\propto c_{ik}^t/(d_{ik}y_k^t)=\hat q_{ik}^t/d_{ik}\).  The monotonicity, sublinear rates, and finite-negative linear rates follow from \cref{thm:md-convergence}.  Optimality of accumulation points follows from compactness of \(\mathcal L\) and convergence of the objective value to the optimum.
The equilibrium conclusion then follows from the recovery convention after \cref{thm:pure-ces-shmyrev}.
\end{proof}

\subsection{Mixed Fisher--Lindahl and Team-Good Economies}
\label{sec:ces-mixed-team}

We now transfer the pure Lindahl formulation and dynamics back to the mixed-good economy through publicization.
No new convergence argument is required: recipient-indexed public coordinates simply reproduce the private expenditure variables.
We therefore state the resulting producer responses and the positive-CES updates in the main text, and defer the fully expanded negative-CES and Leontief formulas to Appendix~\ref{app:ces-mixed-team-details}.

\paragraph{Mixed Fisher--Lindahl economy.}
Recall the CES utility in \eqref{eq:model-ces-utility}. For buyer \(i\), let
\[
\mathcal B_i
:=
\left\{
(\mb_i,\mc_i)\in\R_+^M\times\R_+^K:
\sum_{j=1}^M b_{ij}+\sum_{k=1}^K c_{ik}=B_i
\right\},
\qquad
\mathcal B:=\prod_{i=1}^N\mathcal B_i,
\]
where \(b_{ij}\) is expenditure on private good \(j\) and \(c_{ik}\) is
the contribution to public good \(k\). Write
\(P_j(\mb):=\sum_{i=1}^N b_{ij}\) and \(Q_k(\mc):=\sum_{i=1}^N c_{ik}.\)
Applying the pure Lindahl reformulation to the publicized economy
\eqref{eq:publicization-map} gives
\begin{equation}
\label{eq:ces-reduced-shmyrev}
\begin{aligned}
\Psi_{\mathrm{CES}}(\mb,\mc)
={}&
-\sum_{i:\rho_i\neq-\infty}\sum_{j=1}^M
\frac{1}{\rho_i}b_{ij}\log b_{ij}
-\sum_{i:\rho_i\neq-\infty}\sum_{k=1}^K
\frac{1}{\rho_i}c_{ik}\log c_{ik} \\
&+\sum_{i:\rho_i\neq-\infty}\sum_{j=1}^M
\frac{1}{\rho_i}b_{ij}\log a_{ij}
+\sum_{i:\rho_i\neq-\infty}\sum_{k=1}^K
\frac{1}{\rho_i}c_{ik}\log d_{ik} \\
&+\sum_{i:\rho_i=-\infty}\sum_{j=1}^M
b_{ij}\log a_{ij}
+\sum_{i:\rho_i=-\infty}\sum_{k=1}^K
c_{ik}\log d_{ik} \\
&+\sup_{\substack{\boldsymbol{\xi}_i\ge0,\;i\in[N]\\
                   \boldsymbol{\eta}\ge0}}
\left\{
\sum_{i=1}^N\sum_{j=1}^M
b_{ij}\log\xi_{ij}
+\sum_{k=1}^K Q_k(\mc)\log\eta_k
-G\left(\sum_{i=1}^N\boldsymbol{\xi}_i,\boldsymbol{\eta}\right)
\right\}.
\end{aligned}
\end{equation}
The inner optimization preserves the mixed-good structure: private expenditures remain buyer-specific, public expenditures aggregate across buyers, and the production cost depends on aggregate private output together with the common public bundle.

\begin{corollary}[Mixed Fisher--Lindahl CES Shmyrev reformulation]
\label{cor:mixed-ces-shmyrev}
Assume the mixed Slater condition in
\cref{cor:mixed-planner-publicization}, and suppose that either
\(\rho_i>0\) for every buyer \(i\), or each buyer has either finite
\(\rho_i<0\) or \(\rho_i=-\infty\). Let
\[
C_{\mathrm{CES}}
:=
\sum_{i:\rho_i\neq-\infty}
\frac{B_i}{\rho_i}\log B_i.
\]
Up to the additive constant \(C_{\mathrm{CES}}\), the mixed planner problem
\eqref{eq:planner} is equivalent to
\[
\begin{cases}
\displaystyle
\max_{(\mb,\mc)\in\mathcal B}\Psi_{\mathrm{CES}}(\mb,\mc),
& \rho_i>0 \text{ for every }i,\\[1.2ex]
\displaystyle
\min_{(\mb,\mc)\in\mathcal B}\Psi_{\mathrm{CES}}(\mb,\mc),
& \text{each buyer has either finite }\rho_i<0\text{ or }\rho_i=-\infty.
\end{cases}
\]
Hence every optimal expenditure profile recovers a mixed
Fisher--Lindahl equilibrium with production.
\end{corollary}

\begin{proof}
Apply \cref{thm:pure-ces-shmyrev} to the publicized economy
\eqref{eq:publicization-map} and identify the recipient blocks with the
original private allocations. The equilibrium conclusion follows from
\cref{cor:mixed-planner-publicization}.
\end{proof}

\paragraph{Mixed proportional response.}
Given a strictly positive expenditure profile
\((\mb^t,\mc^t)\in\mathcal B\), let
\[
P_j^t:=P_j(\mb^t),
\qquad
Q_k^t:=Q_k(\mc^t).
\]
The producer-response step becomes
\begin{equation}
\label{eq:producer-response-map}
\bigl((\bbx_i^t)_{i\in[N]},\bby^t\bigr)
\in
\argmax_{\substack{\bbx_i\ge0,\;i\in[N]\\ \bby\ge0}}
\left\{
\sum_{i=1}^N\sum_{j=1}^M b_{ij}^t\log x_{ij}
+\sum_{k=1}^K Q_k^t\log y_k
-G\left(\sum_{i=1}^N\bbx_i,\bby\right)
\right\}.
\end{equation}

For \(\rho_i>0\), let
\[
M_i^t
:=
\sum_{j=1}^M a_{ij}(x_{ij}^t)^{\rho_i}
+
\sum_{k=1}^K d_{ik}(y_k^t)^{\rho_i}.
\]
The buyer update takes the proportional form
\begin{equation}
\label{eq:ces-prd-update-pos}
b_{ij}^{t+1}
=
B_i\frac{a_{ij}(x_{ij}^t)^{\rho_i}}{M_i^t},
\qquad
c_{ik}^{t+1}
=
B_i\frac{d_{ik}(y_k^t)^{\rho_i}}{M_i^t}.
\end{equation}
Thus private and public expenditures are updated by the same buyer-side rule,
with the current private allocation \(\bbx_i^t\) and common public bundle
\(\bby^t\) supplied by \eqref{eq:producer-response-map}. For negative CES and
the Leontief endpoint, the corresponding price-based updates are given in
Appendix~\ref{app:ces-mixed-team-details}.

For mixed expenditure profiles, define
\[
\KL_i^{\mathrm{mix}}
\bigl(
(\widetilde{\mb}_i,\widetilde{\mc}_i)
\Vert
(\mb_i,\mc_i)
\bigr)
:=
\sum_{j=1}^M
\widetilde b_{ij}\log\frac{\widetilde b_{ij}}{b_{ij}}
+
\sum_{k=1}^K
\widetilde c_{ik}\log\frac{\widetilde c_{ik}}{c_{ik}}.
\]
Let \(D_+^{\mathrm{mix}}\) and \(D_-^{\mathrm{mix}}\) be defined from
\eqref{eq:pure-ces-kl-positive} and \eqref{eq:pure-ces-kl-negative},
respectively, by replacing \(\KL_i\) with \(\KL_i^{\mathrm{mix}}\).

\begin{corollary}[Mixed Fisher--Lindahl CES proportional response]
Assume the standing conditions of \cref{cor:mixed-ces-shmyrev}, initialize
\((\mb^0,\mc^0)\in\operatorname{ri}(\mathcal B)\) and let \((\mb^*,\mc^*)\) be an optimal expenditure profile.

If $\rho_i>0$ for every buyer, the mixed proportional-response updates are
mirror-ascent steps on $\Psi_{\mathrm{CES}}$ with geometry
$D^{\mathrm{mix}}_+$, and
\[
\Psi_{\mathrm{CES}}(b^\star,c^\star)
-
\Psi_{\mathrm{CES}}(b^T,c^T)
\le
\frac{
D^{\mathrm{mix}}_+
\bigl((b^\star,c^\star)\|(b^0,c^0)\bigr)
}{T}.
\]
If moreover $\rho_{\max}<1$, the same geometric bound as in
\cref{thm:pure-ces-pr-convergence}~(i) holds with $D_+$ replaced by $D^{\mathrm{mix}}_+$.

If every buyer has either finite $\rho_i<0$ or $\rho_i=-\infty$, the updates
are mirror-descent steps on $\Psi_{\mathrm{CES}}$ with geometry
$D^{\mathrm{mix}}_-$, and
\[
\Psi_{\mathrm{CES}}(b^T,c^T)
-
\Psi_{\mathrm{CES}}(b^\star,c^\star)
\le
\frac{
D^{\mathrm{mix}}_-
\bigl((b^\star,c^\star)\|(b^0,c^0)\bigr)
}{T}.
\]
When all $\rho_i$ are finite and negative, the geometric bound in \cref{thm:pure-ces-pr-convergence}~(ii) holds with $D_-$ replaced by $D^{\mathrm{mix}}_-$.

Every accumulation point is optimal for the mixed CES Shmyrev program and therefore recovers a mixed Fisher--Lindahl equilibrium allocation with production.
\end{corollary}

\begin{proof}
Apply \cref{thm:pure-ces-pr-convergence} to the publicized economy
\eqref{eq:publicization-map} and rewrite the publicized quantities and
expenditures in the original mixed notation.
\end{proof}

\paragraph{Team-good economy.}
The same publicization argument applies to the team-good model in \cref{subsec:team-goods}.
The only change is the aggregation pattern in the producer response: expenditures on a team good aggregate within the receiving team, while rivalry across teams continues to enter through the production cost.

Let
\(\mathcal A=\{A_1,\ldots,A_L\}\) be the fixed partition of buyers and
let \(g(i)\) denote buyer \(i\)'s team. Define
\[
P_j^\tau(\mb)
:=
\sum_{i:g(i)=\tau} b_{ij},
\qquad
\tau\in[L].
\]
The team-good Shmyrev objective
\(\Psi_{\mathrm{CES}}^{\mathcal A}(\mb,\mc)\) has the same buyer-side
terms as \(\Psi_{\mathrm{CES}}\), with the inner optimization replaced by
\begin{equation}
\label{eq:team-ces-producer-term}
\sup_{\substack{\mZ^\tau\ge0,\;\tau\in[L]\\
                 \boldsymbol{\eta}\ge0}}
\left\{
\sum_{\tau=1}^L\sum_{j=1}^M
P_j^\tau(\mb)\log Z_j^\tau
+
\sum_{k=1}^K Q_k(\mc)\log\eta_k
-
G\left(\sum_{\tau=1}^L\mZ^\tau,\boldsymbol{\eta}\right)
\right\}.
\end{equation}
Hence expenditures on a team good aggregate within each team, while rivalry
across teams remains encoded through the production cost. The fully expanded
objective \(\Psi_{\mathrm{CES}}^{\mathcal A}\) is given in Appendix~\ref{app:ces-mixed-team-details}.

\begin{corollary}[Team-good CES Shmyrev reformulation]
\label{cor:team-ces-shmyrev}
Assume the team Slater condition in \cref{cor:team-goods-planner}, and
suppose that either \(\rho_i>0\) for every buyer \(i\), or each buyer has
either finite \(\rho_i<0\) or \(\rho_i=-\infty\).
Let \(C_{\mathrm{CES}} := \sum_{i:\rho_i\neq-\infty} \frac{B_i}{\rho_i}\log B_i. \)
Up to the additive
constant \(C_{\mathrm{CES}}\), the team-good planner problem
\eqref{eq:team-planner} is equivalent to
\[
\begin{cases}
\displaystyle
\max_{(\mb,\mc)\in\mathcal B}
\Psi_{\mathrm{CES}}^{\mathcal A}(\mb,\mc),
& \rho_i>0 \text{ for every }i,\\[1.2ex]
\displaystyle
\min_{(\mb,\mc)\in\mathcal B}
\Psi_{\mathrm{CES}}^{\mathcal A}(\mb,\mc),
& \text{each buyer has either finite }\rho_i<0\text{ or }\rho_i=-\infty.
\end{cases}
\]
Hence every optimal expenditure profile recovers a team-good equilibrium with
production.
\end{corollary}

\paragraph{Team-good proportional response.}
Given \((\mb^t,\mc^t)\in\operatorname{ri}(\mathcal B)\), let
\[
P_j^{\tau,t}:=P_j^\tau(\mb^t),
\qquad
Q_k^t:=Q_k(\mc^t).
\]
The producer response is
\begin{equation}
\label{eq:team-producer-response-map}
(\mZ^{1,t},\ldots,\mZ^{L,t},\bby^t)
\in
\argmax_{\substack{\mZ^\tau\ge0,\;\tau\in[L]\\ \bby\ge0}}
\left\{
\sum_{\tau=1}^L\sum_{j=1}^M
P_j^{\tau,t}\log Z_j^\tau
+
\sum_{k=1}^K Q_k^t\log y_k
-
G\left(\sum_{\tau=1}^L\mZ^\tau,\bby\right)
\right\}.
\end{equation}

For \(\rho_i>0\), the buyer response is obtained from
\eqref{eq:ces-prd-update-pos} by replacing \(x_{ij}^t\) with the bundle
supplied to buyer \(i\)'s team:
\begin{equation}
\label{eq:team-ces-pr-update-pos}
b_{ij}^{t+1}
=
B_i
\frac{a_{ij}(Z_j^{g(i),t})^{\rho_i}}
{\sum_{\ell=1}^M a_{i\ell}(Z_\ell^{g(i),t})^{\rho_i}
 +\sum_{k=1}^K d_{ik}(y_k^t)^{\rho_i}},
\qquad
c_{ik}^{t+1}
=
B_i
\frac{d_{ik}(y_k^t)^{\rho_i}}
{\sum_{j=1}^M a_{ij}(Z_j^{g(i),t})^{\rho_i}
 +\sum_{\ell=1}^K d_{i\ell}(y_\ell^t)^{\rho_i}}.
\end{equation}
The negative-CES and Leontief updates have the same price-based form as in
the mixed economy, with the private price replaced by
\(\widehat p_{ij}^t=b_{ij}^t/Z_j^{g(i),t}\); the full formulas are given in
Appendix~\ref{app:ces-mixed-team-details}.

\begin{corollary}[Team-good CES proportional response]
\label{cor:team-ces-pr-convergence}
Assume the standing conditions of \cref{cor:team-ces-shmyrev}.
The team-good proportional-response procedure is mirror ascent or mirror
descent on \(\Psi_{\mathrm{CES}}^{\mathcal A}\) under the same
joint-expenditure KL geometry as in the mixed economy. The monotonicity,
\(O(1/T)\) objective-gap bounds, and corresponding linear rates from
\cref{thm:pure-ces-pr-convergence} carry over under the same
conditions on \(\rho\). Every accumulation point is optimal for the
team-good Shmyrev program and therefore recovers a team-good equilibrium with production.
\end{corollary}

\begin{proof}
Apply \cref{thm:pure-ces-shmyrev,thm:pure-ces-pr-convergence} to the
team-publicized economy \eqref{eq:team-publicization-map} and identify the
publicized quantity blocks with the team bundles.
\end{proof}

\paragraph{Fisher and Lindahl benchmarks.}
The producer-response formulation contains the classical Fisher and Lindahl proportional-response dynamics as two closed-form special cases.

First consider a unit-supply Fisher market.  With no public goods, let \(G_F(\bar{\bbx})=0\) for \(0\le\bar{\bbx}\le\mathbf 1\) and
\(G_F(\bar{\bbx})=+\infty\) otherwise.
The mixed producer response becomes maximizing \(\sum_{i,j}b_{ij}^t\log x_{ij}\) subject to \(\sum_i x_{ij}\le1\) for every \(j\),
whose solution is
\(
x_{ij}^t=\frac{b_{ij}^t}{P_j^t}.
\)
For linear utilities $u_i(\bbx_i)=\sum_j a_{ij}x_{ij}$, the positive-CES update is therefore
\[
b_{ij}^{t+1}
=
B_i
\frac{a_{ij}b_{ij}^t/P_j^t}
{\sum_{\ell=1}^M a_{i\ell}b_{i\ell}^t/P_\ell^t}.
\]

Now consider a pure Lindahl market with linear production $G_L(y)=\sum_k y_k$. The producer response becomes the separable problem of maximizing \(\sum_k Q_k^t\log y_k-\sum_k y_k\),
and hence
\(
y_k^t=Q_k^t.
\)
For linear utilities $u_i(\bby)=\sum_k d_{ik}y_k$, the buyer update becomes
\[
c_{ik}^{t+1}
=
B_i
\frac{d_{ik}Q_k^t}
{\sum_{\ell=1}^K d_{i\ell}Q_\ell^t}.
\]

Thus the buyer-side update in the Fisher and Lindahl benchmarks is the same proportional-response principle: expenditure is reallocated according to the current utility contribution of each coordinate.
What differs is the expenditure-to-quantity map.  Fixed private supply converts aggregate expenditure into proportional shares, whereas linear public-good cost converts aggregate expenditure directly into provision.
Under a general convex cost \(G\), the expenditure-to-quantity map is replaced by the corresponding producer-response step.

\section{Gross-Substitutes Proportional Response}
\label{sec:gs}

This section moves beyond homogeneous CES utilities and studies proportional-response dynamics under gross-substitutes preferences in pure Lindahl economies with convex production.
We combine the producer-response step with the corresponding-price approach of \citet{cheung2025proportional}: aggregate expenditures determine the public bundle through the producer-response problem induced by \(G\), and buyers then update expenditures using personalized prices that support this bundle as their Marshallian demand.
Under gross substitutes and normality, the dynamics converges in allocations and expenditures, with price convergence on goods with positive equilibrium provision; through publicization, the same guarantees extend to the corresponding mixed Fisher--Lindahl and team-good economies under the stated assumptions.

\paragraph{Demand assumptions.}
There are \(K\) public goods. Buyer \(i\) values the public goods in a nonempty interest set \(S_i\subseteq[K]\), with utility \(u_i:\R_+^{S_i}\to\R_+\). If the producer supplies \(\bby\in\R_+^K\), buyer \(i\) evaluates the restricted bundle \(\bby_{S_i}:=(y_k)_{k\in S_i}\).  We assume \(\bigcup_i S_i=[K]\).

Throughout this section, each \(u_i\) is continuous on \(\R_+^{S_i}\), differentiable on \(\R_{++}^{S_i}\), strictly increasing, concave, and strictly quasiconcave on \(\R_+^{S_i}\).
For \(\bbq_i\in\R_{++}^{S_i}\) and budget \(\widehat B_i>0\), buyer \(i\)'s Marshallian demand is thus
\[
D_i(\bbq_i;\widehat B_i)
:=
\argmax_{\bbz_i\in\R_+^{S_i}}
\left\{
u_i(\bbz_i):
\sum_{k\in S_i}q_{ik}z_{ik}\le \widehat B_i
\right\}.
\]
Under the preceding assumptions, this demand is single-valued and continuous at strictly positive prices, and
exhausts the budget.
For buyer \(i\)'s actual budget \(B_i\), we abbreviate \(D_i(\bbq_i):=D_i(\bbq_i;B_i)\).

\begin{definition}[Gross substitutes and normal demand]
\label{def:gs-normal}
Buyer \(i\)'s demand satisfies \emph{gross substitutes} on \(S_i\) if, for every \(\widehat B_i>0\), every \(\bbq_i,\bbq_i'\in\R_{++}^{S_i}\) with \(\bbq_i\le\bbq_i'\), and every \(k\in S_i\) whose price is unchanged,
\[
q_{ik}=q_{ik}'
\quad\Longrightarrow\quad
D_{ik}(\bbq_i;\widehat B_i)
\le
D_{ik}(\bbq_i';\widehat B_i).
\]
Buyer \(i\)'s demand is \emph{normal} on \(S_i\) if, for every \(\bbq_i\in\R_{++}^{S_i}\), every \(0<\widehat B_i\le\widehat B_i'\), and every \(k\in S_i\),
\[
D_{ik}(\bbq_i;\widehat B_i)
\le
D_{ik}(\bbq_i;\widehat B_i').
\]
\end{definition}

Both properties are imposed only on \(S_i\), and throughout this section every buyer's demand satisfies both.

\subsection{The Proportional-Response Procedure}
\label{sec:gs-general-cost}

For positive-CES utilities with \(0<\rho_i<1\), Marshallian demand satisfies gross substitutes and normality, and the buyer update \eqref{eq:pure-lindahl-pr-update} can be expressed through personalized prices associated with the current bundle.
For \(\bbz_i\in\R_{++}^{S_i}\), let
\[
N_i(\bbz_i):=\sum_{k\in S_i}z_{ik}\partial_k u_i(\bbz_i),
\qquad
s_{ik}(\bbz_i):=
B_i\frac{\partial_k u_i(\bbz_i)}{N_i(\bbz_i)},
\]
and write \(\boldsymbol{s}_i(\bbz_i):=(s_{ik}(\bbz_i))_{k\in S_i}\).

\begin{lemma}[Corresponding prices]
\label{lem:gs-corresponding-price}
For every buyer \(i\) and every
\(\bbz_i\in\R_{++}^{S_i}\), we have
\(\boldsymbol{s}_i(\bbz_i)\in\R_{++}^{S_i}\),
\[
D_i(\boldsymbol{s}_i(\bbz_i))=\bbz_i,
\qquad
\sum_{k\in S_i}s_{ik}(\bbz_i)z_{ik}=B_i.
\]
\end{lemma}

We call \(\boldsymbol{s}_i(\bbz_i)\) the \emph{corresponding price} of \(\bbz_i\).
The expenditure associated with this price--bundle pair is \(z_{ik}s_{ik}(\bbz_i)\).
For positive-CES utility,
\[
z_{ik}s_{ik}(\bbz_i)
=
B_i
\frac{d_{ik}z_{ik}^{\rho_i}}
     {\sum_{\ell\in S_i}d_{i\ell}z_{i\ell}^{\rho_i}},
\]
which is exactly the buyer update \eqref{eq:pure-lindahl-pr-update}.
We use this corresponding-price expenditure rule to extend the buyer-response step to the broader gross-substitutes class considered here.

We now formulate the dynamics in expenditure variables.
Let
\(
\mathcal C_i
:=
\left\{
\mc_i\in\R_+^{S_i}:
\sum_{k\in S_i}c_{ik}=B_i
\right\},
\
\mathcal C:=\prod_i\mathcal C_i,
\)
and, for \(\mc\in\mathcal C\), write
\(
Q_k(\mc):=\sum_{i:k\in S_i}c_{ik}.
\)
As in the CES proportional-response dynamics, the aggregate expenditure vector \(\mQ\) determine the public bundle through the producer-response map
\begin{equation}
\label{eq:gs-producer-response}
Y(\mQ)
:=
\argmax_{\bby\ge0}
\left\{
\sum_{k=1}^K Q_k\log y_k-G(\bby)
\right\}.
\end{equation}
Under the standing production assumptions, this optimization is attained, and every \(\bby\in Y(\mQ)\) is strictly positive whenever \(\mQ\gg0\).

\paragraph{Gross-substitutes proportional-response procedure with production.}
Initialize \(\mc^0\in\mathcal C\) with \(c_{ik}^0>0\) for all \(k\in S_i\).  Given \(\mc^t\) at iteration \(t\), construct \(\mc^{t+1}\) as follows.

\begin{enumerate}[(1)]
\item Aggregate current expenditures as \(Q_k^t:=Q_k(\mc^t)=\sum_{i:k\in S_i}c_{ik}^t\).

\item Choose a producer response \(\bby^t\in Y(\mQ^t)\), and define the aggregate supporting producer price \(\bar q_k^t:=Q_k^t/y_k^t\).

\item For each buyer, form the corresponding price vector \(\boldsymbol{s}_i^t:=\boldsymbol{s}_i(\bby^t_{S_i})\) on her interest set.

\item Update buyer expenditures by
\begin{equation}
\label{eq:gs-public-update}
c_{ik}^{t+1}=y_k^t s_{ik}^t,
\qquad
k\in S_i .
\end{equation}
\end{enumerate}

By \cref{lem:gs-corresponding-price}, each buyer spends exactly \(B_i\) after the update.  If \(\mc^t\) is strictly positive on each interest set, then \(\mQ^t\gg0\), \(\bby^t\gg0\), and \(\boldsymbol{s}_i^t\in\R_{++}^{S_i}\).  Hence \(\mc^{t+1}\) is again strictly positive on each interest set.  By induction, \(\mQ^t\gg0\) and \(\bby^t\gg0\) for every iteration \(t\).

\subsection{One-Step Lyapunov Descent}
\label{sec:gs-descent}

To prove convergence, we use a Lyapunov function comparing the current aggregate-expenditure profile with that of a benchmark equilibrium, with production entering through the producer-response map induced by~\(G\).
Fix a benchmark pure Lindahl equilibrium \(\mathcal E^*=(\bby^*,(\bbq_i^*)_i)\).
Define the equilibrium expenditures by \(c_{ik}^*:=q_{ik}^*y_k^*\) and \(Q_k^*:=\sum_{i:k\in S_i}c_{ik}^*=\bar q_k^*y_k^*\).
We consider
\begin{equation}
\label{eq:gs-general-potential}
\Phi_G^t
:=
\sum_{k=1}^K Q_k^*\log\frac{Q_k^*}{Q_k^t},
\end{equation}
with the convention \(0\log(0/a)=0\) for \(a>0\).
Since \(\sum_kQ_k^t=\sum_kQ_k^*=\sum_iB_i\), \(\Phi_G^t\) is the relative entropy between the two aggregate-expenditure profiles; hence \(\Phi_G^t\ge0\), with equality exactly when \(\mQ^t=\mQ^*\).

Before establishing the bound of one-step change \(\Phi_G^{t+1}-\Phi_G^t\), we record that the equilibrium personalized prices are strictly positive on every buyer's interest set; hence \(\bbq_i^*\in\R_{++}^{S_i}\), and \(D_i(\bbq_i^*)\) is well defined.

\begin{fact}[Positive personalized equilibrium prices]
\label{fact:gs-positive-equilibrium-prices}
At any benchmark pure Lindahl equilibrium with production and interest sets,
\[
\bbq_i^*\in\R_{++}^{S_i},
\qquad
D_i(\bbq_i^*)=\bby_{S_i}^*
\]
for every buyer \(i\).
Consequently,
\(
\bar q_k^*:=\sum_{i:k\in S_i}q_{ik}^*>0
\)
for every \(k\in[K]\), and
\[
\bby^*
\in
\argmax_{\bby\ge0}
\left\{
\sum_{k=1}^K\bar q_k^*y_k-G(\bby)
\right\}.
\]
\end{fact}

\begin{proof}
Fix buyer \(i\).  If \(q_{ik}^*=0\) for some \(k\in S_i\), then \(\bby^*_{S_i}+\tau \bbe^k\) is affordable for every \(\tau>0\) whenever \(\bby^*_{S_i}\) is affordable.  Strict monotonicity gives \(u_i(\bby^*_{S_i}+\tau \bbe^k)>u_i(\bby^*_{S_i})\), contradicting buyer optimality.  Hence \(\bbq_i^*\in\R_{++}^{S_i}\).  The remaining claims are the buyer and producer optimality in the restricted notation.
\end{proof}

We first use the expenditure update to eliminate the current provision level from the ratio of successive aggregate expenditures.
Since
\(Q_k^t=y_k^t\bar q_k^t\) and
\(Q_k^{t+1}=y_k^t\sum_{i:k\in S_i}s_{ik}^t\),
\[
\Phi_G^{t+1}-\Phi_G^t
=
\sum_{k=1}^K
Q_k^*
\log
\frac{\bar q_k^t}{\sum_{i:k\in S_i}s_{ik}^t}.
\]
Introducing the equilibrium aggregate prices and applying the log-sum
inequality then converts this good-level comparison into personalized-price
comparisons:
\begin{equation}
\label{eq:gs-potential-pre-decomposition}
\Phi_G^{t+1}-\Phi_G^t
\le
\sum_{i=1}^N\sum_{k\in S_i}
c_{ik}^*\log\frac{q_{ik}^*}{s_{ik}^t}
-
\sum_{k=1}^K
Q_k^*\log\frac{\bar q_k^*}{\bar q_k^t}.
\end{equation}

To put the personalized-price term in a form that can be bounded using
gross substitutes, we add and subtract the equilibrium-price value
of the bundle change:
\[
\sum_{i=1}^N\sum_{k\in S_i}q_{ik}^*(y_k^t-y_k^*)
=
\sum_{k=1}^K\bar q_k^*(y_k^t-y_k^*).
\]
Accordingly, define
\begin{align}
\Gamma_i^t
&:=
\sum_{k\in S_i}
c_{ik}^*\log\frac{q_{ik}^*}{s_{ik}^t}
-
\sum_{k\in S_i}
q_{ik}^*(y_k^t-y_k^*),
\label{eq:gs-buyer-gap}
\\
\Lambda_G^t
&:=
\sum_{k=1}^K
\bar q_k^*(y_k^t-y_k^*)
-
\sum_{k=1}^K
Q_k^*\log\frac{\bar q_k^*}{\bar q_k^t}.
\label{eq:gs-producer-correction}
\end{align}

\begin{proposition}[One-step descent]
\label{prop:gs-gap-decomposition}
For every iterate of the gross-substitutes proportional-response procedure,
\begin{equation}
\label{eq:gs-gap-decomposition}
\Phi_G^{t+1}-\Phi_G^t
\le
\sum_{i=1}^N\Gamma_i^t+\Lambda_G^t.
\end{equation}
\end{proposition}

We next show that the terms \(\Gamma_i^t\) and \(\Lambda_G^t\) are both nonpositive.
For the buyer-side term \(\Gamma_i^t\), we adapt the one-buyer argument of \citet{cheung2025proportional} to personalized prices on the interest set \(S_i\).

\begin{lemma}[One-buyer gross-substitutes logarithmic inequality]
\label{lem:gs-demand-inequality}
Fix buyer \(i\) and suppress the index \(i\).  For all
\(\bbq,\bbq'\in\R_{++}^{S_i}\),
\begin{equation}
\label{eq:gs-demand-inequality}
\sum_{k\in S_i}
q_kD_k(\bbq)
\log\frac{q_k}{q_k'}
\le
\sum_{k\in S_i}
q_k\bigl(D_k(\bbq')-D_k(\bbq)\bigr).
\end{equation}
Equality can hold only if \(D(\bbq')=D(\bbq)\).
\end{lemma}

Applying \cref{lem:gs-demand-inequality} with
\(\bbq=\bbq_i^*\) and \(\bbq'=\boldsymbol{s}_i^t\), and using
\(
D_i(\bbq_i^*)=\bby^*_{S_i},
\
D_i(\boldsymbol{s}_i^t)=\bby^t_{S_i},
\)
gives
\[
\Gamma_i^t\le0,
\]
with equality only if
\(\bby^t_{S_i}=\bby^*_{S_i}\).
Normality is used only in the proof of this lemma, whereas gross substitutes is used there and again in the boundary-stability argument of \cref{lem:gs-boundary-exclusion}.

We next bound the producer correction term \(\Lambda_G^t\).
Under fixed supply, the provision term vanishes and the remaining term is the negative of a relative entropy, hence nonpositive.
With endogenous production, bounding the full term instead uses the same structural convexity underlying the curvature bound in \cref{lem:pure-ces-curvature}.
Recall that, for
\(
h(\mQ)=\sum_k Q_k\log Q_k,
\)
if \(\mathcal V_G^L\) denotes the producer-response value, then
\(h-\mathcal V_G^L\) is convex for every convex \(G\).
Together with equilibrium producer optimality, this gives
\[
\sum_k\bar q_k^*(y_k^t-y_k^*)
\le
G(\bby^t)-G(\bby^*)
\le
\sum_k Q_k^*\log\frac{\bar q_k^*}{\bar q_k^t},
\]
where the first inequality follows from equilibrium producer optimality and
the second from the convexity of \(h-\mathcal V_G^L\).

\begin{lemma}[Producer correction]
\label{lem:gs-producer-correction}
For every iterate with \(\bby^t\in Y(\mQ^t)\),
\(
\Lambda_G^t\le0.
\)
\end{lemma}

Combining \cref{prop:gs-gap-decomposition,lem:gs-demand-inequality,lem:gs-producer-correction},
we obtain
\[
\Phi_G^{t+1}\le\Phi_G^t
\qquad\text{for every }t\ge0.
\]
Since \(\Phi_G^t\ge0\), the sequence \((\Phi_G^t)_t\) is nonincreasing and
bounded below, and therefore converges to a finite limit.

\subsection{Convergence}
\label{sec:gs-convergence}

We now use convergence of the Lyapunov values to establish convergence of the iterates.
Under the standing compact-sublevel condition on \(G\), the producer-response
sequence is contained in a compact set, so we may fix a convergent subsequence \(\bby^{t_h}\to\widetilde{\bby}\).
Since \(\widetilde y\) may have zero coordinates, compactness of the provision sequence alone does not guarantee that the corresponding prices admit a strictly positive, finite accumulation point. To handle this boundary issue, we clip the corresponding prices relative to \(q_i^*\) and extract convergent subsequences of the clipped prices.
The following lemma shows that if a clipped-price limit induces the benchmark demand for every buyer, then \(\bby^{t_h}\to\bby^*\), with the corresponding expenditure and price convergence.

\begin{lemma}[Boundary stability]
\label{lem:gs-boundary-exclusion}
Let \((t_h)_h\) be a subsequence such that
\(\bby^{t_h}\to\widetilde{\bby}\), and for each buyer set
\(\bbq_i^{t_h}:=\boldsymbol{s}_i^{t_h}\).
There exists \(\epsilon_0>0\) such that the following holds for every
\(\epsilon\in(0,\epsilon_0)\).  Define the clipped prices
\[
\widetilde q_{ik}^{t_h}
:=
\max\!\left\{
\epsilon q_{ik}^*,
\min\!\left\{q_{ik}^{t_h},\epsilon^{-1}q_{ik}^*\right\}
\right\},
\qquad k\in S_i .
\]
After passing to a further subsequence, suppose that
\(\widetilde{\bbq}_i^{t_h}\to\widetilde{\bbq}_i^+\) for every buyer \(i\).
If \(D_i(\widetilde{\bbq}_i^+)=\bby_{S_i}^*\) for every buyer \(i\), then
\[
\bby^{t_h}\to\bby^*,
\qquad
q_{ik}^{t_h}\to q_{ik}^*
\quad\text{for }k\in S_i\text{ with }y_k^*>0,
\]
and
\[
q_{ik}^{t_h}y_k^{t_h}\to q_{ik}^*y_k^*
\qquad\text{for every }k\in S_i .
\]
\end{lemma}

It remains to verify the hypothesis \(D_i(\widetilde{\bbq}_i^+)=\bby_{S_i}^*\) of \cref{lem:gs-boundary-exclusion}. If a limiting clipped price induced a demand different from \(\bby_{S_i}^*\) for some buyer, the clipping comparison and the strict part of \cref{lem:gs-demand-inequality} would keep the corresponding \(\Gamma_i^{t_h}\) uniformly negative, contradicting convergence of \((\Phi_G^t)_t\) through the one-step descent bound.

\begin{theorem}[Convergence for public gross-substitutes proportional response]
\label{thm:gs-general-cost-convergence}
Assume the standing utility conditions of this section, and assume that every buyer satisfies \cref{def:gs-normal} on her interest set.  Let \(\mathcal E^*=(\bby^*,(\bbq_i^*)_{i=1}^N)\) be a pure Lindahl equilibrium with production and interest sets.  Start from a strictly positive expenditure profile \(\mc^0\in\mathcal C\) and generate iterates by the gross-substitutes proportional-response procedure.  Assume the producer responses \(\bby^t\) exist and remain in a compact subset of \(\R_+^K\).  Then
\[
\bby^t\to \bby^*,
\]
and
\[
c_{ik}^t\to c_{ik}^*,
\qquad
Q_k^t\to Q_k^*
\]
for every buyer \(i\) and every \(k\in S_i\), and for every public good \(k\in[K]\), respectively.  Moreover,
\[
s_{ik}^t\to q_{ik}^*
\quad\text{for every }i\text{ and every }k\in S_i\text{ with }y_k^*>0,
\]
and
\[
\bar q_k^t\to\bar q_k^*
\quad\text{for every }k\in[K]\text{ with }y_k^*>0.
\]
\end{theorem}

The details are given in Appendix~\ref{app:gs-proofs}. Price convergence is restricted to goods with \(y_k^*>0\): when \(y_k^*=0\), equilibrium need not determine a unique personalized price.
Expenditures nevertheless converge on every coordinate, and equal zero on such goods at equilibrium.

Under the assumptions of this section, the global convergence result further implies equilibrium uniqueness. Since the dynamics is independent of the choice of benchmark equilibrium, the same trajectory must converge to any equilibrium chosen as the benchmark.

\begin{corollary}[Equilibrium uniqueness on identified coordinates]
\label{cor:gs-equilibrium-uniqueness}
Under the assumptions of \cref{thm:gs-general-cost-convergence}, if a pure Lindahl equilibrium with production and interest sets exists, then the equilibrium allocation \(\bby^*\), the buyer-good expenditures
\[
c_{ik}^*:=q_{ik}^*y_k^*
\qquad(i\in[N],\ k\in S_i),
\]
and the aggregate expenditures
\[
Q_k^*:=\sum_{i:k\in S_i}c_{ik}^*=\bar q_k^*y_k^*
\qquad(k\in[K])
\]
are unique.  Moreover, on every public good \(k\) with \(y_k^*>0\), the personalized Lindahl prices \(q_{ik}^*\) for all buyers \(i\) with \(k\in S_i\), and the aggregate producer price \(\bar q_k^*\), are unique.  On coordinates with \(y_k^*=0\), prices are not identified by the convergence theorem and may be nonunique.
\end{corollary}

\section{Signed Fisher--Lindahl Economies with Production}
\label{sec:signed-lindahl-production}
The preceding sections study the goods setting, where utilities and equilibrium prices are nonnegative. We now allow signed utilities and prices, so that private or public coordinates may have positive or negative utility effects that differ across buyers. Accordingly, equilibrium prices may involve both charges for desirable coordinates and compensation for undesirable ones.
Building on the competitive-equilibrium treatment of goods and chores in \citet{bogomolnaia2017competitive}, we extend the Fisher--Lindahl equilibrium with production while retaining the same buyer-optimality and producer-optimality structure, the mixed private--public allocation, and general convex production technology.

The signed model exhibits distinct behavior across classes of instances.
When there exists a feasible allocation that gives positive utility to every buyer for whom positive utility is attainable and zero utility to the rest, the positive signed equilibrium retains the convex planner characterization of \cref{sec:planner} under a relative-interior qualification.
In contrast, the logarithmic program associated with negative signed equilibria is generally nonconvex, and regular equilibria require compatible buyer-side demand and producer-side profit support. Such compatibility may fail even when a feasible allocation gives every buyer strictly negative utility, so signed equilibria need not exist, unlike in the pure private setting with fixed supply~\citep{bogomolnaia2017competitive}.
More generally, production constraints may make every feasible allocation violate the required utility-sign pattern, ruling out equilibrium before any supporting prices are considered.
We treat zero utility as the neutral boundary case, and publicization continues to preserve equilibrium allocations. Proofs and auxiliary examples are deferred to Appendix~\ref{app:signed-lindahl-proofs}.

\subsection{Signed Equilibrium and Structural Properties}
\label{subsec:sl-model-publicization}

\paragraph{Signed mixed Fisher--Lindahl economy.}
We retain from \cref{sec:preliminaries} the mixed private--public commodity structure. Buyer \(i\) receives a private bundle \(\bbx_i\in\R_+^M\), all buyers consume the common public bundle \(\bby\in\R_+^{K}\), and \(\bar{\bbx}:=\sum_i\bbx_i\). We adopt utility assumptions that accommodate signed preferences: throughout this section,
\(
u_i:\R_+^M\times\R_+^{K}\to\R
\)
is continuous, concave, and homogeneous of degree one. Thus, utilities need not be nonnegative or coordinatewise nondecreasing, and \(u_i(\bbx_i,\bby)\) may be positive, zero, or negative. Production is represented as before by a proper, lower-semicontinuous, convex cost function
\(
G:\R^{M+K}\to{\R\cup\{+\infty\}},
\)
with \(+\infty\) representing infeasibility.
We retain the compact-sublevel condition on \(G\) from \cref{sec:model}, but drop the assumption of a feasible allocation that strictly improves every buyer over zero consumption.

To define buyer demand, let \(\bbp\in\R^M\) denote the common private-good price and \(\bbq_i\in\R^{K}\) buyer \(i\)'s personalized public-good price.
For a signed income \(e\in\R\), buyer \(i\)'s Marshallian demand correspondence is
\begin{equation}
\label{eq:sl-mixed-demand}
\mathcal D_i(\bbp,\bbq_i,e)
:=
\argmax_{\bbx_i\ge 0,\;\bby\ge 0}
\left\{
u_i(\bbx_i,\bby):
\langle\bbp,\bbx_i\rangle+\langle\bbq_i,\bby\rangle\le e
\right\}.
\end{equation}
Unlike in the goods regime, the signed model admits zero-utility optima for which homogeneity does not force budget exhaustion, so utility-maximizing bundles may differ in expenditure. To resolve this indeterminacy, we follow \citet{bogomolnaia2017competitive} and select expenditure-minimal utility maximizers:
\begin{equation}
\label{eq:sl-mixed-expmin-demand}
\widetilde{\mathcal D}_i(\bbp,\bbq_i,e)
:=
\operatorname*{arg\,min}_{(\bbx_i,\bby)\in
\mathcal D_i(\bbp,\bbq_i,e)}
\left\{
\langle\bbp,\bbx_i\rangle+\langle\bbq_i,\bby\rangle
\right\}.
\end{equation}
We set \(\widetilde{\mathcal D}_i(\bbp,\bbq_i,e)=\emptyset\) if demand is empty or the minimum is not attained.
This refinement is used below to characterize equilibrium utility signs and to preserve buyer demand under publicization.

\begin{definition}[Signed mixed Fisher--Lindahl equilibrium]
\label{def:sl-mixed-signed-equilibrium}
Fix entitlements \(B_i>0\). A tuple
\[
\bigl((\bbx_i^*)_{i=1}^N,\bby^*,\bbp^*,(\bbq_i^*)_{i=1}^N,\sigma\bigr),
\qquad \sigma\in\{-1,0,+1\},
\]
is a signed mixed Fisher--Lindahl equilibrium if:
\begin{enumerate}
\item \((\bbx_i^*,\bby^*)\in\widetilde{\mathcal D}_i(\bbp^*,\bbq_i^*,\sigma B_i)\) for every buyer \(i\);
\item writing \(\bar{\bbx}^*:=\sum_i\bbx_i^*\) and \(\bar{\bbq}^*:=\sum_i\bbq_i^*\),
\[
(\bar{\bbx}^*,\bby^*)
\in
\argmax_{\boldsymbol{\xi},\boldsymbol{\eta}\ge0}
\{\langle\bbp^*,\boldsymbol{\xi}\rangle+
\langle\bar{\bbq}^*,\boldsymbol{\eta}\rangle-G(\boldsymbol{\xi},\boldsymbol{\eta})\}.
\]
\end{enumerate}
\end{definition}

We refer to \(\sigma=+1\), \(\sigma=-1\), and \(\sigma=0\) as the \emph{positive-income, negative-income, and zero-income} cases, respectively. To distinguish buyers according to whether strictly positive utility is attainable for them, define buyer \(i\)'s \emph{positive potential} by
\begin{equation}
\label{eq:sl-positive-potential}
\rho_i^{\rm pot}:=
\max\left\{
 u_i(\bbx_i,\bby):
 \bbx_i\ge0,\ \bby\ge0,\
 \langle\mathbf 1,\bbx_i\rangle+\langle\mathbf 1,\bby\rangle\le1
\right\}.
\end{equation}
By homogeneity, \(\rho_i^{\rm pot}>0\) exactly when buyer \(i\) can attain positive utility at some nonnegative bundle. This potential is defined on the buyer's consumption set, independently of production feasibility. Accordingly, let
\begin{equation}
\label{eq:sl-positive-buyers}
\mathcal A_+:=\{i\in[N]:\rho_i^{\rm pot}>0\},
\qquad
\mathcal A_0:=[N]\setminus\mathcal A_+.
\end{equation}
For every \(r\in\mathcal A_0\), homogeneity implies \(u_r(\bbx_r,\bby)\le 0\) for all \(\bbx_r\ge 0\) and \(\bby\ge 0\).
The next lemma relates the sign of equilibrium income to the resulting utility signs.

\begin{lemma}[Demand-implied signs]
\label{lem:sl-demand-signs}
Consider a signed mixed Fisher--Lindahl equilibrium with allocation
\(\bigl((\bbx_i^*)_{i\in[N]},\bby^*\bigr)\), finite prices, and income sign
\(\sigma\). Let \(\mathcal A_+\) and \(\mathcal A_0\) be defined as in
\eqref{eq:sl-positive-buyers}. Then the equilibrium utilities satisfy:
\begin{enumerate}
\item if \(\sigma=+1\), then \(u_i(\bbx_i^*,\bby^*)>0\) for every \(i\in\mathcal A_+\), and \(u_r(\bbx_r^*,\bby^*)=0\) for every \(r\in\mathcal A_0\);
\item if \(\sigma=0\), then \(u_i(\bbx_i^*,\bby^*)=0\) for every \(i\in[N]\);
\item if \(\sigma=-1\), then \(u_i(\bbx_i^*,\bby^*)<0\) for every \(i\in[N]\).
\end{enumerate}
\end{lemma}

The income-sign cases apply to individual equilibria, and an economy may admit equilibria with different income signs. We later analyze the positive-, negative-, and zero-income equilibrium cases in that order.

\paragraph{Publicization in the signed economy.}
The publicization map from \cref{sec:publicization} continues to apply. Introduce recipient blocks \(\mZ^h\in\R_+^M\), \(h\in[N]\), and define
\begin{equation}
\label{eq:sl-publicization-map}
\widehat u_i(\mZ,\bby):=u_i(\mZ^i,\bby),
\qquad
\widehat G(\mZ,\bby):=G\left(\sum_{h=1}^N\mZ^h,\bby\right).
\end{equation}
For each buyer \(i\), write
\(
\widehat{\boldsymbol{\pi}}_i
:=\bigl((\boldsymbol{\lambda}_i^h)_{h\in[N]},\bbr_i\bigr)
\in\R^{NM+K},
\)
where \(\boldsymbol{\lambda}_i^h\in\R^M\) is buyer \(i\)'s personalized signed price vector for recipient block \(h\), and \(\bbr_i\in\R^K\) is her personalized price vector for the original public goods. A signed pure Lindahl equilibrium of the publicized economy is defined using the utilities \(\widehat u_i\), the corresponding personalized signed budgets, the expenditure-minimal demand refinement in \eqref{eq:sl-mixed-expmin-demand}, and producer profit maximization under the aggregate price \(\sum_i\widehat{\boldsymbol{\pi}}_i\).

\begin{theorem}[Signed publicization equivalence]
\label{thm:sl-publicization-equivalence}
Fix \(\sigma\in\{-1,0,+1\}\). Consider a signed mixed Fisher--Lindahl economy and its publicized pure Lindahl economy defined in \eqref{eq:sl-publicization-map}. Their equilibrium allocation sets coincide under the identification \(\bbx_i=\mZ^i\). More precisely:
\begin{enumerate}
\item Suppose that
\(
\bigl((\bbx_i^*)_i,\bby^*,\bbp^*,(\bbq_i^*)_i,\sigma\bigr)
\)
is a signed mixed Fisher--Lindahl equilibrium. Define
\[
\mZ^{h,*}:=\bbx_h^*,\qquad
\boldsymbol{\lambda}_i^{h,*}:=
\begin{cases}
\bbp^*,&h=i,\\
0,&h\ne i,
\end{cases}
\qquad
\bbr_i^*:=\bbq_i^*.
\]
Then
\(
\bigl((\mZ^*,\bby^*),(\widehat{\boldsymbol{\pi}}_i^*)_i,\sigma\bigr)
\)
is a signed pure Lindahl equilibrium of the publicized economy.

\item Conversely, suppose that
\(
\bigl((\mZ^*,\bby^*),(\widehat{\boldsymbol{\pi}}_i^*)_i,\sigma\bigr)
\)
is a signed pure Lindahl equilibrium of the publicized economy. Define \(\bbx_i^*:=\mZ^{i,*}\), \(\bbq_i^*:=\bbr_i^*\), and \(\bbp^*\in\R^M\) by
\begin{equation}
\label{eq:sl-projected-prices}
p_j^*:=\max_{h\in[N]}\sum_{i=1}^N\lambda_{ij}^{h,*},
\qquad j\in[M].
\end{equation}
Then
\(
\bigl((\bbx_i^*)_i,\bby^*,\bbp^*,(\bbq_i^*)_i,\sigma\bigr)
\)
is a signed mixed Fisher--Lindahl equilibrium.
\end{enumerate}
\end{theorem}

By contrast, privatization need not preserve equilibrium in the signed setting. Although the correspondence in \cref{thm:privatization-equivalence} continues to hold for signed prices and incomes with expenditure-minimal demand when each buyer is restricted to purchasing her own copies as in \cref{def:privatized-fisher-equilibrium}, this restriction is no longer without loss of generality. In the unrestricted privatized Fisher economy, a negative price on another buyer's copy allows a buyer to reduce her expenditure indefinitely without affecting her utility, rendering her expenditure-minimal demand, defined analogously to~\eqref{eq:sl-mixed-expmin-demand}, empty. Moreover, without monotonicity, reassigning a zero-priced copy to its designated buyer may reduce that buyer's utility, invalidating the reassignment argument in \cref{sec:privatization}.

Signed equilibria also retain a production-sensitive efficiency guarantee: no feasible allocation can weakly improve every buyer's utility while weakly reducing production cost, with at least one strict improvement. Appendix~\ref{subsec:app-sl-demand-publicization} formalizes this notion as \emph{resource-cost Pareto optimality} and proves that every signed mixed Fisher--Lindahl equilibrium satisfies it.

\subsection{The Positive Regime: Convex Characterization}
\label{subsec:sl-positive-negative}
The positive regime consists of instances admitting a feasible allocation that gives strictly positive utility to every buyer in \(\mathcal A_+\) and zero utility to every buyer in \(\mathcal A_0\). By \cref{lem:sl-demand-signs}, this sign pattern is necessary for a positive-income equilibrium. For such allocations, the logarithmic objective from \cref{sec:planner} applies unchanged to buyers in \(\mathcal A_+\), while buyers in \(\mathcal A_0\) are incorporated through the constraints \(u_r(\bbx_r,\bby)\ge0\), which are equivalent to zero utility.
These buyers spend zero in a positive-income equilibrium: zero consumption is optimal, and any zero-utility bundle with negative expenditure could be scaled to contradict expenditure minimality. Their budgets therefore do not enter the logarithmic objective.
This yields the following positive-side planner program.
\begin{equation}
\label{eq:sl-pos-program}
\min_{\substack{\bbx_i\ge0,\ i\in[N]\\ \bby\ge0}}
\left\{
G\left(\sum_{i=1}^N\bbx_i,\bby\right)
-
\sum_{i\in\mathcal A_+}B_i\log u_i(\bbx_i,\bby)
\right\}
\quad
\text{s.t.}\quad
u_r(\bbx_r,\bby)\ge0\quad r\in\mathcal A_0.
\end{equation}
Similarly, we use the extended-value convention that the objective is \(+\infty\) whenever \(u_i(\bbx_i,\bby)\le0\) for some \(i\in\mathcal A_+\).

Formally, we work with the corresponding allocation-space domains for production feasibility, positive utility of buyers in \(\mathcal A_+\), and zero utility of buyers in \(\mathcal A_0\).
Define the production domain
\[  \mathcal D_G := \left\{ ((\bbx_i)_{i\in[N]},\bby)\in\R_+^{NM+K}: \left(\sum_{i=1}^N\bbx_i,\bby\right)\in\operatorname{dom}G \right\}, \]
and the buyer-side domains
\[  \mathcal D_i^+ := \left\{ ((\bbx_h)_{h\in[N]},\bby)\in\R_+^{NM+K}: u_i(\bbx_i,\bby)>0 \right\} \qquad (i\in\mathcal A_+), \]
\[  \mathcal D_r^0 := \left\{ ((\bbx_h)_{h\in[N]},\bby)\in\R_+^{NM+K}: u_r(\bbx_r,\bby)\ge0 \right\} \qquad (r\in\mathcal A_0). \]
We say that the \emph{positive relative-interior qualification} holds if
\begin{equation}
\label{eq:sl-positive-ri-cq}
 \operatorname{ri}(\mathcal D_G) \cap \bigcap_{i\in\mathcal A_+}\operatorname{ri}(\mathcal D_i^+) \cap \bigcap_{r\in\mathcal A_0}\operatorname{ri}(\mathcal D_r^0) \neq\emptyset,
\end{equation}
where an intersection over an empty index set is omitted.

\begin{theorem}[Convex characterization of the positive regime]
\label{thm:sl-positive-characterization}
Suppose the positive relative-interior qualification \eqref{eq:sl-positive-ri-cq} holds. For any feasible mixed allocation \(((\bbx_i^*)_i,\bby^*)\), the following are equivalent:
\begin{enumerate}
\item \(((\bbx_i^*)_i,\bby^*)\) solves Program~\eqref{eq:sl-pos-program};
\item there exist signed prices \(\bbp^*\in\R^M\) and \(\bbq_i^*\in\R^{K}\), \(i\in[N]\), such that
\[
\bigl((\bbx_i^*)_{i=1}^N,\bby^*,\bbp^*,(\bbq_i^*)_{i=1}^N,+1\bigr)
\]
is a signed mixed Fisher--Lindahl equilibrium.
\end{enumerate}
\end{theorem}

Under the compact-sublevel condition on \(G\), the relative-interior qualification~\eqref{eq:sl-positive-ri-cq} also guarantees attainment of Program~\eqref{eq:sl-pos-program}; hence a positive-income signed Fisher--Lindahl equilibrium exists.\footnote{\noprotrusion Write \(a=((\bbx_i)_i,\bby)\) and \(z=(\sum_i\bbx_i,\bby)\). By convexity, intersecting the segment from the reference point \(\boldsymbol{\zeta}\) to \(z\) with the boundary of a ball containing its compact reference sublevel gives \(G(z)\ge c\|z\|_1-d\) for sufficiently large feasible \(z\), with \(c>0\). Continuity and homogeneity give \(u_i(\bbx_i,\bby)\le C_i\|z\|_1\). Thus the objective is bounded below by \(c\|z\|_1-B_+\log\|z\|_1-C\), where \(B_+:=\sum_{i\in\mathcal A_+}B_i\), and this bound tends to \(+\infty\). Since \(\|a\|_1=\|z\|_1\), the objective is coercive in allocation space. Lower semicontinuity and a finite feasible point supplied by~\eqref{eq:sl-positive-ri-cq} then imply attainment.}
The next example illustrates this characterization when the same public coordinate benefits one buyer and harms the other, with asymmetric utilities and coupled production.

\begin{example}[Positive equilibrium with opposing public effects]
\label{ex:sl-positive-backbone}
Let \(B_1=B_2=1\). There are two private goods and one public coordinate. Write \(\bbx_i=(x_{i1},x_{i2})\), \(y\in\R_+\), \(\bar x_j:=\sum_i x_{ij}\), and define
\[
G(\bar x_1,\bar x_2,y):=
\begin{cases}
0, & \text{if }(\bar x_1,\bar x_2,y)\ge0\text{ and }\bar x_1+8\bar x_2+y\le1,\\
+\infty, & \text{otherwise}.
\end{cases}
\]
Utilities are \(u_1(\bbx_1,y)=x_{11}-y\) and \(u_2(\bbx_2,y)=\min\{2x_{22},y\}\). Thus \(y\) decreases buyer \(1\)'s utility but increases buyer \(2\)'s utility. Both buyers have positive potential, and the positive relative-interior qualification holds.
Program~\eqref{eq:sl-pos-program} selects
\[
x_{11}^*=\frac{7}{12},\qquad
x_{22}^*=\frac{1}{24},\qquad
x_{12}^*=x_{21}^*=0,\qquad
y^*=\frac{1}{12},
\]
with utilities \(u_1^*=1/2\) and \(u_2^*=1/12\).
At the selected allocation, \(2x_{22}^*=y^*\), while \(x_{11}^*>y^*\) keeps buyer \(1\)'s utility positive; the production constraint binds, balancing these competing requirements.
The allocation is supported by the common private-good price \(\bbp^*=(2,16)\) and personalized public prices \(q_1^*=-2\) and \(q_2^*=4\). In particular, buyer \(1\) faces a negative personalized price for the public coordinate that lowers her utility. The derivation and equilibrium verification are given in Appendix~\ref{subsec:app-sl-positive-negative}.
\end{example}

\subsection{Negative-Income Equilibria and Other Signed Cases}
\label{subsec:sl-nonexistence-examples}

We next turn from the positive regime to negative-income equilibria and the remaining signed cases. By \cref{lem:sl-demand-signs}, a negative-income equilibrium can exist only at a feasible allocation where every buyer has strictly negative utility. At such an allocation, \(-u_i(\bbx_i,\bby)>0\) can be viewed as buyer \(i\)'s disutility, and the corresponding logarithmic objective becomes a minimization of weighted log disutilities together with production cost.
This leads to the negative-side program
\begin{equation}
\label{eq:sl-neg-program}
\min_{\substack{\bbx_i\ge0,\ i\in[N]\\ \bby\ge0}}
\left\{
G\left(\sum_{i=1}^N\bbx_i,\bby\right)
+
\sum_{i=1}^N B_i\log\bigl(-u_i(\bbx_i,\bby)\bigr)
\right\}
\quad
\text{s.t.}\quad
u_i(\bbx_i,\bby)<0\quad i\in[N].
\end{equation}
Unlike the positive-regime program, this objective is generally nonconvex, so negative equilibria are characterized through its first-order support conditions rather than global optimality.
This parallels the mixed-manna characterization of negative competitive equilibria as critical points of the Nash product of disutilities on the Pareto frontier, which also underlies subsequent algorithmic work on chore markets \citep{bogomolnaia2017competitive,chaudhury2022competitive,chaudhury2024competitive}.

To state the first-order conditions directly in allocation space, define the extended allocation-space production cost:
\begin{equation}
\label{eq:sl-neg-allocation-production-functional}
G^{\rm ext}\bigl((\bbx_i)_i,\bby\bigr)
:=
G\left(\sum_{i=1}^N\bbx_i,\bby\right)
+
I_{\R_+^{NM+K}}\bigl((\bbx_i)_i,\bby\bigr).
\end{equation}

\begin{definition}[First-order support point of the negative program]
\label{def:sl-neg-kkt-support-point}
An allocation \(((\bbx_i^*)_{i\in[N]},\bby^*)\) is a \emph{first-order support point} of Program~\eqref{eq:sl-neg-program} if
\[ G^{\rm ext}\bigl((\bbx_i^*)_{i\in[N]},\bby^*\bigr)<+\infty, \qquad u_i(\bbx_i^*,\bby^*)<0 \quad\text{for every }i\in[N], \]
and, writing \(w_i^*:=B_i/(-u_i(\bbx_i^*,\bby^*))\), there exist supergradients \((\bbg_i^{x,*},\bbg_i^{y,*})\in\partial^+u_i(\bbx_i^*,\bby^*)\) for every \(i\in[N]\) such that
\begin{equation}
\label{eq:sl-neg-abstract-kkt-support}
\left( \bigl(w_i^*\bbg_i^{x,*}\bigr)_{i\in[N]}, \sum_{i=1}^N w_i^*\bbg_i^{y,*} \right) \in \partial G^{\rm ext}\bigl((\bbx_i^*)_{i\in[N]},\bby^*\bigr).
\end{equation}
\end{definition}

The first-order support condition~\eqref{eq:sl-neg-abstract-kkt-support} does not require local or global minimality. An equilibrium may fail to minimize this objective, which may even be unbounded below; the minimization notation specifies the objective whose support condition is used.
Condition~\eqref{eq:sl-neg-abstract-kkt-support} admits a direct price interpretation. For any selection of supergradients satisfying condition~\eqref{eq:sl-neg-abstract-kkt-support}, it yields a common private-good price \(p^*\) satisfying
$$
p^*\ge w_i^*g_i^{x,*},
\qquad
\langle p^*-w_i^*g_i^{x,*},x_i^*\rangle=0,
$$
and personalized public-good prices \(q_i^*=w_i^*g_i^{y,*}\), such that \((p^*,\sum_i q_i^*)\) supports producer profit maximization. Hence the same prices simultaneously encode buyer-side first-order support and producer-side support; Appendix~\ref{subsec:app-sl-positive-negative} gives the formal equivalence.

\begin{theorem}[Negative support characterization]
\label{thm:sl-negative-characterization}
Let \(((\bbx_i^*)_{i\in[N]},\bby^*)\) be feasible and satisfy
\(u_i(\bbx_i^*,\bby^*)<0\) for every \(i\in[N]\). Then the following are equivalent:
\begin{enumerate}
\item \(((\bbx_i^*)_{i\in[N]},\bby^*)\) is a first-order support point of
Program~\eqref{eq:sl-neg-program};
\item there exist signed prices \(\bbp^*\in\R^M\) and
\(\bbq_i^*\in\R^{K}\), \(i\in[N]\), such that
\(
\bigl((\bbx_i^*)_{i\in[N]},\bby^*,\bbp^*,(\bbq_i^*)_{i\in[N]},-1\bigr)
\)
is a signed mixed Fisher--Lindahl equilibrium.
\end{enumerate}
\end{theorem}

In fixed-supply competitive-division and chore-market models, there is no separate producer profit-support condition of the form arising here; with endogenous production, buyer- and producer-side supporting prices must additionally be compatible.
For a feasible allocation \(((\bbx_i^*)_{i\in[N]},\bby^*)\) with \(u_i(\bbx_i^*,\bby^*)<0\) for all \(i\),
write \(w_i^*:=B_i/(-u_i(\bbx_i^*,\bby^*))\) and define the buyer-side price set
\[
\mathcal B^-\bigl((\bbx_i^*)_i,\bby^*\bigr)
:=
\left\{
{(\bbp,\bar{\bbq})\in\R^M\times\R^K :}
\begin{array}{l}
\exists\,(\bbg_i^x,\bbg_i^y)\in\partial^+u_i(\bbx_i^*,\bby^*)
\text{ for all }i\in[N],\\[0.2em]
\bbp-w_i^*\bbg_i^x\in\R_+^M,\quad
\langle\bbp-w_i^*\bbg_i^x,\bbx_i^*\rangle=0
\text{ for all }i\in[N],\\[0.2em]
\bar{\bbq}=\sum_{i=1}^N w_i^*\bbg_i^y
\end{array}
\right\}.
\]
Thus \(\mathcal B^-\) collects the aggregate price pairs compatible with the buyer-side components of the first-order support condition. The producer-side price set is
\[
\mathcal S_G(\bar{\bbx}^*,\bby^*)
:=
\partial\!\left(G+I_{\R_+^{M+K}}\right)(\bar{\bbx}^*,\bby^*).
\]
Thus \(((\bbx_i^*)_i,\bby^*)\) is a first-order support point exactly when
\begin{equation}
\label{eq:sl-negative-intersection}
\mathcal B^-\bigl((\bbx_i^*)_i,\bby^*\bigr)
\cap
\mathcal S_G(\bar{\bbx}^*,\bby^*)
\ne\emptyset,
\end{equation}
\emph{i.e.}, when the buyer- and producer-side price requirements are compatible.

Intuitively, buyer optimality imposes restrictions on the aggregate prices \((\bbp,\bar{\bbq})\) through the weighted utility supergradients \(w_i\bbg_i\), while producer optimality requires these prices to support profit maximization at the aggregate production plan.
These requirements can point to different production choices, so a feasible allocation with negative utility for every buyer need not admit compatible prices.
The following example shows that these price requirements can be incompatible even when a strictly negative feasible allocation exists and cannot be improved for all buyers without increasing production cost.

\begin{example}[Feasible allocation with strictly negative utilities but no equilibrium] \label{ex:sl-negative-nonexistence}
Let $B_1=B_2=1$. There is one private good and one public
coordinate, with $x_i\ge0$, $y\ge0$, and
$\bar x:=x_1+x_2$. Define
\[
G(\bar x,y):=
\begin{cases}
y+\frac14\bar x,
& 0\le\bar x\le3,\quad 1\le y\le2,\\
+\infty,&\text{otherwise}.
\end{cases}
\]
Consider utilities
\[
u_1(x_1,y)=-y,\qquad
u_2(x_2,y)=x_2-y,
\]
where the public coordinate represents a mandatory chore that burdens both buyers and the private goods provides mitigation that benefits only buyer 2.
The feasible allocation \((x_1,x_2,y)=(0,\frac12,1)\) gives strictly negative utilities \((-1,-\frac12)\), and no other feasible allocation can make both buyers weakly better off at no higher production cost. Indeed, any feasible allocation weakly improving both utilities must satisfy $y'=1$ and $x_2'\ge\frac12$, and weakly lower production cost then requires $x_1'+x_2'\le\frac12$.

Nevertheless, no signed equilibrium exists. Since
$u_1=-y<0$ at every feasible allocation, positive- and
zero-income equilibria are impossible. Suppose a negative-income
equilibrium exists, so $x_2<y\le2$.
Every bundle \((t,t)\), \(t>0\), gives buyer 2 zero utility and thus cannot be affordable when her equilibrium utility is strictly negative; this requires
$p+q_2\ge0$. Combining this with buyer 2's equilibrium affordability condition, we obtain
\(
-1\ge px_2+q_2y
\ge px_2-py
=-p(y-x_2),
\)
and hence
\(
p\ge\frac{1}{y-x_2}\ge\frac12.
\)
The producer's profit is
\(
\left(p-\frac14\right)\bar x
+(q_1+q_2-1)y.
\)
Thus producer optimality requires $\bar x=3$.
Since $p>0$ and buyer 1 is indifferent to $x_1$,
expenditure minimality gives $x_1=0$.
Consequently, $x_2=3>y$, contradicting the strictly negative
utility required for buyer 2. Hence no signed equilibrium exists.
\end{example}

\paragraph{Beyond positive and negative signed equilibria.}

The remaining cases include zero-income equilibria as well as instances for which no common income sign is compatible with equilibrium.
A zero-income signed equilibrium requires an all-zero-utility allocation together with personalized zero-income support prices whose aggregate supports producer optimality, reflecting a price-compatibility requirement analogous to \eqref{eq:sl-negative-intersection}; the detailed proof of its characterization is provided in Appendix~\ref{subsec:app-sl-nonexistence}.

\begin{theorem}[Zero-income equilibrium characterization]
\label{thm:sl-zero-income-characterization}
Let \(((\bbx_i^*)_{i\in[N]},\bby^*)\) be a feasible mixed allocation, and write \(\bar{\bbx}^*:=\sum_{i=1}^N\bbx_i^*\). The following are equivalent:
\begin{enumerate}
\item There exist signed prices \(\bbp\in\R^M\) and \(\bbq_i\in\R^K\), \(i\in[N]\), such that
\(
\bigl((\bbx_i^*)_{i\in[N]},\bby^*,\bbp,(\bbq_i)_{i\in[N]},0\bigr)
\)
is a signed mixed Fisher--Lindahl equilibrium.

\item There exist \(\bbp\in\R^M\) and \(\bbq_i\in\R^K\), \(i\in[N]\), such that, for every buyer \(i\),
\(
u_i(\bbx_i^*,\bby^*)=0,\) \(
\langle\bbp,\bbx_i^*\rangle+\langle\bbq_i,\bby^*\rangle=0,
\)
and, for every \((\bbx,\bby)\ge0\),
\[
\begin{aligned}
u_i(\bbx,\bby)>0
&\ \Longrightarrow
\langle\bbp,\bbx\rangle+\langle\bbq_i,\bby\rangle>0,\\
u_i(\bbx,\bby)=0
&\ \Longrightarrow
\langle\bbp,\bbx\rangle+\langle\bbq_i,\bby\rangle\ge0.
\end{aligned}
\]
Moreover, the aggregate prices satisfy
\begin{equation}
\label{eq:appendix-zero-income}
\left(\bbp,\sum_{i=1}^N\bbq_i\right)
\in
\partial\!\left(G+I_{\R_+^{M+K}}\right)
(\bar{\bbx}^*,\bby^*).
\end{equation}
\end{enumerate}
\end{theorem}

Further, general production together with signed utilities can make every feasible allocation inconsistent with the common utility-sign pattern required by signed equilibrium, so no \(\sigma\in\{+1,0,-1\}\) can support an equilibrium, even before price compatibility is considered.

\begin{example}[Utility-sign conflict under production]
\label{ex:sl-common-sign-conflict}
Let \(B_1=B_2=B_3=1\). There are no private goods and three public coordinates
\(\bby=(g_1,g_2,c)\). Define
\[
G(g_1,g_2,c):=
\begin{cases}
0, & \text{if } g_1+g_2=c,\ 1\le c\le6,\ \text{and }(g_1,g_2,c)\ge0,\\
+\infty, & \text{otherwise}.
\end{cases}
\]
Utilities are \(u_1(\bby)=\frac32g_1-c\), \(u_2(\bby)=\frac32g_2-c\), and
\(u_3(\bby)=c\).

Each buyer can attain positive utility individually, but no feasible production plan gives positive utility to all buyers simultaneously. Indeed, \(u_1(\bby)+u_2(\bby)=-c/2<0\), so these buyers cannot both have nonnegative utility. Hence no positive-income equilibrium exists. Moreover, \(u_3(\bby)=c\ge1\) at every feasible allocation, ruling out both zero- and negative-income equilibria. Therefore the instance admits no signed equilibrium.
\end{example}

Taken together, under the positive relative-interior qualification, the positive regime admits the convex characterization of Program~\eqref{eq:sl-pos-program}, while negative-income equilibria are characterized exactly by the first-order support condition of Program~\eqref{eq:sl-neg-program}. Equilibrium may fail when buyer- and producer-side price requirements are incompatible, or when no feasible allocation satisfies the utility-sign pattern required by any \(\sigma\in\{+1,0,-1\}\).

The nonexistence examples motivate relaxing the common-sign requirement in signed equilibrium. One direction is to allow agent-specific signs, though this requires an additional rule for assigning them and may introduce asymmetric treatment not implied by the economy. Another is to evaluate utility relative to buyer-specific reference levels \(r_i\) through the homogeneous augmentation
\(\widetilde u_i(\bbz,t):=u_i(\bbz)-r_it\), with \(t=1\) enforced by the production side.
If the augmented instance lies in the positive regime and satisfies the positive relative-interior qualification, Program~\eqref{eq:sl-pos-program} applies. Related work on harmful public decisions uses worst-case benchmarks~\cite{cookson2026proportional}. The key question is how such reference levels should be chosen while preserving the economic meaning of benefits and burdens.

\printbibliography

\appendix
\pagebreak

\section{Existence of Equilibrium with Convex Production}
\label{app:existence}

We give the existence proof only for Fisher markets with convex production. The corresponding pure Lindahl, mixed Fisher--Lindahl, and team-good existence statements are obtained by applying the privatization construction to reduce those models to the Fisher production case (for team goods, we first apply publicization and then privatization); hence we do not repeat the same argument in each formulation.

\begin{theorem}[Existence for Fisher markets with convex production]
\label{thm:fisher-production-existence}
Let \(\mathcal C_F:=\R^m_+\), and let \(B_i>0\) be the budget of buyer
\(i\in[N]\). Set \(B:=\sum_{i=1}^N B_i\). Buyer \(i\)'s utility is
\(u_i:\mathcal C_F\to\R\), and production is represented by a proper,
lower-semicontinuous, convex function \(G:\R^m\to \R\cup\{+\infty\}\).
Assume the following three conditions.
\begin{enumerate}
    \item For every buyer \(i\), \(u_i\) is continuous, concave,
    coordinatewise nondecreasing, and locally nonsatiated on \(\mathcal C_F\).
    \item There exists \(\boldsymbol{\zeta}\in
    \operatorname{ri}(\operatorname{dom}G)\cap\operatorname{ri}(\mathcal C_F)\).
    \item For this \(\boldsymbol{\zeta}\), the budget sublevel set
    \(\mathcal K_{\boldsymbol{\zeta}}:=
    \{\boldsymbol{z}\in\mathcal C_F:G(\boldsymbol{z})\le G(\boldsymbol{\zeta})+B\}\)
    is compact.
\end{enumerate}
Then there is a Fisher equilibrium with prices
\(\boldsymbol{p}^*\in\R^m_+\), bundles \(\boldsymbol{x}_i^*\in\mathcal C_F\),
and output \(\boldsymbol{z}^*=\sum_i\boldsymbol{x}_i^*\) satisfying
\[
\begin{aligned}
\boldsymbol{x}_i^*&\in
\argmax_{\boldsymbol{x}\in\mathcal C_F}
\{u_i(\boldsymbol{x}):\langle\boldsymbol{p}^*,\boldsymbol{x}\rangle\le B_i\}
&& (i\in[N]),\\
\boldsymbol{z}^*&\in
\argmax_{\boldsymbol{z}\in\mathcal C_F}
\{\langle\boldsymbol{p}^*,\boldsymbol{z}\rangle-G(\boldsymbol{z})\}.
\end{aligned}
\]
\end{theorem}

\begin{proof}
We first restrict consumption bundles, production plans,
and prices to compact sets so that we can apply Kakutani's
fixed-point theorem. We then show that the resulting fixed
point yields an equilibrium of the unrestricted economy.

\emph{Compact choice sets.}
Write \(K=\mathcal K_{\boldsymbol{\zeta}}\). The set \(K\) is compact and convex
and contains \(\boldsymbol{\zeta}\). By lower semicontinuity, \(G\)
attains a finite minimum \(g\) on \(K\). Choose
\[
R>\max_{\boldsymbol{z}\in K}\|\boldsymbol{z}\|_\infty,
\qquad L>B+G(\boldsymbol{\zeta})-g.
\]
Restrict each buyer to \(X=[0,R]^m\), production to \(K\), and prices to
\(P=\{\boldsymbol{p}\in\R^m_+:\langle\boldsymbol{p},\boldsymbol{\zeta}\rangle\le L\}\).
Since \(\boldsymbol{\zeta}\gg\boldsymbol{0}\), every price in \(P\)
satisfies \(0\le p_j\le L/\zeta_j\), so \(P\) is compact.

For \(\boldsymbol{x}=(\boldsymbol{x}_i)_{i=1}^N\), write
\(\bar{\boldsymbol{x}}=\sum_i\boldsymbol{x}_i\). We couple buyer demand \(D_i^R\) and
producer supply \(S\) with a correspondence \(Q\) that selects prices
maximizing the value of excess demand. Define
\[
\begin{aligned}
D_i^R(\boldsymbol{p})&=\argmax_{\boldsymbol{v}\in X}
 \{u_i(\boldsymbol{v}):\langle\boldsymbol{p},\boldsymbol{v}\rangle\le B_i\},\\
S(\boldsymbol{p})&=\argmax_{\boldsymbol{w}\in K}
 \{\langle\boldsymbol{p},\boldsymbol{w}\rangle-G(\boldsymbol{w})\},\\
Q(\boldsymbol{x},\boldsymbol{z})&=\argmax_{\boldsymbol{q}\in P}
 \langle\boldsymbol{q},\bar{\boldsymbol{x}}-\boldsymbol{z}\rangle.
\end{aligned}
\]

\emph{Existence of a fixed point.}
We verify the hypotheses of Kakutani's theorem.
Each of the optimization problems defining \(D_i^R\),
\(S\), and \(Q\) has a nonempty compact convex feasible set
and an upper semicontinuous concave objective in its choice
variable. Hence each correspondence has nonempty compact
convex values.

It remains to check that their graphs are closed. For \(Q\), the feasible set \(P\) is fixed and
the objective is jointly continuous in
\((\boldsymbol{x},\boldsymbol{z},\boldsymbol{q})\),
so the optimality inequalities pass to the limit.

For demand, let \((\boldsymbol{p}^n,\boldsymbol{x}_i^n)\to
(\boldsymbol{p},\boldsymbol{x}_i)\) with
\(\boldsymbol{x}_i^n\in D_i^R(\boldsymbol{p}^n)\).
Since \(X\) is closed and expenditure is continuous,
we have \(\boldsymbol{x}_i\in X\) and
\(\langle\boldsymbol{p},\boldsymbol{x}_i\rangle\le B_i\).
To establish optimality, fix any affordable
\(\boldsymbol{v}\in X\) at \(\boldsymbol{p}\) and
\(0<t<1\).
Then \(t\boldsymbol{v}\in X\) and
\(\langle\boldsymbol{p},t\boldsymbol{v}\rangle
\le tB_i<B_i\).
Thus \(t\boldsymbol{v}\) is eventually affordable at \(\boldsymbol{p}^n\).
Taking \(n\to\infty\) and then \(t\uparrow1\) in
\(u_i(\boldsymbol{x}_i^n)\ge u_i(t\boldsymbol{v})\) gives
\(u_i(\boldsymbol{x}_i)\ge u_i(\boldsymbol{v})\) by continuity.
Thus \(\boldsymbol{x}_i\in D_i^R(\boldsymbol{p})\).

For supply, let \((\boldsymbol{p}^n,\boldsymbol{z}^n)\to
(\boldsymbol{p},\boldsymbol{z})\) with
\(\boldsymbol{z}^n\in S(\boldsymbol{p}^n)\).
Then \(\boldsymbol{z}\in K\) since \(K\) is closed.
For every \(\boldsymbol{w}\in K\), lower semicontinuity of \(G\)
and optimality of \(\boldsymbol{z}^n\) give
\[
\langle\boldsymbol{p},\boldsymbol{z}\rangle-G(\boldsymbol{z})
\ge\limsup_{n\to\infty}
 \bigl(\langle\boldsymbol{p}^n,\boldsymbol{z}^n\rangle-G(\boldsymbol{z}^n)\bigr)
\ge\langle\boldsymbol{p},\boldsymbol{w}\rangle-G(\boldsymbol{w}).
\]
Thus \(\boldsymbol{z}\in S(\boldsymbol{p})\).

The product correspondence
\[
(\boldsymbol{x},\boldsymbol{z},\boldsymbol{p})\longmapsto
\Bigl(\prod_{i=1}^N D_i^R(\boldsymbol{p})\Bigr)\times
S(\boldsymbol{p})\times Q(\boldsymbol{x},\boldsymbol{z})
\]
therefore has closed graph and nonempty compact convex values on the
nonempty compact convex set \(X^N\times K\times P\).
Kakutani's theorem gives a fixed point
\((\boldsymbol{x},\boldsymbol{z},\boldsymbol{p})\).

To obtain a Fisher equilibrium from this fixed point,
we must still establish buyer and producer optimality in
their original optimization problems and ensure exact
market clearing. We first examine what the optimality
of the price vector in \(Q\) implies for market clearing.

\emph{Market clearing at positive prices.}
We show that aggregate demand does not exceed supply
for any good, with equality for every positively priced
good.
To rule out excess demand, we first show that the
constraint \(\langle\boldsymbol{p},\boldsymbol{\zeta}\rangle
\le L\) defining the price set \(P\) is slack.
Since \(\boldsymbol{0}\in P\), optimality
of \(\boldsymbol{p}\) in \(Q\) gives
\(\langle\boldsymbol{p},
\bar{\boldsymbol{x}}-\boldsymbol{z}\rangle\ge0\).
Together with the buyers' budget constraints, this yields
\(
\langle\boldsymbol{p},\boldsymbol{z}\rangle
\le \langle\boldsymbol{p},\bar{\boldsymbol{x}}\rangle
\le B.
\)
Since \(\boldsymbol{\zeta}\in K\), producer optimality
in \(S\) then gives
\[
\begin{aligned}
\langle\boldsymbol{p},\boldsymbol{\zeta}\rangle
&\le \langle\boldsymbol{p},\boldsymbol{z}\rangle
  +G(\boldsymbol{\zeta})-G(\boldsymbol{z})\\
&\le B+G(\boldsymbol{\zeta})-g<L.
\end{aligned}
\]
Thus, if \(\bar{x}_j>z_j\) for some good \(j\),
slightly increasing \(p_j\) would remain feasible
and strictly improve the objective in \(Q\),
contradicting optimality.
Hence \(\bar{\boldsymbol{x}}\le\boldsymbol{z}\).
Together with nonnegativity of prices and the expenditure
inequality above, this implies
\[
\bar{\boldsymbol{x}}\le\boldsymbol{z},
\qquad
\langle\boldsymbol{p},
\boldsymbol{z}-\bar{\boldsymbol{x}}\rangle=0.
\]
In particular, every good with a strictly positive price
clears exactly.

\emph{Unrestricted optimality.}
We next show that buyers and the producer remain optimal
without the restrictions \(\boldsymbol{x}_i\in X\)
and \(\boldsymbol{z}\in K\), respectively.
For restrictions on buyers, since \(\boldsymbol{x}_i\le\bar{\boldsymbol{x}}
\le\boldsymbol{z}\) and
\(\|\boldsymbol{z}\|_\infty<R\), we have
\(x_{ij}<R\) for every buyer \(i\) and good \(j\).
If a strictly preferred affordable bundle existed, a short step toward
it would stay in \(X\), preserve affordability, and strictly increase
utility by concavity. Thus each buyer is optimal on her full budget set.
Local nonsatiation rules out \(\boldsymbol{p}=\boldsymbol{0}\), since
all bundles would then be free.

To remove the production restriction, return to the profit comparison.
Since \(\boldsymbol{p}\ge\boldsymbol{0}\) is nonzero and
\(\boldsymbol{\zeta}\gg\boldsymbol{0}\), we have
\[
G(\boldsymbol{z})\le B+G(\boldsymbol{\zeta})-
\langle\boldsymbol{p},\boldsymbol{\zeta}\rangle<B+G(\boldsymbol{\zeta}).
\]
Suppose a finite-cost plan \(\boldsymbol{w}\in\mathcal C_F\) yielded
strictly greater profit. For sufficiently small \(t>0\), convexity gives
\[
G((1-t)\boldsymbol{z}+t\boldsymbol{w})
\le(1-t)G(\boldsymbol{z})+tG(\boldsymbol{w})<B+G(\boldsymbol{\zeta}).
\]
This plan belongs to \(K\) and, by concavity of profit, strictly improves
on \(\boldsymbol{z}\), contradicting optimality in \(S\).
Thus the producer is optimal on \(\mathcal C_F\).

\emph{Exact market clearing.}
The preceding arguments ensure market clearing for all
positive-price goods, but zero-price goods may still be
in excess supply.
To resolve this, we assign the remaining surplus
\(\boldsymbol{z}-\bar{\boldsymbol{x}}\) to buyer~1,
leaving all other bundles unchanged.
Her expenditure remains unchanged and, by monotonicity,
her utility cannot decrease, so her new bundle is also
optimal.
The resulting bundles sum to \(\boldsymbol{z}\),
yielding a Fisher equilibrium at prices \(\boldsymbol{p}\).
\end{proof}

\section{Proof of Team-Good Publicization Equivalence}
\label{app:team-publicization}

\begin{proof}[Proof of \cref{lem:team-publicization-equivalence}]
Fix the partition \(\mathcal A=\{A_1,\ldots,A_L\}\), and write \(g(i)\) for buyer \(i\)'s team.

We first prove the direction induced by the direct publicized price transformation.
Suppose
\[
\mathcal E_{\mathcal A}^*
=
\bigl((\mZ^{\tau,*})_{\tau=1}^L,\bby^*,\bbp^*,(\boldsymbol{\theta}_i^*,\bbq_i^*)_{i=1}^N\bigr)
\]
is a team-good equilibrium.  Define the publicized prices by the transformation \eqref{eq:team-direct-publicization-lift}: buyer \(i\)'s price on block \(\tau\) is \(\boldsymbol{\theta}_i^*\) if \(\tau=g(i)\) and \(\boldzero\) otherwise, while buyer \(i\)'s price on the common public-good block is \(\bbq_i^*\).

For any publicized good vector \((\mZ,\bby)\), buyer \(i\)'s publicized expenditure is
\[
\sum_{\tau=1}^L\langle\boldsymbol{\lambda}_i^{\tau,*},\mZ^\tau\rangle
+\langle\bbq_i^*,\bby\rangle
=
\langle\boldsymbol{\theta}_i^*,\mZ^{g(i)}\rangle
+\langle\bbq_i^*,\bby\rangle .
\]
Since \(\widehat u_i^{\mathcal A}(\mZ,\bby)=u_i(\mZ^{g(i)},\bby)\), the publicized buyer problem is exactly the team-good buyer problem in \eqref{eq:team-good-buyer}, with the irrelevant team blocks omitted.  Thus team-good buyer optimality implies publicized buyer optimality.

The aggregate publicized price on team block \(\tau\) is
\[
\sum_{i=1}^N\boldsymbol{\lambda}_i^{\tau,*}
=
\sum_{i:g(i)=\tau}\boldsymbol{\theta}_i^*
=
\bbp^*,
\]
where the last equality is \eqref{eq:team-good-price-aggregation}.  The aggregate publicized price on the common public-good block is \(\bar{\bbq}^*:=\sum_i\bbq_i^*\).  Therefore the publicized producer objective is
\[
\sum_{\tau=1}^L\langle\bbp^*,\mZ^\tau\rangle
+\langle\bar{\bbq}^*,\bby\rangle
-G\left(\sum_{\tau=1}^L\mZ^\tau,\bby\right),
\]
which is exactly the team-good producer objective in \eqref{eq:team-good-producer}.  Team-good producer optimality therefore implies publicized producer optimality.  This proves the forward direction.

We now prove the projection direction.
Let
\[
\bigl((\mZ^*,\bby^*),(\widehat{\bbq}_i^{\mathcal A,*})_{i=1}^N\bigr),
\qquad
\widehat{\bbq}_i^{\mathcal A,*}
=
((\boldsymbol{\lambda}_i^{\tau,*})_{\tau=1}^L,\bbr_i^*),
\]
be a pure Lindahl equilibrium for the publicized economy \eqref{eq:team-publicization-map}.  Set
\[
\boldsymbol{\Lambda}^{\tau,*}:=\sum_i\boldsymbol{\lambda}_i^{\tau,*},
\qquad
p_j^*:=\max_{\tau\in[L]}[\boldsymbol{\Lambda}^{\tau,*}]_j,
\qquad
\bbq_i^*:=\bbr_i^* .
\]

We first record the reduced buyer problem.  Fix buyer \(i\), and let \(\tau_i:=g(i)\).    Publicized buyer optimality implies
\[
(\mZ^{\tau_i,*},\bby^*)
\in
\argmax_{\bbz\ge0,\;\bby\ge0}
\left\{
u_i(\bbz,\bby):
\langle\boldsymbol{\lambda}_i^{\tau_i,*},\bbz\rangle
+\langle\bbr_i^*,\bby\rangle
\le B_i
\right\}.
\]
By local nonsatiation, this reduced budget binds at \((\mZ^{\tau_i,*},\bby^*)\).  The full publicized budget also binds, because \(\widehat u_i^{\mathcal A}\) is locally nonsatiated in buyer \(i\)'s own team block and in the common public-good block.  Hence
\begin{equation}
\label{eq:team-publicization-cross-charge-zero}
\sum_{\tau\ne g(i)}
\langle\boldsymbol{\lambda}_i^{\tau,*},\mZ^{\tau,*}\rangle
=0
\qquad\text{for every }i\in[N].
\end{equation}
Since prices and quantities are nonnegative, \eqref{eq:team-publicization-cross-charge-zero} implies that, whenever \(g(i)\ne\tau\) and \(Z_j^{\tau,*}>0\), one has \([\boldsymbol{\lambda}_i^{\tau,*}]_j=0\).

Next, consider the producer.  Let \(\mR^*:=\sum_i\bbr_i^*\).  For any aggregate team-good output \(\boldsymbol{\xi}\in\R_+^M\),
\begin{equation}
\label{eq:team-publicization-max-revenue}
\max_{\substack{\mZ^\tau\ge0,\;\tau\in[L]\\ \sum_{\tau=1}^L\mZ^\tau=\boldsymbol{\xi}}}
\sum_{\tau=1}^L\langle\boldsymbol{\Lambda}^{\tau,*},\mZ^\tau\rangle
=
\langle\bbp^*,\boldsymbol{\xi}\rangle .
\end{equation}
Indeed, the maximization separates by coordinate: each unit of coordinate \(j\) can be assigned to a team block attaining \(\max_\tau[\boldsymbol{\Lambda}^{\tau,*}]_j=p_j^*\).

At the equilibrium aggregate output \(\boldsymbol{\xi}^*:=\sum_{\tau=1}^L\mZ^{\tau,*}\), the decomposition \((\mZ^{\tau,*})_\tau\) attains the maximum in \eqref{eq:team-publicization-max-revenue}.  Otherwise, replacing only the decomposition of the same aggregate \(\boldsymbol{\xi}^*\) would strictly increase producer revenue while leaving the cost unchanged, contradicting publicized producer optimality.  Therefore
\begin{equation}
\label{eq:team-publicization-equilibrium-max-revenue}
\sum_{\tau=1}^L\langle\boldsymbol{\Lambda}^{\tau,*},\mZ^{\tau,*}\rangle
=
\left\langle\bbp^*,\sum_{\tau=1}^L\mZ^{\tau,*}\right\rangle .
\end{equation}
Combining publicized producer optimality with \eqref{eq:team-publicization-max-revenue} and \eqref{eq:team-publicization-equilibrium-max-revenue} gives, for every \((\mZ^\tau)_\tau\) and \(\bby\),
\[
\sum_{\tau=1}^L\langle\bbp^*,\mZ^{\tau,*}\rangle
+\langle\mR^*,\bby^*\rangle
-G\left(\sum_{\tau=1}^L\mZ^{\tau,*},\bby^*\right)
\ge
\sum_{\tau=1}^L\langle\bbp^*,\mZ^\tau\rangle
+\langle\mR^*,\bby\rangle
-G\left(\sum_{\tau=1}^L\mZ^\tau,\bby\right).
\]
Since \(\mR^*=\sum_i\bbq_i^*\), this is exactly the team-good producer condition \eqref{eq:team-good-producer}.

It remains to construct within-team personalized shares.  For each team \(\tau\), choose one buyer \(i_\tau\in A_\tau\).  Define \(\boldsymbol{\theta}_i^*\in\R_+^M\) for \(i\in A_\tau\) coordinatewise by
\begin{equation}
\label{eq:team-publicization-projected-shares}
[\boldsymbol{\theta}_i^*]_j
:=
[\boldsymbol{\lambda}_i^{\tau,*}]_j
+
\ind\{i=i_\tau\}
\left(
p_j^*
-
\sum_{h:g(h)=\tau}[\boldsymbol{\lambda}_h^{\tau,*}]_j
\right).
\end{equation}
The term in parentheses is nonnegative because
\[
\sum_{h:g(h)=\tau}[\boldsymbol{\lambda}_h^{\tau,*}]_j
\le
[\boldsymbol{\Lambda}^{\tau,*}]_j
\le
p_j^* .
\]
Thus \(\boldsymbol{\theta}_i^*\ge0\), and summing \eqref{eq:team-publicization-projected-shares} over buyers in team \(\tau\) gives
\[
\sum_{i:g(i)=\tau}\boldsymbol{\theta}_i^*=\bbp^* .
\]

We now verify buyer optimality at these projected shares.  If \(Z_j^{\tau,*}>0\), then \eqref{eq:team-publicization-equilibrium-max-revenue} implies \([\boldsymbol{\Lambda}^{\tau,*}]_j=p_j^*\).  By \eqref{eq:team-publicization-cross-charge-zero}, all buyers outside team \(\tau\) have zero price on this positive coordinate.  Hence
\[
\sum_{h:g(h)=\tau}[\boldsymbol{\lambda}_h^{\tau,*}]_j=p_j^*,
\]
so the slack term in \eqref{eq:team-publicization-projected-shares} is zero on the support of \(\mZ^{\tau,*}\).  Consequently, for buyer \(i\in A_\tau\),
\[
\langle\boldsymbol{\theta}_i^*,\mZ^{\tau,*}\rangle
=
\langle\boldsymbol{\lambda}_i^{\tau,*},\mZ^{\tau,*}\rangle .
\]
The equilibrium bundle \((\mZ^{\tau,*},\bby^*)\) is therefore affordable at \((\boldsymbol{\theta}_i^*,\bbq_i^*)\).  Conversely, \(\boldsymbol{\theta}_i^*\ge\boldsymbol{\lambda}_i^{\tau,*}\) and \(\bbq_i^*=\bbr_i^*\), so every bundle affordable at \((\boldsymbol{\theta}_i^*,\bbq_i^*)\) is affordable in the reduced publicized buyer problem.  Reduced buyer optimality then gives \eqref{eq:team-good-buyer}.

We have proved the price aggregation condition, buyer optimality, and producer optimality in \cref{def:team-good-equilibrium}.  Hence the projected prices support the same allocation as a team-good Lindahl equilibrium.  Applying the direct publicized price transformation from the forward direction to this projected team-good equilibrium shows that the same publicized allocation is also supported by the direct transformation of the projected prices.
\end{proof}

\section{KKT Proofs for the Planner Characterization}
\label{app:planner-kkt}

This appendix proves \cref{thm:pure-lindahl-planner}.  The proof is written for the pure Lindahl production economy in which each buyer consumes the same public-good vector \(\bby\).

\subsection{Technical lemmas}
\label{subsec:planner-lemmas}

For a closed convex set \(D\), write
\[
N_D(\bbz):=\{\boldsymbol{\zeta}:\langle \boldsymbol{\zeta},\bbz'-\bbz\rangle\le 0\text{ for every }\bbz'\in D\}
\]
for the normal cone of \(D\) at \(\bbz\).  Because \(G\) is an ambient convex function, \(\partial G(\bby)\) has its standard ambient-space meaning.  The nonnegative producer domain contributes the boundary normal cone: under the relative-interior qualification used below, \(\partial(G+I_{\mathcal C_L})=\partial G+N_{\mathcal C_L}\).

\begin{lemma}[A subgradient criterion for producer optimality]
\label{lem:subgradient-profit}
Let \(h:\R^d\to\R\cup\{+\infty\}\) be proper, closed, and convex, and let \(D\subseteq\R^d\) be a nonempty closed convex set.  If \(\bbz\in D\) and \(\boldsymbol{s}\in\partial h(\bbz)+N_D(\bbz)\), then \(\bbz\in\argmax_{\bbz'\in D}\{\langle \boldsymbol{s},\bbz'\rangle-h(\bbz')\}\).
\end{lemma}

For a concave utility \(u\), a vector \(\boldsymbol{\gamma}\) is a supergradient of \(u\) at \(\bby\) if \(u(\bby')\le u(\bby)+\langle\boldsymbol{\gamma},\bby'-\bby\rangle\) for every \(\bby'\in\R_+^K\).  Write \(\partial^+u(\bby)\) for the set of such supergradients.  For a coordinatewise nondecreasing utility on the nonnegative orthant, every supporting supergradient is coordinatewise nonnegative.

\begin{lemma}[Euler identity for homogeneous supergradients]
\label{lem:euler-supergradient}
Let \(u:\R_+^K\to\R_+\) be concave and homogeneous of degree one.  If \(\boldsymbol{\gamma}\in\partial^+u(\bby)\), then \(u(\bby)=\langle\boldsymbol{\gamma},\bby\rangle\).
\end{lemma}

\begin{lemma}[Buyer optimality conditions for homogeneous utilities]
\label{lem:buyer-kkt}
Let \(u:\R_+^K\to\R_+\) be homogeneous of degree one.  Given prices \(\bbq\in\R_+^K\) and budget \(B>0\), let \(\bby\) be feasible for \(\max_{\bbz\ge0}\{u(\bbz):\langle \bbq,\bbz\rangle\le B\}\), and assume \(u(\bby)>0\).  Then \(\bby\) solves the buyer problem if and only if there exist \(\tau>0\) and \(\boldsymbol{\gamma}\in\partial^+u(\bby)\) such that
\begin{equation}
\label{eq:buyer-kkt-public}
\gamma_k\le\tau q_k,
\qquad
y_k>0\implies\gamma_k=\tau q_k,
\end{equation}
and
\begin{equation}
\label{eq:buyer-kkt-budget}
\tau=\frac{u(\bby)}{B}.
\end{equation}
In particular, every optimal bundle with strictly positive utility exhausts the budget.
\end{lemma}

For any feasible \(\bby\) with strictly positive utilities, define the inverse-utility weights \(w_i:=B_i/u_i(\bby)\).

\begin{lemma}[Planner KKT conditions]
\label{lem:planner-kkt}
Under the pure planner Slater condition in \cref{thm:pure-lindahl-planner}, let \(\bby^*\) be feasible, let \(w_i^*:=B_i/u_i(\bby^*)\), and assume \(u_i(\bby^*)>0\) for every buyer.  Then \(\bby^*\) solves \eqref{eq:pure-planner} if and only if there exist
\begin{itemize}
\item a producer subgradient \(\widehat{\boldsymbol{\pi}}^*\in\partial G(\bby^*)\);
\item a nonnegative producer support-price vector \(\boldsymbol{\pi}^*\in\R_+^K\) satisfying \(\boldsymbol{\pi}^*\in\widehat{\boldsymbol{\pi}}^*+N_{\mathcal C_L}(\bby^*)\);
\item for every buyer \(i\), a supergradient \(\boldsymbol{\gamma}_i^*\in\partial^+u_i(\bby^*)\);
\end{itemize}
such that, for every public good \(k\),
\begin{equation}
\label{eq:planner-kkt-public}
\sum_{i=1}^N w_i^*\gamma_{ik}^*\le\pi_k^*,
\qquad
y_k^*>0\implies
\sum_{i=1}^N w_i^*\gamma_{ik}^*=\pi_k^*.
\end{equation}
\end{lemma}

\subsection{Proof of the main theorem}
\label{subsec:planner-main-proof}

\begin{proof}[Proof of \cref{thm:pure-lindahl-planner}]
We show that the pure planner KKT system and the pure Lindahl equilibrium conditions are equivalent.

\medskip
\noindent
\textit{From planner optimum to equilibrium.}
Assume that \(\bby^*\) solves \eqref{eq:pure-planner}.  The Slater condition gives a feasible point with finite objective value, so optimality implies \(u_i(\bby^*)>0\) for every buyer.  By \cref{lem:planner-kkt}, there exist \(\widehat{\boldsymbol{\pi}}^*\), \(\boldsymbol{\pi}^*\), and supergradients \(\boldsymbol{\gamma}_i^*\) satisfying \eqref{eq:planner-kkt-public}.  Define personalized Lindahl prices by \(\bbq_i^*:=w_i^*\boldsymbol{\gamma}_i^*\) and write \(\bar{\bbq}^*:=\sum_i\bbq_i^*\).  Since utility supergradients are nonnegative, \(\bbq_i^*\ge0\).  Moreover, \(\bar q_k^*\le\pi_k^*\), with equality whenever \(y_k^*>0\).

Buyer optimality follows buyer by buyer.  Fix \(i\) and set \(\tau_i^*:=1/w_i^*=u_i(\bby^*)/B_i\).  The definition \(\bbq_i^*=w_i^*\boldsymbol{\gamma}_i^*\) gives \(\boldsymbol{\gamma}_i^*=\tau_i^* \bbq_i^*\), so \cref{lem:buyer-kkt} implies that \(\bby^*\) solves buyer \(i\)'s problem at price \(\bbq_i^*\).

Producer optimality follows from the support-price condition.  Since \(\boldsymbol{\pi}^*-\widehat{\boldsymbol{\pi}}^*\in N_{\mathcal C_L}(\bby^*)\) and \(\bar{\bbq}^*-\boldsymbol{\pi}^*\in N_{\mathcal C_L}(\bby^*)\), the normal cone's closure under addition gives \(\bar{\bbq}^*\in\partial G(\bby^*)+N_{\mathcal C_L}(\bby^*)\).  Applying \cref{lem:subgradient-profit} with \(h=G\) and \(D=\mathcal C_L\) yields
\[
\bby^*\in
\argmax_{\boldsymbol{\eta}\ge0}
\left\{
\langle\bar{\bbq}^*,\boldsymbol{\eta}\rangle-G(\boldsymbol{\eta})
\right\}.
\]
Thus \(\bigl(\bby^*,(\bbq_i^*)_i\bigr)\) is a pure Lindahl equilibrium with production.

\medskip
\noindent
\textit{From equilibrium to planner optimum.}
Assume that \(\bigl(\bby^*,(\bbq_i^*)_{i=1}^N\bigr)\) is a pure Lindahl equilibrium and write \(\bar{\bbq}^*:=\sum_i\bbq_i^*\).
We first observe that $u_i(y^*)>0$ for every buyer $i$.
By the pure planner Slater condition, there exists $y^0$ with
$u_i(y^0)>0$. For each $i$, choose $\lambda_i>0$ sufficiently
small so that
\(
    \langle q_i^*, \lambda_i y^0\rangle \le B_i .
\)
Then $\lambda_i y^0$ is affordable for buyer $i$, and homogeneity gives
\(
    u_i(\lambda_i y^0)
    = \lambda_i u_i(y^0) > 0.
\)
Buyer optimality of $y^*$ therefore implies
\(
    u_i(y^*) \ge u_i(\lambda_i y^0) > 0.
\)
For each buyer \(i\), \cref{lem:buyer-kkt} gives \(\boldsymbol{\gamma}_i^*\in\partial^+u_i(\bby^*)\) and \(\tau_i^*=u_i(\bby^*)/B_i\) such that \(\gamma_{ik}^*\le\tau_i^*q_{ik}^*\), with equality when \(y_k^*>0\).  With \(w_i^*:=1/\tau_i^*\), summing across buyers gives
\[
\sum_{i=1}^N w_i^*\gamma_{ik}^*\le\bar q_k^*,
\qquad
y_k^*>0\implies
\sum_{i=1}^N w_i^*\gamma_{ik}^*=\bar q_k^*.
\]

Producer optimality gives the remaining KKT condition.  Convex first-order optimality for the producer problem implies \(\bar{\bbq}^*\in\partial G(\bby^*)+N_{\mathcal C_L}(\bby^*)\).  Hence there exists \(\widehat{\boldsymbol{\pi}}^*\in\partial G(\bby^*)\) such that \(\bar{\bbq}^*\in\widehat{\boldsymbol{\pi}}^*+N_{\mathcal C_L}(\bby^*)\).  Taking \(\boldsymbol{\pi}^*:=\bar{\bbq}^*\), the conditions of \cref{lem:planner-kkt} hold, so \(\bby^*\) solves \eqref{eq:pure-planner}.
\end{proof}

\subsection{Proofs of the technical lemmas}
\label{subsec:planner-lemma-proofs}

\begin{proof}[Proof of \cref{lem:subgradient-profit}]
Because \(\boldsymbol{s}\in\partial h(\bbz)+N_D(\bbz)\), there exist \(\boldsymbol{r}\in\partial h(\bbz)\) and \(\boldsymbol{\zeta}\in N_D(\bbz)\) such that \(\boldsymbol{s}=\boldsymbol{r}+\boldsymbol{\zeta}\).  For any \(\bbz'\in D\), the subgradient inequality and the definition of the normal cone give \(h(\bbz')\ge h(\bbz)+\langle \boldsymbol{r},\bbz'-\bbz\rangle\) and \(\langle \boldsymbol{\zeta},\bbz'-\bbz\rangle\le0\).  Since \(\boldsymbol{r}=\boldsymbol{s}-\boldsymbol{\zeta}\), it follows that \(h(\bbz')\ge h(\bbz)+\langle \boldsymbol{s},\bbz'-\bbz\rangle-\langle \boldsymbol{\zeta},\bbz'-\bbz\rangle\ge h(\bbz)+\langle \boldsymbol{s},\bbz'-\bbz\rangle\).  Rearranging proves \(\langle \boldsymbol{s},\bbz'\rangle-h(\bbz')\le\langle \boldsymbol{s},\bbz\rangle-h(\bbz)\).
\end{proof}

\begin{proof}[Proof of \cref{lem:euler-supergradient}]
Homogeneity gives \(u(\boldzero)=0\).  Applying the supergradient inequality at \(\boldzero\) yields \(0\le u(\bby)-\langle\boldsymbol{\gamma},\bby\rangle\).  Applying it at \(2\bby\) yields \(2u(\bby)=u(2\bby)\le u(\bby)+\langle\boldsymbol{\gamma},\bby\rangle\).  The two inequalities imply \(u(\bby)=\langle\boldsymbol{\gamma},\bby\rangle\).
\end{proof}

\begin{proof}[Proof of \cref{lem:buyer-kkt}]
We prove necessity and sufficiency separately.

\medskip
\noindent
\textit{Necessity.}
A sufficiently small strictly positive bundle satisfies the sign restrictions and the budget inequality strictly, so the KKT conditions are necessary.  Let \(\tau\ge0\) be the multiplier on the budget constraint and let \(\nu_k\ge0\) be the multiplier on the sign constraint \(y_k\ge0\).  Stationarity gives a supergradient \(\boldsymbol{\gamma}\in\partial^+u(\bby)\) such that \(\gamma_k-\tau q_k+\nu_k=0\).  Thus \(\gamma_k\le\tau q_k\), with equality when \(y_k>0\).

The budget binds.  If it were slack, then \(\lambda\bby\) would remain feasible for some \(\lambda>1\) close to one, and homogeneity would give \(u(\lambda\bby)=\lambda u(\bby)>u(\bby)\), contradicting optimality.  By \cref{lem:euler-supergradient} and complementary slackness, \(u(\bby)=\langle\boldsymbol{\gamma},\bby\rangle=\tau\langle \bbq,\bby\rangle=\tau B\).  Hence \(\tau=u(\bby)/B>0\).

\medskip
\noindent
\textit{Sufficiency.}
Let \(\bby'\) be any feasible bundle.  The supergradient inequality and \cref{lem:euler-supergradient} give \(u(\bby')\le u(\bby)+\langle\boldsymbol{\gamma},\bby'-\bby\rangle=\langle\boldsymbol{\gamma},\bby'\rangle\).  Using \eqref{eq:buyer-kkt-public} and feasibility, \(u(\bby')\le\tau\langle \bbq,\bby'\rangle\le\tau B=u(\bby)\).  Thus \(\bby\) is optimal.
\end{proof}

\begin{proof}[Proof of \cref{lem:planner-kkt}]
Rewrite the pure planner problem as the convex minimization problem
\[
\min_{\bby\in\mathcal C_L}
\left\{
G(\bby)-\sum_{i=1}^N B_i\log u_i(\bby)
\right\}.
\]

\medskip
\noindent
\textit{Necessity.}
The pure Slater condition gives the relative-interior qualification for this convex problem, so the subdifferential sum rule applies.  At positive utility, the exact composition rule gives \(\partial[-B_i\log u_i](\bby^*)=-w_i^*\partial^+u_i(\bby^*)\).  Planner optimality therefore yields a producer subgradient \(\widehat{\boldsymbol{\pi}}^*\in\partial G(\bby^*)\) and utility supergradients \(\boldsymbol{\gamma}_i^*\in\partial^+u_i(\bby^*)\) such that stationarity in coordinate \(k\) is
\[
0\in\widehat\pi_k^*-\sum_{i=1}^N w_i^*\gamma_{ik}^*+N_{\R_+}(y_k^*).
\]
Equivalently, \(\sum_i w_i^*\gamma_{ik}^*\le\widehat\pi_k^*\), with equality when \(y_k^*>0\).

Define \(\pi_k^*:=\widehat\pi_k^*\) if \(y_k^*>0\), and \(\pi_k^*:=\sum_iw_i^*\gamma_{ik}^*\) if \(y_k^*=0\).  Then \(\boldsymbol{\pi}^*\ge0\), \eqref{eq:planner-kkt-public} holds, and \(\boldsymbol{\pi}^*-\widehat{\boldsymbol{\pi}}^*\in N_{\mathcal C_L}(\bby^*)\).

\medskip
\noindent
\textit{Sufficiency.}
Suppose the objects in the statement of the lemma exist.  The normal-cone relation implies \(\pi_k^*=\widehat\pi_k^*\) if \(y_k^*>0\) and \(\pi_k^*\le\widehat\pi_k^*\) if \(y_k^*=0\).  Together with \eqref{eq:planner-kkt-public}, this gives the stationarity and complementary-slackness conditions for the convex minimization problem above.  By convexity, these conditions are sufficient for planner optimality.
\end{proof}

\section{Proofs for Core Stability}
\label{app:core-proofs}

This appendix provides detailed proofs to the core-stability results in \cref{sec:core}.
We keep the notation
\(
B(S):=\sum_{i\in S}B_i
\)
and
\(
B:=\sum_i B_i.
\)

\begin{proof}[Verification of \cref{ex:cost-feasible-blocking-failure}]

The publicization interpretation follows by considering a single-private-good economy with utilities \(u_i(x_i)=x_i\) for \(i\in\{1,2\}\) and production cost
\[
G_F(\bar x):=
\begin{cases}
\bar x, & 0\le \bar x\le 1,\\
+\infty, & \text{otherwise}.
\end{cases}
\]

To verify the claimed Lindahl equilibrium, consider \(\bby^*=(1/2,1/2)\) with personalized prices \(\bbq_1^*=(2,0)\) and \(\bbq_2^*=(0,2)\).
At \(\bby^*=(1/2,1/2)\), buyer \(1\)'s budget constraint under \(\bbq_1^*=(2,0)\) is \(2y_1\le1\), so \(\bby^*\) maximizes \(u_1(\bby)=y_1\); buyer \(2\) is symmetric. Moreover, \(\bar{\bbq}^{\,*}=(2,2)\), and for \(\bby\in C\),
\(
\langle\bar{\bbq}^{\,*},\bby\rangle-G(\bby)=y_1+y_2,
\)
which is maximized on \(y_1+y_2=1\). Hence \(\bby^*\) with the displayed prices is a Lindahl equilibrium.
\end{proof}

Fix a mixed Fisher--Lindahl equilibrium
\(
\mathcal E^*:=((\bbx_i^*)_{i=1}^N,\bby^*,\bbp^*,(\bbq_i^*)_{i=1}^N),
\)
and write
\(
\bar{\bbx}^*:=\sum_i\bbx_i^*,
\
\bar{\bbq}^{\,*}:=\sum_i\bbq_i^*.
\)
For the proofs, denote the equilibrium producer profit by
\begin{equation}
\label{eq:core-equilibrium-profit}
\Pi^*
:=
\langle\bbp^*,\bar{\bbx}^*\rangle
+\langle\bar{\bbq}^{\,*},\bby^*\rangle
-G(\bar{\bbx}^*,\bby^*).
\end{equation}
Equilibrium affordability gives
\[
\langle\bbp^*,\bar{\bbx}^*\rangle
+\langle\bar{\bbq}^{\,*},\bby^*\rangle
=
\sum_i\bigl(\langle\bbp^*,\bbx_i^*\rangle+\langle\bbq_i^*,\bby^*\rangle\bigr)
\le B,
\]
and hence
\begin{equation}
\label{eq:core-equilibrium-profit-bound}
\Pi^*
\le
B-G(\bar{\bbx}^*,\bby^*).
\end{equation}
This inequality holds without any homogeneity assumption on utilities.
When local non-satiation holds, each buyer’s equilibrium budget is exhausted and equality holds in~\eqref{eq:core-equilibrium-profit-bound}. The proof of Theorem 4 uses only the inequality.

\begin{proof}[Proof of \cref{thm:proportional-core}]
Suppose, toward a contradiction, that a nonempty coalition \(S\subseteq[N]\) surplus-inclusively proportionally blocks the equilibrium allocation. Then there exist private bundles \((\bbx_i')_{i\in S}\), a public bundle \(\bby'\), and a scale \(\beta\in(0,1]\) such that, writing
\(
\bar{\bbx}_S':=\sum_{i\in S}\bbx_i',
\)
\begin{equation}
\label{eq:core-app-block}
\beta G\!\left(\frac{\bar{\bbx}_S'}{\beta},\frac{\bby'}{\beta}\right)
+\beta\bigl(B-G(\bar{\bbx}^*,\bby^*)\bigr)
\le B(S),
\end{equation}
and
\[
u_i(\bbx_i',\bby')>u_i(\bbx_i^*,\bby^*)
\qquad\text{for every }i\in S.
\]
For each \(i\in S\), buyer optimality implies
\(
\langle\bbp^*,\bbx_i'\rangle+\langle\bbq_i^*,\bby'\rangle>B_i;
\)
otherwise the deviation would be affordable and strictly preferred. Summing over \(S\) and using \(\bbq_i^*\ge0\) gives
\begin{equation}
\label{eq:core-app-buyer-lower}
B(S)
<
\langle\bbp^*,\bar{\bbx}_S'\rangle
+\left\langle\sum_{i\in S}\bbq_i^*,\bby'\right\rangle
\le
\langle\bbp^*,\bar{\bbx}_S'\rangle
+\langle\bar{\bbq}^{\,*},\bby'\rangle.
\end{equation}

Producer optimality at \((\bar{\bbx}^*,\bby^*)\), applied to the scaled plan
\(
(\bar{\bbx}_S'/\beta,\bby'/\beta),
\)
yields
\[
\left\langle\bbp^*,\frac{\bar{\bbx}_S'}{\beta}\right\rangle
+\left\langle\bar{\bbq}^{\,*},\frac{\bby'}{\beta}\right\rangle
-G\!\left(\frac{\bar{\bbx}_S'}{\beta},\frac{\bby'}{\beta}\right)
\le \Pi^*.
\]
Multiplying by \(\beta\), using \eqref{eq:core-equilibrium-profit-bound}, and then applying \eqref{eq:core-app-block}, we obtain
\[
\begin{aligned}
\langle\bbp^*,\bar{\bbx}_S'\rangle
+\langle\bar{\bbq}^{\,*},\bby'\rangle
&\le
\beta G\!\left(\frac{\bar{\bbx}_S'}{\beta},\frac{\bby'}{\beta}\right)
+\beta\Pi^*\\
&\le
\beta G\!\left(\frac{\bar{\bbx}_S'}{\beta},\frac{\bby'}{\beta}\right)
+\beta\bigl(B-G(\bar{\bbx}^*,\bby^*)\bigr)\\
&\le B(S),
\end{aligned}
\]
contradicting \eqref{eq:core-app-buyer-lower}. Hence the equilibrium allocation lies in the surplus-inclusive proportional weak core.
\end{proof}

\begin{proof}[Proof of \cref{cor:zero-profit-cost-feasible}]
Assume first that \(\Pi^*\le0\). If a nonempty coalition \(S\) had a strictly improving deviation with \(G(\bar{\bbx}_S',\bby')\le B(S)\), then~\eqref{eq:core-app-buyer-lower} and producer optimality would imply
\[
\begin{aligned}
B(S)
&<
\langle\bbp^*,\bar{\bbx}_S'\rangle
+\langle\bar{\bbq}^{\,*},\bby'\rangle\\
&\le G(\bar{\bbx}_S',\bby')+\Pi^*
\le B(S),
\end{aligned}
\]
a contradiction.

Now assume that \(\operatorname{dom}(G+I_{\mathcal C})\) is a cone and that \(G\) is homogeneous of degree one on this domain. Since \((\bar{\bbx}^*,\bby^*)\) belongs to the effective domain, \((t\bar{\bbx}^*,t\bby^*)\) is feasible for every \(t>0\). By homogeneity, the producer objective at this scaled plan is
\[
\langle\bbp^*,t\bar{\bbx}^*\rangle
+\langle\bar{\bbq}^{\,*},t\bby^*\rangle
-G(t\bar{\bbx}^*,t\bby^*)
=t\Pi^*.
\]
Producer optimality of \((\bar{\bbx}^*,\bby^*)\) implies
\(
\Pi^*\ge t\Pi^*
\)
for every \(t>0\). Taking \(t>1\) rules out \(\Pi^*>0\), while taking \(t\in(0,1)\) rules out \(\Pi^*<0\). Hence \(\Pi^*=0\), and the first part yields the cost-feasible stability conclusion.
\end{proof}

\begin{proof}[Proof of \cref{cor:team-core-stability}]
Fix a team-good equilibrium
\(
\mathcal E_{\mathcal A}^*
=
\left(
(\mZ^{\tau,*})_{\tau=1}^L,
\bby^*,
\bbp^*,
(\boldsymbol{\theta}_i^*,\bbq_i^*)_{i=1}^N
\right),
\)
and write
\(
\mZ^*:=(\mZ^{\tau,*})_{\tau=1}^L
\)
and
\(
\bar{\mZ}^*:=\sum_{\tau=1}^L\mZ^{\tau,*}.
\)
By \cref{lem:team-publicization-equivalence}, the direct publicization of this equilibrium is a pure Lindahl equilibrium with utilities and production cost
\[
\widehat u_i^{\mathcal A}(\mZ,\bby)
=
u_i(\mZ^{g(i)},\bby),
\qquad
\widehat G_{\mathcal A}(\mZ,\bby)
=
G\left(\sum_{\tau=1}^L\mZ^\tau,\bby\right).
\]

Suppose, toward a contradiction, that a nonempty coalition
\(S\subseteq[N]\) surplus-inclusively proportionally blocks the team-good equilibrium allocation. Let
\(
\mathcal T(S)
:=
\{\tau\in[L]:S\cap A_\tau\neq\varnothing\}.
\)
Then there exist team bundles
\((\mW^\tau)_{\tau\in\mathcal T(S)}\), a common public bundle \(\bbv\), and a scale \(\beta\in(0,1]\) satisfying the team-good blocking conditions. Write
\(
\bar{\mW}_S
:=
\sum_{\tau\in\mathcal T(S)}\mW^\tau,
\)
and extend the deviation to all publicized team blocks by setting
\(\mW^\tau=0\) for \(\tau\notin\mathcal T(S)\). Let
\(
\mW:=(\mW^\tau)_{\tau=1}^L.
\)

For every \(i\in S\), the publicized utility satisfies
$\widehat u_i^{\mathcal A}(\mW,\bbv)
=
u_i(\mW^{g(i)},\bbv) >
u_i(\mZ^{g(i),*},\bby^*)
=
\widehat u_i^{\mathcal A}(\mZ^*,\bby^*).$
Moreover, the team-good blocking condition implies
$\beta\widehat G_{\mathcal A}
\left(\frac{\mW}{\beta},\frac{\bbv}{\beta}\right)
+
\beta\left(
B-\widehat G_{\mathcal A}(\mZ^*,\bby^*)
\right)=
\beta G\left(
\frac{\bar{\mW}_S}{\beta},
\frac{\bbv}{\beta}
\right)
+
\beta\left(
B-G(\bar{\mZ}^*,\bby^*)
\right) \le B(S).$
Thus \(S\) also surplus-inclusively proportionally blocks the publicized Lindahl equilibrium, contradicting \cref{thm:proportional-core}. Hence the team-good equilibrium allocation lies in the team-good surplus-inclusive proportional weak core.

For the remaining claims on nonpositive profit and homogeneous production, write
\(
\bar{\bbq}^*:=\sum_{i=1}^N\bbq_i^*.
\)
Under the direct publicized price transformation, the aggregate price on every team block equals \(\bbp^*\). Hence the producer profit is preserved and equals
\(
\Pi_{\mathcal A}^*
:=
\sum_{\tau=1}^L
\langle\bbp^*,\mZ^{\tau,*}\rangle
+
\langle\bar{\bbq}^*,\bby^*\rangle
-
G(\bar{\mZ}^*,\bby^*).
\)
If \(\Pi_{\mathcal A}^*\le0\), any strictly improving team-good deviation satisfying
\(
G(\bar{\mW}_S,\bbv)\le B(S)
\)
would, by the same extension of team blocks, induce a direct cost-feasible block in the publicized economy, contradicting \cref{cor:zero-profit-cost-feasible}.
Finally, if \(\operatorname{dom}(G+I_{\mathcal C})\) is a cone and \(G\) is homogeneous of degree one, the publicized cost \(\widehat G_{\mathcal A}\) inherits both properties under the linear aggregation of team blocks. The homogeneous-production conclusion therefore follows from \cref{cor:zero-profit-cost-feasible} as well.
\end{proof}

\section{Proofs for CES Shmyrev Reformulations}
\label{app:ces-shmyrev-proofs}

\subsection{CES Shmyrev Reformulation and Proportional Response}
\label{app:ces-pure-proofs}

This appendix contains the proofs of the curvature estimate and the pure CES Shmyrev reformulation from \cref{sec:shmyrev}.

\begin{proof}[Proof of \cref{lem:pure-ces-curvature}]
Let
\[
\mathcal V_G^L(\mQ)
:=
\sup_{\boldsymbol{\eta}\ge0}
\left\{
\sum_{k=1}^K Q_k\log\eta_k-G(\boldsymbol{\eta})
\right\}.
\]
By \eqref{eq:pure-ces-reduced-shmyrev},
\[
\Psi_{\mathrm{CES}}^L(\mc)
=
-\sum_{i:\rho_i\neq-\infty}\sum_k\frac{1}{\rho_i}c_{ik}\log c_{ik}
+\sum_{i:\rho_i\neq-\infty}\sum_k\frac{1}{\rho_i}c_{ik}\log d_{ik}
+\sum_{i:\rho_i=-\infty}\sum_k c_{ik}\log d_{ik}
+\mathcal V_G^L(\mQ(\mc)).
\]
The linear terms have zero Bregman divergence.  Therefore, with \(\widetilde{\mQ}:=\mQ(\widetilde{\mc})\) and \(\mQ:=\mQ(\mc)\),
\begin{equation}
\label{eq:pure-ces-bregman-decomposition}
D_{\Psi_{\mathrm{CES}}^L}(\widetilde{\mc}\|\mc)
=
\sum_{i:\rho_i\neq-\infty}
-\frac{1}{\rho_i}\,
\mathrm{KL}_i(\widetilde{\mc}_i\|\mc_i)
+
D_{\mathcal V_G^L}(\widetilde{\mQ}\|\mQ).
\end{equation}
The function \(\mathcal V_G^L\) is convex because it is the supremum of functions affine in \(\mQ\), so \(D_{\mathcal V_G^L}(\widetilde{\mQ}\|\mQ)\ge0\).  This gives the lower bound in \eqref{eq:pure-ces-curvature-bounds}.

For the upper bound, observe that the map \(\mQ\mapsto h(\mQ)-\mathcal V_G^L(\mQ)\), where \(h(\mQ):=\sum_k Q_k\log Q_k\), is convex.  Indeed,
\[
h(\mQ)-\mathcal V_G^L(\mQ)
=
\inf_{\boldsymbol{\eta}\ge0}
\left\{
\sum_{k=1}^K Q_k\log\frac{Q_k}{\eta_k}
+G(\boldsymbol{\eta})
\right\},
\]
and the map \((\mQ,\boldsymbol{\eta})\mapsto\sum_k Q_k\log(Q_k/\eta_k)+G(\boldsymbol{\eta})\) is jointly convex on the nonnegative orthant.  Partial minimization over \(\boldsymbol{\eta}\) therefore preserves convexity.  Hence
\[
D_{\mathcal V_G^L}(\widetilde{\mQ}\|\mQ)
\le
D_h(\widetilde{\mQ}\|\mQ)
=
\sum_{k=1}^K \widetilde Q_k\log\frac{\widetilde Q_k}{Q_k}.
\]
The log-sum inequality implies
\[
\sum_{k=1}^K \widetilde Q_k\log\frac{\widetilde Q_k}{Q_k}
\le
\sum_{i=1}^N\sum_{k=1}^K
\widetilde c_{ik}\log\frac{\widetilde c_{ik}}{c_{ik}}
=
\sum_{i=1}^N\mathrm{KL}_i(\widetilde{\mc}_i\|\mc_i).
\]
Substituting this into \eqref{eq:pure-ces-bregman-decomposition} gives the upper bound in \eqref{eq:pure-ces-curvature-bounds}.

If \(0<\rho_i\le1\) for all \(i\), then \({1-1/\rho_i\le0}\), and the upper bound gives \(D_{\Psi_{\mathrm{CES}}^L}(\widetilde{\mc}\|\mc)\le0\); hence \(\Psi_{\mathrm{CES}}^L\) is concave.  If each buyer has either finite \(\rho_i<0\) or \(\rho_i=-\infty\), then the lower bound is nonnegative, and hence \(\Psi_{\mathrm{CES}}^L\) is convex.
\end{proof}

\begin{proof}[Proof of \cref{thm:pure-ces-shmyrev}]
We prove a support-restricted version.  When all CES coefficients are strictly positive, the supports below are all of \([K]\), so \(L^S=\mathcal L\) and the statement reduces to the theorem.

\emph{Step 1: support-restricted Shmyrev functional.}
For each buyer \(i\), let
\[
S_i:=\{k\in[K]:d_{ik}>0\}.
\]
We assume \(S_i\neq\emptyset\); otherwise buyer \(i\)'s utility is identically zero and the logarithmic planner objective is not well-defined.  Coordinates outside \(S_i\) are omitted from buyer \(i\)'s CES aggregator and from buyer \(i\)'s expenditure simplex.  When \(\rho_i=-\infty\), the same support is used for the Leontief utility \(\min_{k\in S_i}d_{ik}y_k\).  Define
\[
L_i^S
:=
\left\{
\mc_i\in\R_+^K:
c_{ik}=0\ \text{for }k\notin S_i,\quad
\sum_{k\in S_i}c_{ik}=B_i
\right\},
\qquad
L^S:=\prod_i L_i^S.
\]
For \(\mc\in L^S\), write \(Q_k(\mc):=\sum_i c_{ik}\), and define
\[
\begin{aligned}
\Phi(\mc,\bby)
:={}&
-\sum_{i:\rho_i\neq-\infty}\sum_{k\in S_i}\frac{1}{\rho_i}c_{ik}\log c_{ik}
+\sum_{i:\rho_i\neq-\infty}\sum_{k\in S_i}\frac{1}{\rho_i}c_{ik}\log d_{ik}\\
&+\sum_{i:\rho_i=-\infty}\sum_{k\in S_i}c_{ik}\log d_{ik}
+\sum_{k=1}^K Q_k(\mc)\log y_k
-G(\bby),
\end{aligned}
\]
with \(0\log0=0\), \(0\log y=0\), and \(a\log0=-\infty\) for \(a>0\).  Then
\[
\Psi_{\mathrm{CES}}^L(\mc)=\sup_{\bby\ge0}\Phi(\mc,\bby)
\]
on the support-restricted domain.

\emph{Step 2: the one-buyer splitting identity.}
First suppose \(\rho_i\) is finite.  For \(\bby\) with finite CES value, set
\[
A_i(\bby):=\sum_{k\in S_i}d_{ik}y_k^{\rho_i},
\qquad
\phi_i(\mc_i;\bby):=
-\frac1{\rho_i}\sum_{k\in S_i}c_{ik}
\log\frac{c_{ik}}{d_{ik}y_k^{\rho_i}} .
\]
The Gibbs variational formula says that, for nonnegative \(s_k\) not all zero,
\[
\log\sum_{k\in S_i}s_k
=
\max_{\lambda\in\Delta(S_i)}
\left\{
\sum_{k\in S_i}\lambda_k\log s_k
-\sum_{k\in S_i}\lambda_k\log\lambda_k
\right\},
\]
where \(\lambda_k\log s_k=-\infty\) if \(\lambda_k>0\) and \(s_k=0\).  Applying this to \(s_k=d_{ik}y_k^{\rho_i}\) and writing \(\lambda_{ik}=c_{ik}/B_i\) gives
\begin{equation}
\label{eq:pure-ces-fixed-y-identity}
B_i\log u_i(\bby)
=
\frac{B_i}{\rho_i}\log B_i
+
\operatorname{ext}_{\mc_i\in L_i^S}\phi_i(\mc_i;\bby),
\end{equation}
where \(\operatorname{ext}=\max\) if \(\rho_i>0\) and \(\operatorname{ext}=\min\) if \(\rho_i<0\).  The switch from maximum to minimum is only due to multiplication by \(B_i/\rho_i<0\).  Whenever the expression is finite, the optimizer is
\begin{equation}
\label{eq:pure-ces-fixed-y-optimizer}
c_{ik}(\bby)
=
B_i\frac{d_{ik}y_k^{\rho_i}}{A_i(\bby)}
\quad(k\in S_i),
\qquad
c_{ik}(\bby)=0\quad(k\notin S_i).
\end{equation}
For \(\rho_i>0\), \eqref{eq:pure-ces-fixed-y-identity} extends by continuity to coordinates with \(y_k=0\), and the optimizer assigns them zero expenditure.  For \(\rho_i<0\), finite value requires \(y_k>0\) for every \(k\in S_i\).

For the Leontief endpoint \(\rho_i=-\infty\), the corresponding identity is
\begin{equation}
\label{eq:pure-leontief-fixed-y-identity}
B_i\log u_i(\bby)
=
\min_{\mc_i\in L_i^S}
\sum_{k\in S_i}c_{ik}\log(d_{ik}y_k).
\end{equation}
Indeed, the minimum over \(L_i^S\) places buyer \(i\)'s budget on a coordinate attaining the minimum value of \(\log(d_{ik}y_k)\).  This is exactly the \(\rho_i=-\infty\) contribution to \(\Phi\), with no additive constant.

Combining the finite-CES identity with \eqref{eq:pure-leontief-fixed-y-identity}, summing over buyers, and subtracting \(G(\bby)\) gives the central identity
\begin{equation}
\label{eq:pure-ces-summed-identity}
\sum_i B_i\log u_i(\bby)-G(\bby)
=
C_{\mathrm{CES}}^L+
\operatorname{ext}_{\mc\in L^S}\Phi(\mc,\bby),
\end{equation}
with \(\operatorname{ext}=\max\) in the positive-\(\rho\) case and \(\operatorname{ext}=\min\) when each buyer has either finite \(\rho_i<0\) or \(\rho_i=-\infty\).

\emph{Step 3: positive-\(\rho\) case.}
Assume \(\rho_i>0\) for all \(i\).  By \eqref{eq:pure-ces-summed-identity},
\[
\begin{aligned}
\sup_{\bby\ge0}\left\{\sum_i B_i\log u_i(\bby)-G(\bby)\right\}
&=
C_{\mathrm{CES}}^L+
\sup_{\bby\ge0}\max_{\mc\in L^S}\Phi(\mc,\bby)\\
&=
C_{\mathrm{CES}}^L+
\sup_{\mc\in L^S}\sup_{\bby\ge0}\Phi(\mc,\bby)\\
&=
C_{\mathrm{CES}}^L+
\sup_{\mc\in L^S}\Psi_{\mathrm{CES}}^L(\mc).
\end{aligned}
\]
Thus the positive-\(\rho\) case is a maximization problem.  The recovery is also direct.  If \(\bby^*\) is planner-optimal with positive utilities, then the profile \(\mc^*\) with entries \(c_{ik}(\bby^*)\) from \eqref{eq:pure-ces-fixed-y-optimizer} maximizes \(\Phi(\cdot,\bby^*)\), so \((\mc^*,\bby^*)\) is a joint maximizer of \(\Phi\).  Conversely, if \(\mc^*\in\argmax\Psi_{\mathrm{CES}}^L\) and \(\bby^*\in\argmax_{\bby}\Phi(\mc^*,\bby)\), then
\[
C_{\mathrm{CES}}^L+\Phi(\mc^*,\bby^*)
=
C_{\mathrm{CES}}^L+\sup_{\mc\in L^S}\Psi_{\mathrm{CES}}^L(\mc),
\]
which is the planner optimum value, so \(\bby^*\) is planner-optimal.

\emph{Step 4: the case with finite negative CES parameters and Leontief endpoints.}
Assume each buyer has either finite \(\rho_i<0\) or \(\rho_i=-\infty\), and let
\[
S:=\bigcup_i S_i,
\qquad
Y:=\{\bby\in\operatorname{dom}G\cap\R_+^K:y_k>0\text{ for every }k\in S\}.
\]
The pure Slater point belongs to \(Y\), so \(Y\) is nonempty; it is convex because \(\operatorname{dom}G\) and the strict coordinate inequalities are convex.

We first reduce the minimax expression to \(Y\).  If \(\bby\notin\operatorname{dom}G\), then \(\Phi(\mc,\bby)=-\infty\) for every \(\mc\).  If \(y_k=0\) for some active coordinate \(k\in S\), choose a buyer \(i\) with \(k\in S_i\) and choose \(\mc_i\in L_i^S\) with \(c_{ik}=B_i\).  Then \(Q_k(\mc)>0\), hence \(\Phi(\mc,\bby)=-\infty\).  Therefore
\begin{equation}
\label{eq:pure-ces-boundary-left}
\sup_{\bby\ge0}\min_{\mc\in L^S}\Phi(\mc,\bby)
=
\sup_{\bby\in Y}\min_{\mc\in L^S}\Phi(\mc,\bby).
\end{equation}
For the other order, fix \(\mc\in L^S\).  We claim that
\begin{equation}
\label{eq:pure-ces-boundary-right}
\sup_{\bby\ge0}\Phi(\mc,\bby)
=
\sup_{\bby\in Y}\Phi(\mc,\bby).
\end{equation}
Indeed, if \(\Phi(\mc,\bby)>-\infty\), then \(\bby\in\operatorname{dom}G\) and \(Q_k(\mc)>0\) implies \(y_k>0\).  For a pure Slater point \(\bby^0\), set \(\bby^\varepsilon=(1-\varepsilon)\bby+\varepsilon \bby^0\).  Then \(\bby^\varepsilon\in\operatorname{ri}(\operatorname{dom}G)\) and \(y^\varepsilon_k>0\) for every \(k\in S\), hence \(\bby^\varepsilon\in Y\).  Convexity gives
\[
G(\bby^\varepsilon)\le (1-\varepsilon)G(\bby)+\varepsilon G(\bby^0),
\]
and the logarithmic terms converge on the coordinates with \(Q_k(\mc)>0\).  Thus \(\liminf_{\varepsilon\downarrow0}\Phi(\mc,\bby^\varepsilon)\ge\Phi(\mc,\bby)\), proving \eqref{eq:pure-ces-boundary-right}.

Now apply the minimax theorem with \(X=L^S\), \(Y\) as above, and \(f=\Phi\).  The set \(L^S\) is compact and convex, and \(Y\) is nonempty and convex.  For fixed \(\bby\in Y\), the map \(\mc\mapsto\Phi(\mc,\bby)\) is lower semicontinuous and convex on \(L^S\), because \(-1/\rho_i>0\) for finite negative CES buyers, \(c\mapsto c\log c\) is convex, and the Leontief endpoint contributes only linear terms in \(\mc_i\).  For fixed \(\mc\in L^S\), the map \(\bby\mapsto\Phi(\mc,\bby)\) is upper semicontinuous and concave on \(Y\), since it is \(\sum_k Q_k(\mc)\log y_k-G(\bby)\) plus terms independent of \(\bby\).  Therefore
\begin{equation}
\label{eq:pure-ces-sion}
\sup_{\bby\in Y}\min_{\mc\in L^S}\Phi(\mc,\bby)
=
\min_{\mc\in L^S}\sup_{\bby\in Y}\Phi(\mc,\bby).
\end{equation}
Combining \eqref{eq:pure-ces-summed-identity}, \eqref{eq:pure-ces-boundary-left}, \eqref{eq:pure-ces-sion}, and \eqref{eq:pure-ces-boundary-right},
\[
\begin{aligned}
\sup_{\bby\ge0}\left\{\sum_iB_i\log u_i(\bby)-G(\bby)\right\}
&=
C_{\mathrm{CES}}^L+
\sup_{\bby\in Y}\min_{\mc\in L^S}\Phi(\mc,\bby)\\
&=
C_{\mathrm{CES}}^L+
\min_{\mc\in L^S}\sup_{\bby\in Y}\Phi(\mc,\bby)\\
&=
C_{\mathrm{CES}}^L+
\min_{\mc\in L^S}\Psi_{\mathrm{CES}}^L(\mc).
\end{aligned}
	\]
This proves the minimization identity when each buyer has either finite \(\rho_i<0\) or \(\rho_i=-\infty\).

It remains to record the recovery statement. Let \(v\) denote the common minimax value, fix any optimal expenditure profile \(\mc^*\), and let \(\bby^*\) be any planner-optimal public bundle; then \(\bby^*\in Y\). By \eqref{eq:pure-ces-summed-identity},
\[
\min_{\mc\in L^S}\Phi(\mc,\bby^*)=v,
\qquad
\sup_{\bby\in Y}\Phi(\mc^*,\bby)=v.
\]
Hence
\[
v
\le \Phi(\mc^*,\bby^*)
\le v,
\]
so equality holds throughout. Thus \((\mc^*,\bby^*)\) is a saddle point: \(\mc^*\) minimizes \(\Phi(\cdot,\bby^*)\), while \(\bby^*\) maximizes \(\Phi(\mc^*,\cdot)\). In particular, every optimal expenditure profile admits a maximizing producer response whose public bundle is planner-optimal.
\end{proof}

\subsection{Mixed and Team-Good CES Formulas}
\label{app:ces-mixed-team-details}

This subsection records the coordinatewise formulas omitted from
\cref{sec:ces-mixed-team}. They follow by applying the pure Lindahl formulas
to the publicized mixed and team-good economies.

\paragraph{Mixed negative-CES and Leontief updates.}
For a mixed producer response
\(\bigl((\bbx_i^t)_i,\bby^t\bigr)\) in
\eqref{eq:producer-response-map}, write
\[
\bar{\bbx}^t:=\sum_i\bbx_i^t,
\qquad
p_j^t:=\frac{P_j^t}{\bar x_j^t},
\qquad
\widehat q_{ik}^t:=\frac{c_{ik}^t}{y_k^t}.
\]
For each private good $j$, optimality of the split in
\eqref{eq:producer-response-map} gives
\[
x_{ij}^t=\frac{b_{ij}^t}{P_j^t}\bar x_j^t,
\qquad\text{and hence}\qquad
\frac{b_{ij}^t}{x_{ij}^t}
=\frac{P_j^t}{\bar x_j^t}
=p_j^t.
\]
For \(-\infty<\rho_i<0\), define
\[
\widehat M_i^t
:=
\sum_{j=1}^M
\left(\frac{a_{ij}}{(p_j^t)^{\rho_i}}\right)^{1/(1-\rho_i)}
+
\sum_{k=1}^K
\left(\frac{d_{ik}}{(\widehat q_{ik}^t)^{\rho_i}}\right)^{1/(1-\rho_i)}.
\]
Then
\begin{equation}
\label{eq:ces-prd-update-neg}
\begin{aligned}
b_{ij}^{t+1}
&=
\begin{cases}
\displaystyle
B_i
\frac{
\left(a_{ij}/(p_j^t)^{\rho_i}\right)^{1/(1-\rho_i)}
}{
\widehat M_i^t
},
& -\infty<\rho_i<0,\\[2ex]
\displaystyle
B_i
\frac{p_j^t/a_{ij}}
{\sum_{\ell=1}^M p_\ell^t/a_{i\ell}
 +\sum_{k=1}^K \widehat q_{ik}^t/d_{ik}},
& \rho_i=-\infty,
\end{cases}
\\[1ex]
c_{ik}^{t+1}
&=
\begin{cases}
\displaystyle
B_i
\frac{
\left(d_{ik}/(\widehat q_{ik}^t)^{\rho_i}\right)^{1/(1-\rho_i)}
}{
\widehat M_i^t
},
& -\infty<\rho_i<0,\\[2ex]
\displaystyle
B_i
\frac{\widehat q_{ik}^t/d_{ik}}
{\sum_{j=1}^M p_j^t/a_{ij}
 +\sum_{\ell=1}^K \widehat q_{i\ell}^t/d_{i\ell}},
& \rho_i=-\infty.
\end{cases}
\end{aligned}
\end{equation}
These are the mixed private--public versions of the negative-CES and
Leontief updates in the pure Lindahl economy.

\paragraph{Expanded team-good Shmyrev objective.}
With
\[
P_j^\tau(\mb)
=
\sum_{i:g(i)=\tau}b_{ij},
\]
the team-good objective used in
\cref{cor:team-ces-shmyrev} is
\begin{equation}
\label{eq:team-ces-shmyrev-functional}
\begin{aligned}
\Psi_{\mathrm{CES}}^{\mathcal A}(\mb,\mc)
={}&
-\sum_{i:\rho_i\neq-\infty}\sum_{j=1}^M
\frac{1}{\rho_i}b_{ij}\log b_{ij}
-\sum_{i:\rho_i\neq-\infty}\sum_{k=1}^K
\frac{1}{\rho_i}c_{ik}\log c_{ik} \\
&+\sum_{i:\rho_i\neq-\infty}\sum_{j=1}^M
\frac{1}{\rho_i}b_{ij}\log a_{ij}
+\sum_{i:\rho_i\neq-\infty}\sum_{k=1}^K
\frac{1}{\rho_i}c_{ik}\log d_{ik} \\
&+\sum_{i:\rho_i=-\infty}\sum_{j=1}^M
b_{ij}\log a_{ij}
+\sum_{i:\rho_i=-\infty}\sum_{k=1}^K
c_{ik}\log d_{ik} \\
&+\sup_{\substack{\mZ^\tau\ge0,\;\tau\in[L]\\
                   \boldsymbol{\eta}\ge0}}
\left\{
\sum_{\tau=1}^L\sum_{j=1}^M
P_j^\tau(\mb)\log Z_j^\tau
+
\sum_{k=1}^K Q_k(\mc)\log\eta_k
-
G\left(\sum_{\tau=1}^L\mZ^\tau,\boldsymbol{\eta}\right)
\right\}.
\end{aligned}
\end{equation}

\paragraph{Team-good negative-CES and Leontief updates.}
For a team-good producer response
\((\mZ^{1,t},\ldots,\mZ^{L,t},\bby^t)\) in
\eqref{eq:team-producer-response-map}, define
\[
\widehat p_{ij}^t
:=
\frac{b_{ij}^t}{Z_j^{g(i),t}},
\qquad
\widehat q_{ik}^t
:=
\frac{c_{ik}^t}{y_k^t}.
\]
For \(-\infty<\rho_i<0\), let
\[
\widehat M_i^{\mathcal A,t}
:=
\sum_{j=1}^M
\left(
\frac{a_{ij}}{(\widehat p_{ij}^t)^{\rho_i}}
\right)^{1/(1-\rho_i)}
+
\sum_{k=1}^K
\left(
\frac{d_{ik}}{(\widehat q_{ik}^t)^{\rho_i}}
\right)^{1/(1-\rho_i)}.
\]
The buyer update is
\begin{equation}
\label{eq:team-ces-pr-update-neg}
\begin{aligned}
b_{ij}^{t+1}
&=
\begin{cases}
\displaystyle
B_i
\frac{
\left(a_{ij}/(\widehat p_{ij}^t)^{\rho_i}\right)^{1/(1-\rho_i)}
}{
\widehat M_i^{\mathcal A,t}
},
& -\infty<\rho_i<0,\\[2ex]
\displaystyle
B_i
\frac{\widehat p_{ij}^t/a_{ij}}
{\sum_{\ell=1}^M \widehat p_{i\ell}^t/a_{i\ell}
 +\sum_{k=1}^K \widehat q_{ik}^t/d_{ik}},
& \rho_i=-\infty,
\end{cases}
\\[1ex]
c_{ik}^{t+1}
&=
\begin{cases}
\displaystyle
B_i
\frac{
\left(d_{ik}/(\widehat q_{ik}^t)^{\rho_i}\right)^{1/(1-\rho_i)}
}{
\widehat M_i^{\mathcal A,t}
},
& -\infty<\rho_i<0,\\[2ex]
\displaystyle
B_i
\frac{\widehat q_{ik}^t/d_{ik}}
{\sum_{j=1}^M \widehat p_{ij}^t/a_{ij}
 +\sum_{\ell=1}^K \widehat q_{i\ell}^t/d_{i\ell}},
& \rho_i=-\infty.
\end{cases}
\end{aligned}
\end{equation}

\paragraph{Transfer of the convergence bounds.}
For either the mixed or team-good expenditure space, the relevant buyer-level
KL divergence is
\[
\KL_i^{\mathrm{mix}}
\bigl(
(\widetilde{\mb}_i,\widetilde{\mc}_i)
\Vert
(\mb_i,\mc_i)
\bigr)
=
\sum_{j=1}^M
\widetilde b_{ij}\log\frac{\widetilde b_{ij}}{b_{ij}}
+
\sum_{k=1}^K
\widetilde c_{ik}\log\frac{\widetilde c_{ik}}{c_{ik}}.
\]
Replacing \(\KL_i\) by \(\KL_i^{\mathrm{mix}}\) in
\eqref{eq:pure-ces-kl-positive} and
\eqref{eq:pure-ces-kl-negative} gives the corresponding divergences
\(D_+^{\mathrm{mix}}\) and \(D_-^{\mathrm{mix}}\).
Applying \cref{thm:pure-ces-pr-convergence} to the respective publicized
economy gives the stated \(O(1/T)\) and linear objective-gap bounds without
any change in the CES-dependent rate constants.

\section{Proofs for Gross-Substitutes Dynamics}
\label{app:gs-proofs}

This appendix contains the proofs of the technical statements used in \cref{sec:gs}.  The arguments are written for the pure public-good Lindahl economy with production cost and buyer-specific interest sets.

\subsection{Single-buyer arguments}
\label{app:gs-single-buyer-proofs}

\begin{proof}[Proof of \cref{lem:gs-corresponding-price}]
Strict monotonicity and concavity imply \(\partial_k u_i(\bbz_i)>0\) for every \(k\in S_i\).  Hence \(N_i(\bbz_i)>0\) and \(\boldsymbol{s}_i(\bbz_i)\in\R_{++}^{S_i}\).
By concavity, for every \(\bbw_i\in\R_+^{S_i}\),
\[
u_i(\bbw_i)
\le
u_i(\bbz_i)
+
\sum_{k\in S_i}\partial_k u_i(\bbz_i)(w_{ik}-z_{ik}).
\]
If \(\bbw_i\) is affordable at prices \(\boldsymbol{s}_i(\bbz_i)\), then the last sum is at most
\[
\frac{N_i(\bbz_i)}{B_i}
\left(
\sum_{k\in S_i}s_{ik}(\bbz_i)w_{ik}-B_i
\right)
\le0.
\]
Thus no affordable bundle gives higher utility than \(\bbz_i\).  Strict quasiconcavity gives uniqueness, and the budget identity follows from the definition of \(N_i(\bbz_i)\).
\end{proof}

\begin{proof}[Proof of \cref{lem:gs-demand-inequality}]
Set \(\bbp:=\bbq\). Starting from \(\bbq'\), we adjust the current price vector toward \(\bbp\) in finitely many operations. \space
If the current vector is \(\bbp'\), one operation forms \(\bbp''\) as follows.  If some ratio \(p_k/p'_k\) is larger than one, let
\[
T=\argmax_{k\in S_i}\frac{p_k}{p'_k},
\qquad
r=\max_{k\in S_i}\frac{p_k}{p'_k},
\qquad
r'=
\begin{cases}
1, & T=S_i,\\
\max\left\{1,\max_{k\in S_i\setminus T}\frac{p_k}{p'_k}\right\}, & T\ne S_i,
\end{cases}
\]
and set \(p''_k=p_k/r'\) for \(k\in T\), while \(p''_k=p'_k\) for \(k\in S_i\setminus T\).  If some ratio \(p_k/p'_k\) is smaller than one, let
\[
T=\argmin_{k\in S_i}\frac{p_k}{p'_k},
\qquad
r=\min_{k\in S_i}\frac{p_k}{p'_k},
\qquad
r'=
\begin{cases}
1, & T=S_i,\\
\min\left\{1,\min_{k\in S_i\setminus T}\frac{p_k}{p'_k}\right\}, & T\ne S_i,
\end{cases}
\]
and set again \(p''_k=p_k/r'\) for \(k\in T\), while \(p''_k=p'_k\) for \(k\in S_i\setminus T\).  Each operation either makes one additional ratio equal to one or merges two existing ratios, so finitely many operations transform \(\bbq\)' into \(\bbp\).

It is enough to prove the step inequality
\begin{equation}
\label{eq:gs-step-ineq}
\sum_{k\in S_i}p_kD_k(\bbp)\log\frac{p''_k}{p'_k}
\le
\sum_{k\in S_i}p_k\bigl(D_k(\bbp')-D_k(\bbp'')\bigr),
\end{equation}
with equality only if \(D(\bbp')=D(\bbp'')\).  Summing \eqref{eq:gs-step-ineq} over the finite adjustment path gives \eqref{eq:gs-demand-inequality}.

Consider first the increasing operation, so \(r>r'\ge1\).  Since \(\bbp/r'\) and \(\bbp''\) coincide on \(T\), and moving from \((\bbp/r',B_i/r')\) to \((\bbp'',B_i)\) raises only prices outside \(T\) and raises the budget, gross substitutes and normality imply
\[
D_k(\bbp,B_i)=D_k(\bbp/r',B_i/r')\le D_k(\bbp'',B_i)
\qquad(k\in T).
\]
Because \(p_k=r'p''_k\) on \(T\),
\begin{equation}
\label{eq:gs-step-claim-up}
\sum_{k\in T}p_kD_k(\bbp)
\le
r'\sum_{k\in T}p''_kD_k(\bbp'').
\end{equation}
For \(k\in S_i\setminus T\), prices are unchanged when moving from \(\bbp'\) to \(\bbp''\), while prices in \(T\) increase.  Gross substitutes gives \(D_k(\bbp')\le D_k(\bbp'')\) for \(k\in S_i\setminus T\).  Since \(p_k\le r'p''_k\) for \(k\in S_i\setminus T\), budget exhaustion at \(\bbp'\) and \(\bbp''\) gives
\[
\sum_{k\in S_i}p_k\bigl(D_k(\bbp')-D_k(\bbp'')\bigr)
\ge
(r-r')\sum_{k\in T}p'_kD_k(\bbp').
\]
Gross substitutes also gives
\[
\sum_{k\in T}p''_kD_k(\bbp'')
\le
\sum_{k\in T}p'_kD_k(\bbp'),
\]
because prices in \(T\) are raised and all other prices are fixed.  Combining this with \(r'\log(r/r')\le r-r'\) and \eqref{eq:gs-step-claim-up} proves \eqref{eq:gs-step-ineq} for the increasing operation.

The decreasing operation is symmetric.  Here \(r<r'\le1\).  The same scaling argument gives
\begin{equation}
\label{eq:gs-step-claim-down}
\sum_{k\in T}p_kD_k(\bbp)
\ge
r'\sum_{k\in T}p''_kD_k(\bbp'').
\end{equation}
For \(k\in S_i\setminus T\), prices are unchanged while prices in \(T\) decrease, so gross substitutes gives \(D_k(\bbp')\ge D_k(\bbp'')\).  Since \(p_k\ge r'p''_k\) for \(k\in S_i\setminus T\),
\[
\sum_{k\in S_i}p_k\bigl(D_k(\bbp')-D_k(\bbp'')\bigr)
\ge
(r-r')\sum_{k\in T}p'_kD_k(\bbp').
\]
Now \(r-r'<0\), while gross substitutes gives
\[
\sum_{k\in T}p''_kD_k(\bbp'')
\ge
\sum_{k\in T}p'_kD_k(\bbp').
\]
Using \(r'\log(r/r')\le r-r'\) and \eqref{eq:gs-step-claim-down} proves the decreasing case.  Equality in either step forces no demand change in that step.
Hence equality in the full inequality can hold only if \(D(\bbq')=D(\bbq)\).
\end{proof}

For later use, define the one-buyer gross-substitutes gap by
\begin{equation}
\label{eq:gs-gap-delta}
\Delta_i(\bbq_i,\bbq_i')
:=
\sum_{k\in S_i}q_{ik}D_{ik}(\bbq_i)\log\frac{q_{ik}}{q'_{ik}}
-
\sum_{k\in S_i}q_{ik}\bigl(D_{ik}(\bbq_i')-D_{ik}(\bbq_i)\bigr).
\end{equation}
By \cref{lem:gs-demand-inequality},
\(
\Delta_i(\bbq_i,\bbq_i')\le0,
\)
with equality only if
\(
D_i(\bbq_i')=D_i(\bbq_i).
\)
For the equilibrium price \(\bbq_i^*\) and the corresponding price
\(\boldsymbol{s}_i^t\) generated by the dynamics,
\(
\Gamma_i^t
=
\Delta_i(\bbq_i^*,\boldsymbol{s}_i^t).
\)

\begin{corollary}[Clipping only increases the gross-substitutes gap]
\label{cor:gs-clipped-gap}
Fix buyer \(i\), positive prices \(\bbq_i,\bbq_i'\in\R_{++}^{S_i}\), and \(\epsilon\in(0,1)\).  Let
\[
\widetilde q_{ik}
:=
\max\{\epsilon q_{ik},\min\{q'_{ik},\epsilon^{-1}q_{ik}\}\}
\qquad(k\in S_i).
\]
Then
\begin{equation}
\label{eq:gs-clipped-gap}
\Delta_i(\bbq_i,\bbq_i')\le \Delta_i(\bbq_i,\widetilde{\bbq}_i).
\end{equation}
\end{corollary}

\begin{proof}
In the price-adjustment path from \(\bbq_i'\) to \(\bbq_i\) used in \cref{lem:gs-demand-inequality}, the clipped vector \(\widetilde{\bbq}_i\) is reached before the remaining adjustments move from \(\widetilde{\bbq}_i\) to \(\bbq_i\).  The total gap for \((\bbq_i,\bbq_i')\) is the gap for \((\bbq_i,\widetilde{\bbq}_i)\) plus the step gaps accumulated while moving from \(\bbq_i'\) to \(\widetilde{\bbq}_i\).  Those step gaps are nonpositive by \eqref{eq:gs-step-ineq}.
\end{proof}

\begin{lemma}[Support-price uniqueness]
\label{lem:gs-support-unique}
Fix buyer \(i\).  Let \(\bbq_i,\bbq_i'\in\R_{++}^{S_i}\).  If \(D_i(\bbq_i)=D_i(\bbq_i')=\bbz_i\), then
\[
q_{ik}=q'_{ik}
\qquad\text{for every }k\in S_i\text{ with }z_{ik}>0.
\]
\end{lemma}

\begin{proof}
Apply \cref{lem:gs-demand-inequality} to \(\bbq_i\) and \(\bbq_i'\).  Since both prices generate \(\bbz_i\), the right-hand side is zero, and hence
\[
\sum_{k\in S_i}q_{ik}z_{ik}\log\frac{q_{ik}}{q'_{ik}}
\le0.
\]
The log-sum inequality gives the reverse inequality because both prices exhaust the same budget:
\[
\sum_{k\in S_i}q_{ik}z_{ik}\log\frac{q_{ik}}{q'_{ik}}
\ge
B_i\log\frac{B_i}{B_i}=0.
\]
Equality in the log-sum inequality implies that \(q_{ik}/q'_{ik}\) is constant on the support of \(\bbz_i\).  Budget exhaustion makes this constant equal to one.
\end{proof}

\begin{lemma}[Lower bound for supporting prices]
\label{lem:gs-support-price-lower-bound}
Fix buyer \(i\) and \(\bbz_i\in\R_+^{S_i}\).  If \(D_i(\bbq_i)=\bbz_i\) for some \(\bbq_i\in\R_{++}^{S_i}\), then there is a constant \(\eta_i(\bbz_i)>0\) such that every \(\bbq_i'\in\R_{++}^{S_i}\) with \(D_i(\bbq_i')=\bbz_i\) satisfies
\[
q'_{ik}\ge \eta_i(\bbz_i)
\qquad\text{for every }k\in S_i.
\]
\end{lemma}

\begin{proof}
Fix \(k\in S_i\).  Since \(u_i\) is strictly increasing, \(u_i(\bbz_i+\bbe^k)>u_i(\bbz_i)\).  By continuity, there exists \(\beta_k\in(0,1)\) such that
\[
u_i(\bbe^k+(1-\beta_k)\bbz_i)>u_i(\bbz_i).
\]
Let \(\beta:=\min_{k\in S_i}\beta_k\) and set \(\eta_i(\bbz_i):=\beta B_i/2\).  If \(D_i(\bbq_i')=\bbz_i\) and \(q'_{ik}<\eta_i(\bbz_i)\) for some \(k\), then
\[
\sum_{\ell\in S_i}q'_{i\ell}\bigl(e^k_\ell+(1-\beta)z_{i\ell}\bigr)
<
\frac{\beta B_i}{2}+(1-\beta)B_i
<B_i.
\]
Thus \(\bbe^k+(1-\beta)\bbz_i\) is affordable at \(\bbq_i'\) and gives strictly higher utility than \(\bbz_i\), contradicting \(D_i(\bbq_i')=\bbz_i\).
\end{proof}

\subsection{Descent proofs}
\label{app:gs-descent-proofs}

\begin{proof}[Proof of \cref{lem:gs-producer-correction}]
Let \(A:=\{k:Q_k^*>0\}\).  Since \(Q_k^*=\bar q_k^*y_k^*\) and \(\bar q_k^*>0\), this is the same as the positive support of \(\bby^*\).  First, \(\bby^*\) maximizes the \(\mQ^*\)-weighted logarithmic producer objective, with the zero terms omitted.  Indeed, for \(k\in A\), concavity of the logarithm gives
\[
Q_k^*\log y_k
\le
Q_k^*\log y_k^*+\bar q_k^*(y_k-y_k^*)
\qquad(k\in A),
\]
because \(Q_k^*=\bar q_k^*y_k^*\).  For \(k\notin A\), we have \(y_k^*=0\) and \(\bar q_k^*y_k\ge0\).  Therefore the sum over \(A\) is bounded above by the full producer-price linearization, and producer optimality of \(\bby^*\) at aggregate price \(\bar{\bbq}^*\) proves the claim.

For the upper bound, recall the aggregate entropy function
\(
h(\mQ):=\sum_{k=1}^K Q_k\log Q_k
\)
and the producer-response value \(\mathcal V_G^L\) from
\cref{sec:shmyrev}.  Set, for this proof,
\begin{equation}
\label{eq:gs-producer-transform}
\mathcal F_G(\mQ)
:=
h(\mQ)-\mathcal V_G^L(\mQ)
=
\inf_{\bby>0}
\left\{
G(\bby)+\sum_{k=1}^K Q_k\log\frac{Q_k}{y_k}
\right\}.
\end{equation}
As shown in the proof of \cref{lem:pure-ces-curvature}, \(\mathcal F_G\) is convex for every convex \(G\).

At a strictly positive producer response \(\bby^t\), the minimizer in \eqref{eq:gs-producer-transform} is \(\bby^t\), and
\[
\mathcal F_G(\mQ^t)
=
G(\bby^t)+\sum_{k=1}^KQ_k^t\log\bar q_k^t.
\]
The envelope theorem gives
\[
1+\log\bar{\bbq}^t\in\partial\mathcal F_G(\mQ^t).
\]
Since \(\sum_kQ_k^t=\sum_iB_i=\sum_kQ_k^*\), convexity of \(\mathcal F_G\) implies
\[
\mathcal F_G(\mQ^*)
\ge
G(\bby^t)+\sum_{k=1}^KQ_k^*\log\bar q_k^t.
\]
On the other hand,
\[
\mathcal F_G(\mQ^*)
\le
G(\bby^*)+\sum_{k\in A}Q_k^*\log\bar q_k^*.
\]
To see the last inequality, take the strictly positive current response \(\bby^t\) and set \(\bby^\epsilon:=(1-\epsilon)\bby^*+\epsilon\bby^t\).  Convexity of \(G\) gives \(G(\bby^\epsilon)\le(1-\epsilon)G(\bby^*)+\epsilon G(\bby^t)\), and \(\bby^\epsilon\to \bby^*\) as \(\epsilon\downarrow0\).  Evaluating the infimum in \(\mathcal F_G(\mQ^*)\) at \(\bby^\epsilon\) and letting \(\epsilon\downarrow0\) gives the claimed upper bound.  Combining the two displays yields
\[
G(\bby^t)-G(\bby^*)
\le
\sum_{k=1}^KQ_k^*\log\frac{\bar q_k^*}{\bar q_k^t}.
\]
Producer optimality at the equilibrium price gives
\[
\sum_{k=1}^K\bar q_k^*(y_k^t-y_k^*)
\le
G(\bby^t)-G(\bby^*).
\]
Combining the two inequalities yields \(\Lambda_G^t\le0\).
\end{proof}

\begin{proof}[Proof of \cref{prop:gs-gap-decomposition}]
Using \(Q_k^{t+1}=y_k^t\sum_{i:k\in S_i}s_{ik}^t\), we have
\[
\Phi_G^{t+1}-\Phi_G^t
=
\sum_{k=1}^KQ_k^*\log\frac{\bar q_k^t}{\sum_{i:k\in S_i}s_{ik}^t}.
\]
For each \(k\), the log-sum inequality gives
\[
\sum_{i:k\in S_i}c_{ik}^*\log\frac{q_{ik}^*}{s_{ik}^t}
\ge
Q_k^*\log\frac{\bar q_k^*}{\sum_{i:k\in S_i}s_{ik}^t}.
\]
Therefore
\[
\Phi_G^{t+1}-\Phi_G^t
\le
\sum_i\sum_{k\in S_i}c_{ik}^*\log\frac{q_{ik}^*}{s_{ik}^t}
-
\sum_{k=1}^KQ_k^*\log\frac{\bar q_k^*}{\bar q_k^t}.
\]
Adding and subtracting
\[
\sum_i\sum_{k\in S_i}q_{ik}^*(y_k^t-y_k^*)
=
\sum_{k=1}^K\bar q_k^*(y_k^t-y_k^*)
\]
identifies the right-hand side as \(\sum_i\Gamma_i^t+\Lambda_G^t\).  The final monotonicity follows from \(\Gamma_i^t\le0\) and \cref{lem:gs-producer-correction}.
\end{proof}

\subsection{Convergence proofs}
\label{app:gs-convergence-proofs}

\begin{proof}[Proof of \cref{lem:gs-boundary-exclusion}]
Fix buyer \(i\), write \(\bbz_i^{t_h}:=\bby^{t_h}_{S_i}\), and set \(\bbz_i^*:=\bby^*_{S_i}\).  Choose \(\epsilon_0\in(0,1)\) so small that
\[
2\epsilon_0 q_{ik}^*<\eta_i(\bbz_i^*)
\qquad\text{for every buyer }i\text{ and every }k\in S_i,
\]
where \(\eta_i(\bbz_i^*)\) is from \cref{lem:gs-support-price-lower-bound}.  Fix any \(\epsilon\in(0,\epsilon_0)\) and use the clipped prices from the statement.  Set \(\widehat{\bbz}_i^{t_h}:=D_i(\widetilde{\bbq}_i^{t_h})\).  By continuity of demand on positive prices,
\[
\widehat{\bbz}_i^{t_h}\to D_i(\widetilde{\bbq}_i^+)=\bbz_i^*.
\]
The lower-bound lemma gives \(\widetilde q_{ik}^+\ge\eta_i(\bbz_i^*)>2\epsilon q_{ik}^*\) for every \(k\in S_i\).  Hence the lower clip is eventually inactive and
\begin{equation}
\label{eq:gs-boundary-lower-inactive}
q_{ik}^{t_h}\ge \widetilde q_{ik}^{t_h}
\qquad(k\in S_i)
\end{equation}
for all large \(h\).

Let \(P_i:=\{k\in S_i:y_k^*>0\}\).  On \(P_i\), both \(\bbq_i^*\) and \(\widetilde{\bbq}_i^+\) support the same positive-support part of \(\bbz_i^*\).  Applying \cref{lem:gs-support-unique} to the positive coordinates gives
\[
\widetilde q_{ik}^+=q_{ik}^*
\qquad(k\in P_i).
\]
Thus the clipping is eventually inactive on each coordinate in \(P_i\), and
\begin{equation}
\label{eq:gs-boundary-support-price}
q_{ik}^{t_h}=\widetilde q_{ik}^{t_h}\to q_{ik}^*
\qquad(k\in P_i).
\end{equation}
For \(k\in P_i\), moving from \(\widetilde{\bbq}_i^{t_h}\) to \(\bbq_i^{t_h}\) weakly raises prices and leaves coordinate \(k\)'s price unchanged.  Gross substitutes gives
\begin{equation}
\label{eq:gs-boundary-demand-comparison}
z_{ik}^{t_h}=D_{ik}(\bbq_i^{t_h})
\ge
D_{ik}(\widetilde{\bbq}_i^{t_h})
=\hat z_{ik}^{t_h}.
\end{equation}

Using budget exhaustion and summing first over \(P_i\),
\begin{align*}
B_i
&=
\sum_{k\in S_i}q_{ik}^{t_h}z_{ik}^{t_h}
\ge
\sum_{k\in P_i}q_{ik}^{t_h}z_{ik}^{t_h}  \\
&\ge
\sum_{k\in P_i}\widetilde q_{ik}^{t_h}\hat z_{ik}^{t_h}
\to
\sum_{k\in P_i}q_{ik}^*z_{ik}^*
=B_i .
\end{align*}
Therefore
\[
\sum_{k\in S_i\setminus P_i}q_{ik}^{t_h}z_{ik}^{t_h}\to0.
\]
By \eqref{eq:gs-boundary-lower-inactive}, \(q_{ik}^{t_h}\ge\epsilon q_{ik}^*\) for all large \(h\), so \(z_{ik}^{t_h}\to0=z_{ik}^*\) for \(k\in S_i\setminus P_i\).  On \(P_i\), \eqref{eq:gs-boundary-support-price}, \eqref{eq:gs-boundary-demand-comparison}, and the budget sandwich imply \(z_{ik}^{t_h}\to z_{ik}^*\).  Hence \(\bby^{t_h}_{S_i}\to \bby^*_{S_i}\) for every buyer, and \(\bigcup_iS_i=[K]\) gives \(\bby^{t_h}\to \bby^*\).

The same argument gives \(q_{ik}^{t_h}\to q_{ik}^*\) on \(P_i\).  It also gives \(q_{ik}^{t_h}z_{ik}^{t_h}\to q_{ik}^*z_{ik}^*\) on all coordinates: on \(P_i\) this follows from convergence of prices and quantities, and off \(P_i\) both sides converge to zero by the vanishing-spending display.
\end{proof}

\begin{proof}[Proof of \cref{thm:gs-general-cost-convergence}]
By \cref{fact:gs-positive-equilibrium-prices}, \(\bbq_i^*\in\R_{++}^{S_i}\) for every buyer.

By \cref{prop:gs-gap-decomposition}, \(\Phi_G^t\) is nonincreasing and bounded below by zero.  We show that no nonequilibrium accumulation point is possible.

Let \(\bby^{t_h}\to\widetilde{\bby}\) be any convergent subsequence.  Clip the prices \(\boldsymbol{s}_i^{t_h}\) around \(\bbq_i^*\) as in \cref{lem:gs-boundary-exclusion}, and pass to a further subsequence so that the clipped prices converge to \(\widetilde{\bbq}_i^+\).  By \cref{cor:gs-clipped-gap},
\[
\Gamma_i^{t_h}
=
\Delta_i(\bbq_i^*,\boldsymbol{s}_i^{t_h})
\le
\Delta_i(\bbq_i^*,\widetilde{\bbq}_i^{t_h}).
\]
If \(D_i(\widetilde{\bbq}_i^+)\ne \bby^*_{S_i}\) for some buyer \(i\), then the right-hand side converges to a strictly negative number for that buyer and to a nonpositive number for every other buyer.  Together with \(\Lambda_G^{t_h}\le0\), \eqref{eq:gs-gap-decomposition} gives a fixed decrease of \(\Phi_G\) infinitely often, a contradiction.  Hence \(D_i(\widetilde{\bbq}_i^+)=\bby^*_{S_i}\) for every buyer.  By \cref{lem:gs-boundary-exclusion}, the subsequence must converge to \(\bby^*\).

Thus every convergent subsequence has limit \(\bby^*\).  Compactness gives \(\bby^t\to \bby^*\).

The expenditure convergence follows by the same subsequence argument.  If \(c_{ik}^{t+1}\) did not converge to \(c_{ik}^*\), then some subsequence would stay away from \(c_{ik}^*\).  Along that subsequence, pass to a further subsequence with convergent clipped prices.  The preceding fixed-decrease argument again implies \(D_i(\widetilde{\bbq}_i^+)=\bby^*_{S_i}\) for every buyer, so \cref{lem:gs-boundary-exclusion} gives
\[
c_{ik}^{t_h+1}
=
s_{ik}^{t_h}y_k^{t_h}
\to
q_{ik}^*y_k^*
=c_{ik}^*,
\]
a contradiction.  Hence \(c_{ik}^{t+1}\to c_{ik}^*\), and therefore \(c_{ik}^t\to c_{ik}^*\).  Summing over interested buyers gives \(Q_k^t\to Q_k^*\).

The price convergence on the positive support is also a subsequence consequence of \cref{lem:gs-boundary-exclusion}.  If \(y_k^*>0\) and \(s_{ik}^t\) failed to converge to \(q_{ik}^*\), then a subsequence would stay away from \(q_{ik}^*\); passing again to convergent clipped prices and using the fixed-decrease argument would force the boundary-stability conclusion \(s_{ik}^{t_h}\to q_{ik}^*\), a contradiction.  Hence \(s_{ik}^t\to q_{ik}^*\) whenever \(y_k^*>0\).  Finally, for such \(k\), division by \(y_k^t\to y_k^*>0\) gives \(\bar q_k^t=Q_k^t/y_k^t\to\bar q_k^*\).
\end{proof}

\section{Proofs for Signed Lindahl Economies with Production}
\label{app:signed-lindahl-proofs}

This appendix provides detailed proofs to the formal statements in \cref{sec:signed-lindahl-production}.

\subsection{Signed demand, publicization, and efficiency}
\label{subsec:app-sl-demand-publicization}

\begin{proof}[Proof of \cref{lem:sl-demand-signs}]
Fix buyer \(i\) and write
\(z_i^*:=(\bbx_i^*,\bby^*)\) and
\(e_i(\bbx,\bby):=\langle\bbp^*,\bbx\rangle+\langle\bbq_i^*,\bby\rangle\).
By equilibrium buyer optimality, \(z_i^*\) maximizes \(u_i\) among bundles with expenditure at most \(\sigma B_i\), and it minimizes expenditure among those maximizers. Homogeneity gives
\(u_i(t\bbx,t\bby)=t u_i(\bbx,\bby)\) and
\(e_i(t\bbx,t\bby)=t e_i(\bbx,\bby)\) for every \(t\ge0\).

If \(\sigma=+1\) and \(i\in\mathcal A_+\), there is a nonnegative bundle \((\bbx,\bby)\) with \(u_i(\bbx,\bby)>0\). Since prices are finite and \(B_i>0\), some sufficiently small \(t>0\) makes \(t e_i(\bbx,\bby)\le B_i\). Thus buyer \(i\)'s maximum utility, attained at \(z_i^*\), is strictly positive. If \(i\in\mathcal A_0\), then \(u_i\le0\) on all nonnegative bundles, while the zero bundle is affordable and has utility zero. Hence \(u_i(z_i^*)=0\).

If \(\sigma=0\), the zero bundle is affordable, so \(u_i(z_i^*)\ge0\). Were \(u_i(z_i^*)>0\), the bundles \(t z_i^*\), \(t>1\), would remain affordable because \(e_i(z_i^*)\le0\), and their utilities would exceed \(u_i(z_i^*)\). Therefore \(u_i(z_i^*)=0\).

If \(\sigma=-1\), then \(e_i(z_i^*)\le-B_i<0\). A positive utility at \(z_i^*\) would again improve under scaling by any \(t>1\) without losing affordability. If \(u_i(z_i^*)=0\), each \(t z_i^*\), \(t>1\), would be an affordable utility maximizer with strictly smaller expenditure \(t e_i(z_i^*)<e_i(z_i^*)\), contradicting the expenditure-minimality refinement. Hence \(u_i(z_i^*)<0\).
\end{proof}

\begin{proof}[Proof of \cref{thm:sl-publicization-equivalence}]
We first verify that the direct lift preserves every buyer's utility maximization and expenditure minimization. Let
\(\bigl((\bbx_i^*)_i,\bby^*,\bbp^*,(\bbq_i^*)_i,\sigma\bigr)\)
be a signed mixed equilibrium. Set \(\mZ^{h,*}=\bbx_h^*\),
\(\boldsymbol{\lambda}_i^{i,*}=\bbp^*\),
\(\boldsymbol{\lambda}_i^{h,*}=0\) for \(h\ne i\), and
\(\bbr_i^*=\bbq_i^*\). For a nonnegative bundle, write
\(e_i(\bbx,\bby):=\langle\bbp^*,\bbx\rangle+\langle\bbq_i^*,\bby\rangle\)
and
\(\widehat e_i(\mZ,\bby):=\sum_h\langle\boldsymbol{\lambda}_i^{h,*},\mZ^h\rangle+\langle\bbr_i^*,\bby\rangle\). Then
\[
\widehat e_i(\mZ,\bby)=e_i(\mZ^i,\bby),
\qquad
\widehat u_i(\mZ,\bby)=u_i(\mZ^i,\bby).
\]
Every nonnegative mixed bundle \((\bbx,\bby)\) has a publicized lift with \(\mZ^i=\bbx\). Hence the two demand problems have the same attainable utility--expenditure pairs, and the equilibrium condition implies
\[
(\bbx_i^*,\bby^*)\in\widetilde{\mathcal D}_i(\bbp^*,\bbq_i^*,\sigma B_i)
\quad\Longrightarrow\quad
(\mZ^*,\bby^*)\in\widetilde{\mathcal D}_i(\widehat{\boldsymbol{\pi}}_i^*,\sigma B_i)
\qquad(i\in[N]).
\]

We next verify the lifted producer optimality condition. Put \(\bar{\bbx}^*:=\sum_i\bbx_i^*\) and \(\bar{\bbq}^*:=\sum_i\bbq_i^*\). Since \(\sum_i\boldsymbol{\lambda}_i^{h,*}=\bbp^*\) for every block \(h\), mixed producer optimality gives, for every \((\mZ,\bby)\ge0\),
\[
\begin{aligned}
&\sum_h\left\langle\sum_i\boldsymbol{\lambda}_i^{h,*},\mZ^h\right\rangle
 +\left\langle\sum_i\bbr_i^*,\bby\right\rangle-\widehat G(\mZ,\bby)\\
&\qquad=\left\langle\bbp^*,\sum_h\mZ^h\right\rangle
 +\langle\bar{\bbq}^*,\bby\rangle-G\left(\sum_h\mZ^h,\bby\right)\\
&\qquad\le\langle\bbp^*,\bar{\bbx}^*\rangle
 +\langle\bar{\bbq}^*,\bby^*\rangle-G(\bar{\bbx}^*,\bby^*).
\end{aligned}
\]
Equality holds at \((\mZ^*,\bby^*)\), proving publicized producer optimality and the forward implication.

For the reverse implication, begin with a signed publicized equilibrium
\(\bigl((\mZ^*,\bby^*),(\widehat{\boldsymbol{\pi}}_i^*)_i,\sigma\bigr)\), where
\(\widehat{\boldsymbol{\pi}}_i^*=((\boldsymbol{\lambda}_i^{h,*})_h,\bbr_i^*)\).
We first derive the restrictions on prices of blocks irrelevant to buyer \(i\). Write
\(\widehat e_i(\mZ,\bby):=\sum_h\langle\boldsymbol{\lambda}_i^{h,*},\mZ^h\rangle+\langle\bbr_i^*,\bby\rangle\).
For \(h\in[N]\) and \(j\in[M]\), let \(\boldsymbol d^{h,j}\in\mathbb R^{NM}\) be the standard basis vector whose \(j\)-th coordinate in block \(h\) equals \(1\), with all other coordinates equal to \(0\).
For \(h\ne i\) and \(t>0\),
\[
\widehat u_i(\mZ^*+t\boldsymbol d^{h,j},\bby^*)
 =\widehat u_i(\mZ^*,\bby^*),
\qquad
\widehat e_i(\mZ^*+t\boldsymbol d^{h,j},\bby^*)
 =\widehat e_i(\mZ^*,\bby^*)+t\lambda_{ij}^{h,*}.
\]
If \(\lambda_{ij}^{h,*}<0\), this is an affordable utility maximizer of strictly smaller expenditure, a contradiction. If \(Z_j^{h,*}>0\) and \(\lambda_{ij}^{h,*}>0\), the same contradiction follows by replacing \(\mZ^*\) with \(\mZ^*-t\boldsymbol d^{h,j}\) for \(0<t\le Z_j^{h,*}\). Thus
\begin{equation}
\label{eq:app-sl-cross-support}
\lambda_{ij}^{h,*}\ge0,
\qquad
\lambda_{ij}^{h,*}Z_j^{h,*}=0
\quad(i\in[N],\ h\ne i,\ j\in[M]).
\end{equation}
We now express buyer \(i\)'s publicized Lindahl expenditure using her own recipient block. Define
\(
e_i^{\mathrm{pub}}(\bbx,\bby)
:=\langle\boldsymbol{\lambda}_i^{i,*},\bbx\rangle
+\langle\bbr_i^*,\bby\rangle.
\)
For any \((\bbx,\bby)\ge0\), the publicized bundle with \(\mZ^i=\bbx\) and \(\mZ^h=0\) for \(h\ne i\) gives buyer \(i\) utility \(u_i(\bbx,\bby)\) and expenditure \(e_i^{\mathrm{pub}}(\bbx,\bby)\). Moreover, \eqref{eq:app-sl-cross-support} gives
\(
\widehat e_i(\mZ^*,\bby^*)
=e_i^{\mathrm{pub}}(\mZ^{i,*},\bby^*).
\)
In particular, \(e_i^{\mathrm{pub}}(\mZ^{i,*},\bby^*)\le\sigma B_i\). Publicized utility optimality and expenditure minimality give, for every \((\bbx,\bby)\ge0\),
\[
\begin{aligned}
e_i^{\mathrm{pub}}(\bbx,\bby)\le\sigma B_i
&\ \Longrightarrow\ u_i(\bbx,\bby)\le u_i(\mZ^{i,*},\bby^*),\\
e_i^{\mathrm{pub}}(\bbx,\bby)\le\sigma B_i,
\quad u_i(\bbx,\bby)=u_i(\mZ^{i,*},\bby^*)
&\ \Longrightarrow\ e_i^{\mathrm{pub}}(\bbx,\bby)
\ge e_i^{\mathrm{pub}}(\mZ^{i,*},\bby^*).
\end{aligned}
\]

We next verify mixed producer optimality by reconstructing a common private-good price vector from the publicized equilibrium prices. Set
\(\boldsymbol{\Lambda}^{h,*}:=\sum_i\boldsymbol{\lambda}_i^{h,*}\),
\(\bar{\bbr}^*:=\sum_i\bbr_i^*\),
\(\boldsymbol{\xi}^*:=\sum_h\mZ^{h,*}\), and
\(p_j^*:=\max_h\Lambda_j^{h,*}\). For every \(\boldsymbol{\xi}\ge0\), coordinatewise maximization over its nonnegative block decompositions gives
\[
\max_{\substack{\mZ^h\ge0\ (h\in[N])\\
                       \sum_h\mZ^h=\boldsymbol{\xi}}}
\sum_h\langle\boldsymbol{\Lambda}^{h,*},\mZ^h\rangle
=\sum_j p_j^*\xi_j
=\langle\bbp^*,\boldsymbol{\xi}\rangle.
\]
The equilibrium decomposition must attain this maximum at \(\boldsymbol{\xi}^*\); otherwise, replacing it while holding \(\bby^*\) fixed would increase profit without changing production cost. Hence
\[
\sum_h\langle\boldsymbol{\Lambda}^{h,*},\mZ^{h,*}\rangle
=\langle\bbp^*,\boldsymbol{\xi}^*\rangle.
\]
Publicized producer optimality now yields, for all \((\boldsymbol{\xi},\boldsymbol{\eta})\ge0\),
\[
\langle\bbp^*,\boldsymbol{\xi}^*\rangle
+\langle\bar{\bbr}^*,\bby^*\rangle-G(\boldsymbol{\xi}^*,\bby^*)
\ge\langle\bbp^*,\boldsymbol{\xi}\rangle
+\langle\bar{\bbr}^*,\boldsymbol{\eta}\rangle-G(\boldsymbol{\xi},\boldsymbol{\eta}).
\]
This is mixed producer optimality at \((\boldsymbol{\xi}^*,\bby^*)\) for the projected prices \((\bbp^*,\bar{\bbr}^*)\).

Finally, we verify mixed buyer demand at those prices. By \eqref{eq:app-sl-cross-support} and the definition of \(\bbp^*\), for every \(i,j\),
\[
p_j^*-\lambda_{ij}^{i,*}
=(p_j^*-\Lambda_j^{i,*})+\sum_{\ell\ne i}\lambda_{\ell j}^{i,*}\ge0.
\]
Moreover, all terms in
\[
0=\langle\bbp^*,\boldsymbol{\xi}^*\rangle
-\sum_h\langle\boldsymbol{\Lambda}^{h,*},\mZ^{h,*}\rangle
=\sum_{h,j}(p_j^*-\Lambda_j^{h,*})Z_j^{h,*}
\]
are nonnegative. Thus \((p_j^*-\Lambda_j^{i,*})Z_j^{i,*}=0\); combining this with \(\lambda_{\ell j}^{i,*}Z_j^{i,*}=0\) for \(\ell\ne i\) gives
\(
(p_j^*-\lambda_{ij}^{i,*})Z_j^{i,*}=0.
\)
Write \(e_i^{\rm mix}(\bbx,\bby):=\langle\bbp^*,\bbx\rangle+\langle\bbr_i^*,\bby\rangle\). We thus have
\[
e_i^{\mathrm{pub}}(\bbx,\bby)\le e_i^{\rm mix}(\bbx,\bby)
\quad\text{for all }(\bbx,\bby)\ge0,
\qquad
e_i^{\mathrm{pub}}(\mZ^{i,*},\bby^*)=e_i^{\rm mix}(\mZ^{i,*},\bby^*).
\]
Any bundle affordable at the mixed prices also satisfies \(e_i^{\mathrm{pub}}(\bbx,\bby)\le\sigma B_i\), so publicized utility optimality implies mixed utility optimality. For any such bundle attaining the equilibrium utility, publicized expenditure minimality yields
\[
e_i^{\rm mix}(\bbx,\bby)
\ge e_i^{\mathrm{pub}}(\bbx,\bby)
\ge e_i^{\mathrm{pub}}(\mZ^{i,*},\bby^*)
=e_i^{\rm mix}(\mZ^{i,*},\bby^*).
\]
Thus \((\mZ^{i,*},\bby^*)\in\widetilde{\mathcal D}_i(\bbp^*,\bbr_i^*,\sigma B_i)\) for every \(i\). Together with the producer condition, \(\bbx_i^*=\mZ^{i,*}\) and \(\bbq_i^*=\bbr_i^*\) give the claimed mixed equilibrium.
\end{proof}

\begin{definition}[Resource-cost Pareto optimality]
\label{def:sl-resource-cost-po}
A feasible mixed allocation \(((\bbx_i')_i,\bby')\) resource-cost Pareto dominates another feasible mixed allocation \(((\bbx_i)_i,\bby)\) if
\[
u_i(\bbx_i',\bby')\ge u_i(\bbx_i,\bby)\quad\forall i,
\qquad
G\left(\sum_i\bbx_i',\bby'\right)
\le
G\left(\sum_i\bbx_i,\bby\right),
\]
with at least one inequality strict. A feasible allocation is resource-cost Pareto optimal if it is not resource-cost Pareto dominated. For a pure Lindahl economy, resource-cost Pareto dominance and optimality are defined analogously, with the private bundles omitted.
\end{definition}

\begin{theorem}[Resource-cost Pareto optimality]
\label{thm:sl-resource-cost-po}
Every signed mixed Fisher--Lindahl equilibrium is resource-cost Pareto optimal. Equivalently, every signed pure Lindahl equilibrium is resource-cost Pareto optimal.
\end{theorem}

\begin{proof}[Proof of \cref{thm:sl-resource-cost-po}]
Let \((\boldsymbol{\omega}^*,(\boldsymbol{\pi}_i^*)_i,\sigma)\) be a signed pure Lindahl equilibrium and write \(\bar{\boldsymbol{\pi}}^*:=\sum_i\boldsymbol{\pi}_i^*\).  Suppose, toward a contradiction, that some \(\boldsymbol{\omega}\) resource-cost Pareto dominates \(\boldsymbol{\omega}^*\).

Fix buyer \(i\).  Since \(\boldsymbol{\omega}^*\in\widetilde{\mathcal D}_i(\boldsymbol{\pi}_i^*,\sigma B_i)\), the allocation \(\boldsymbol{\omega}^*\) maximizes utility on the budget set and is expenditure-minimal among utility maximizers. If \(u_i(\boldsymbol{\omega})\ge u_i(\boldsymbol{\omega}^*)\) and \(\langle\boldsymbol{\pi}_i^*,\boldsymbol{\omega}\rangle<\langle\boldsymbol{\pi}_i^*,\boldsymbol{\omega}^*\rangle\), then \(\boldsymbol{\omega}\) is affordable and either strictly improves utility or gives the same utility at lower expenditure, a contradiction. Hence
\[
u_i(\boldsymbol{\omega})\ge u_i(\boldsymbol{\omega}^*)
\quad\Longrightarrow\quad
\langle\boldsymbol{\pi}_i^*,\boldsymbol{\omega}\rangle\ge
\langle\boldsymbol{\pi}_i^*,\boldsymbol{\omega}^*\rangle,
\]
with strict inequality if buyer \(i\) is strictly better off. Summing over buyers gives \(\langle\bar{\boldsymbol{\pi}}^*,\boldsymbol{\omega}\rangle\ge\langle\bar{\boldsymbol{\pi}}^*,\boldsymbol{\omega}^*\rangle\), with strict inequality if some buyer is strictly better off.

Producer optimality gives
\[
\langle\bar{\boldsymbol{\pi}}^*,\boldsymbol{\omega}\rangle-G(\boldsymbol{\omega})
\le
\langle\bar{\boldsymbol{\pi}}^*,\boldsymbol{\omega}^*\rangle-G(\boldsymbol{\omega}^*).
\]
Since resource-cost domination requires \(G(\boldsymbol{\omega})\le G(\boldsymbol{\omega}^*)\), the last two displays force equality throughout. Thus no buyer can be strictly better off and production cost cannot be strictly lower, contradicting domination. Therefore pure signed equilibria are resource-cost Pareto optimal.

To establish resource-cost Pareto optimality for signed mixed Fisher--Lindahl equilibria, consider the publicized economy with \(\boldsymbol{\omega}=(\mZ,\bby)\), \(u_i=\widehat u_i\), and \(G=\widehat G\) as in \eqref{eq:sl-publicization-map}. Publicization preserves buyer utilities and production cost and maps signed mixed equilibria to signed pure Lindahl equilibria. Thus, any resource-cost Pareto improvement over a signed mixed equilibrium would induce one over a signed pure Lindahl equilibrium, contradicting the Pareto optimality established above.
\end{proof}

\subsection{Positive and negative support results}
\label{subsec:app-sl-positive-negative}

For the positive characterization it is convenient to work directly in the publicized allocation space, identified with a mixed allocation \(a=((\bbx_i)_i,\bby)\), and to use the extended allocation-space production cost \(G^{\rm ext}\) from \eqref{eq:sl-neg-allocation-production-functional}.
Its effective domain is \(\mathcal D_G\). For each buyer \(i\), let \(U_i(a):=u_i(\bbx_i,\bby)\); when a supergradient of \(U_i\) is used below, it is understood as a vector in the full publicized allocation space.
\begin{lemma}[Positive-program first-order system]
\label{lem:sl-positive-kkt}
Assume the positive relative-interior qualification \eqref{eq:sl-positive-ri-cq}. Let \(a^*=((\bbx_i^*)_i,\bby^*)\) be feasible for Program~\eqref{eq:sl-pos-program} and satisfy \(u_i(\bbx_i^*,\bby^*)>0\) for every \(i\in\mathcal A_+\). Set \(w_i^*:=B_i/u_i(\bbx_i^*,\bby^*)\).
Then \(a^*\) solves Program~\eqref{eq:sl-pos-program} if and only if there exist
\begin{itemize}
\item a constrained publicized producer support vector \(\boldsymbol{\Pi}^*\in\partial G^{\rm ext}(a^*)\);
\item supergradients \(\widehat{\bbg}_i^*\in\partial^+U_i(a^*)\) for \(i\in\mathcal A_+\);
\item normal vectors \(\boldsymbol{\nu}_r^*\in N_{\mathcal D_r^0}(a^*)\) for \(r\in\mathcal A_0\); \end{itemize}
such that
\begin{equation}
\label{eq:app-sl-pos-kkt-aggregate}
 \boldsymbol{\Pi}^* - \sum_{i\in\mathcal A_+}w_i^*\widehat{\bbg}_i^* + \sum_{r\in\mathcal A_0}\boldsymbol{\nu}_r^* =0.
\end{equation}
\end{lemma}

\begin{proof}
Using the extended-value convention in Program~\eqref{eq:sl-pos-program}, the program can be written as the unconstrained convex minimization of
\[  G^{\rm ext}(a) - \sum_{i\in\mathcal A_+}B_i\log U_i(a) + \sum_{r\in\mathcal A_0}I_{\mathcal D_r^0}(a). \]
The effective domains of these terms are respectively \(\mathcal D_G\), \(\mathcal D_i^+\) for \(i\in\mathcal A_+\), and \(\mathcal D_r^0\) for \(r\in\mathcal A_0\). Hence \eqref{eq:sl-positive-ri-cq} is exactly the standard common-relative-interior qualification for the finite-dimensional subdifferential sum rule.
At a point with \(U_i(a^*)>0\), the exact composition rule gives \[  \partial[-B_i\log U_i](a^*) = -w_i^*\partial^+U_i(a^*). \]
Moreover, \(\partial I_{\mathcal D_r^0}(a^*)=N_{\mathcal D_r^0}(a^*)\).
Fermat's rule therefore gives exactly \eqref{eq:app-sl-pos-kkt-aggregate}. Conversely, because the program is convex, the same inclusion is sufficient for global optimality.
\end{proof}

\begin{proof}[Proof of \cref{thm:sl-positive-characterization}]
From planner optimum to equilibrium, we verify producer support and buyer demand. Let \(a^*=((\bbx_i^*)_i,\bby^*)\) solve Program~\eqref{eq:sl-pos-program}, and put \(w_i^*:=B_i/U_i(a^*)\) for \(i\in\mathcal A_+\). By \cref{lem:sl-positive-kkt}, choose \(\boldsymbol{\Pi}^*\in\partial G^{\rm ext}(a^*)\), \(\widehat{\bbg}_i^*\in\partial^+U_i(a^*)\), and \(\boldsymbol{\nu}_r^*\in N_{\mathcal D_r^0}(a^*)\) satisfying \eqref{eq:app-sl-pos-kkt-aggregate}. Define
\[
\boldsymbol{\pi}_i^*:=w_i^*\widehat{\bbg}_i^*
\quad(i\in\mathcal A_+),\qquad
\boldsymbol{\pi}_r^*:=-\boldsymbol{\nu}_r^*
\quad(r\in\mathcal A_0),\qquad
\sum_{h=1}^N\boldsymbol{\pi}_h^*
=\boldsymbol{\Pi}^*\in\partial G^{\rm ext}(a^*).
\]
The last inclusion follows from the planner KKT system and implies producer optimality. For \(i\in\mathcal A_+\), homogeneity and supergradient support give, for every \(a\ge0\),
\[
\langle\boldsymbol{\pi}_i^*,a^*\rangle=B_i,\qquad
U_i(a)\le\langle\widehat{\bbg}_i^*,a\rangle
=\frac{\langle\boldsymbol{\pi}_i^*,a\rangle}{w_i^*}.
\]
Consequently,
\[
\begin{aligned}
\langle\boldsymbol{\pi}_i^*,a\rangle\le B_i
&\ \Longrightarrow\ U_i(a)\le U_i(a^*),\\
\langle\boldsymbol{\pi}_i^*,a\rangle\le B_i,\quad U_i(a)=U_i(a^*)
&\ \Longrightarrow\ \langle\boldsymbol{\pi}_i^*,a\rangle=B_i.
\end{aligned}
\]
For \(r\in\mathcal A_0\), \(U_r\le0\), \(a^*\in\mathcal D_r^0\), and \(\mathcal D_r^0\) is a cone.
Since \(D_r^0\) is a convex cone containing \(a^*\), both \(0\) and \(2a^*\) belong to \(D_r^0\). Applying the normal-cone inequality \(\langle \nu_r^*,a-a^*\rangle\leq 0\) at \(a=0\) and \(a=2a^*\) yields \(-\langle \nu_r^*,a^*\rangle\leq 0\) and \(\langle \nu_r^*,a^*\rangle\leq 0\), respectively; hence
\[
U_r(a^*)=0,\qquad
\langle\boldsymbol{\pi}_r^*,a^*\rangle=0\le B_r,\qquad
\langle\boldsymbol{\pi}_r^*,a\rangle
-\langle\boldsymbol{\pi}_r^*,a^*\rangle
=-\langle\boldsymbol{\nu}_r^*,a-a^*\rangle\ge0
\quad(a\in\mathcal D_r^0).
\]
Thus every buyer has an expenditure-minimal utility-maximizing bundle at \(a^*\). Together with producer optimality, this is a positive signed pure Lindahl equilibrium; applying \cref{thm:sl-publicization-equivalence} then gives the mixed-good equilibrium.

Conversely, we reconstruct \eqref{eq:app-sl-pos-kkt-aggregate} directly from the buyer and producer optimality conditions of a positive signed mixed-good equilibrium \(a^*=((\bbx_i^*)_i,\bby^*)\), supported by prices \((\bbp^*,(\bbq_i^*)_i)\). By \cref{lem:sl-demand-signs}, \(U_i(a^*)>0\) for \(i\in\mathcal A_+\) and \(U_r(a^*)=0\) for \(r\in\mathcal A_0\). Set \(w_i^*:=B_i/U_i(a^*)\) for \(i\in\mathcal A_+\). To express the mixed optimality conditions in the full allocation space used by the planner, we represent each buyer's mixed expenditure function by its coefficient vector \(\boldsymbol{\pi}_i^*\), defined as

\[
(\boldsymbol{\pi}_i^*)^{x_h}
=\begin{cases}\bbp^*,&h=i,\\0,&h\ne i,\end{cases}
\qquad
(\boldsymbol{\pi}_i^*)^y=\bbq_i^*,
\qquad
\langle\boldsymbol{\pi}_i^*,a\rangle
=\langle\bbp^*,\bbx_i\rangle+\langle\bbq_i^*,\bby\rangle.
\]
For producer support, put \(\boldsymbol{\Pi}^*:=\sum_i\boldsymbol{\pi}_i^*\). Mixed profit maximization gives
\begin{equation}
\label{eq:app-sl-pos-producer-certificate}
\langle\boldsymbol{\Pi}^*,a\rangle
=\langle\bbp^*,\bar{\bbx}\rangle
+\left\langle\sum_i\bbq_i^*,\bby\right\rangle
\quad(a\ge0),
\qquad
\boldsymbol{\Pi}^*\in\partial G^{\rm ext}(a^*).
\end{equation}
For \(i\in\mathcal A_+\), we recover a utility supergradient from mixed buyer optimality. Since \(U_i(a)=u_i(\bbx_i,\bby)\) and \(\langle\boldsymbol{\pi}_i^*,a\rangle=\langle\bbp^*,\bbx_i\rangle+\langle\bbq_i^*,\bby\rangle\), expressing the buyer's problem in the full allocation space does not change its utility or expenditure.
Homogeneity and \(U_i(a^*)>0\) force \(\langle\boldsymbol{\pi}_i^*,a^*\rangle=B_i\), since otherwise some \(t>1\) makes \(ta^*\) affordable with \(U_i(ta^*)=tU_i(a^*)>U_i(a^*)\). A sufficiently small \(a\gg0\) satisfies \(\langle\boldsymbol{\pi}_i^*,a\rangle<B_i\); hence buyer KKT gives \(\alpha_i\ge0\) such that
\begin{equation}
\label{eq:app-sl-pos-buyer-support}
U_i(a)\le U_i(a^*)+
\alpha_i\langle\boldsymbol{\pi}_i^*,a-a^*\rangle
\qquad(a\ge0).
\end{equation}
Thus \(\widehat{\bbg}_i^*:=\alpha_i\boldsymbol{\pi}_i^*\) is a supergradient on the nonnegative allocation space. Evaluating \eqref{eq:app-sl-pos-buyer-support} at \(0\) and \(2a^*\) gives
\[
\widehat{\bbg}_i^*\in\partial^+U_i(a^*),\qquad
U_i(a^*)=\langle\widehat{\bbg}_i^*,a^*\rangle
=\alpha_i B_i,\qquad
\alpha_i=\frac1{w_i^*},
\qquad
w_i^*\widehat{\bbg}_i^*=\boldsymbol{\pi}_i^*.
\]

For \(r\in\mathcal A_0\), we show that \(-\boldsymbol{\pi}_r^*\) belongs to the normal cone of \(\mathcal D_r^0=\{a\ge0:U_r(a)=0\}\) at \(a^*\). Since \(0,a^*\in\mathcal D_r^0\), expenditure minimality gives \(\langle\boldsymbol{\pi}_r^*,a^*\rangle\le0\). If \(a\in\mathcal D_r^0\) had \(\langle\boldsymbol{\pi}_r^*,a\rangle<0\), then \(ta\in\mathcal D_r^0\) and \(\langle\boldsymbol{\pi}_r^*,ta\rangle=t\langle\boldsymbol{\pi}_r^*,a\rangle\to-\infty\), contradicting expenditure minimality. Hence
\[
\langle\boldsymbol{\pi}_r^*,a^*\rangle=0
\le\langle\boldsymbol{\pi}_r^*,a\rangle
\qquad(a\in\mathcal D_r^0).
\]
Therefore \(\boldsymbol{\nu}_r^*:=-\boldsymbol{\pi}_r^*\) satisfies \(\langle\boldsymbol{\nu}_r^*,a-a^*\rangle\le0\) for every \(a\in\mathcal D_r^0\), i.e., \(\boldsymbol{\nu}_r^*\in N_{\mathcal D_r^0}(a^*)\).

Finally, the reconstructed vectors satisfy
\[
\boldsymbol{\Pi}^*
-\sum_{i\in\mathcal A_+}w_i^*\widehat{\bbg}_i^*
+\sum_{r\in\mathcal A_0}\boldsymbol{\nu}_r^*
=\sum_i\boldsymbol{\pi}_i^*
-\sum_{i\in\mathcal A_+}\boldsymbol{\pi}_i^*
-\sum_{r\in\mathcal A_0}\boldsymbol{\pi}_r^*
=0.
\]
This is \eqref{eq:app-sl-pos-kkt-aggregate}, so \cref{lem:sl-positive-kkt} gives that \(a^*\) solves Program~\eqref{eq:sl-pos-program}.
\end{proof}

\paragraph{Verification of Example~\ref{ex:sl-positive-backbone}.}
Both buyers have positive potential. The positive relative-interior qualification also holds. For any sufficiently small \(\varepsilon>0\), take \(\widetilde{\bbx}_1=(2\varepsilon,\varepsilon)\), \(\widetilde{\bbx}_2=(\varepsilon,\varepsilon)\), and \(\widetilde y=\varepsilon\). All allocation coordinates are strictly positive, the production constraint is strict whenever \((2\varepsilon+\varepsilon)+8(\varepsilon+\varepsilon)+\varepsilon=20\varepsilon<1\), and \(u_1(\widetilde{\bbx}_1,\widetilde y) = u_2(\widetilde{\bbx}_2,\widetilde y) = \varepsilon>0\). Hence this point belongs to \(\operatorname{ri}(\mathcal D_G) \cap\operatorname{ri}(\mathcal D_1^+) \cap\operatorname{ri}(\mathcal D_2^+)\). Thus \(\mathcal A_+=\{1,2\}\), \(\mathcal A_0=\emptyset\), and \eqref{eq:sl-positive-ri-cq} holds.

We first solve the positive planner program. Let \(s:=u_1(\bbx_1,y)>0\) and \(t:=u_2(\bbx_2,y)>0\). Then \(x_{11}=s+y\), \(x_{22}\ge t/2\), and \(y\ge t\). Feasibility therefore implies
\(
1\ge \bar x_1+8\bar x_2+y
\ge s+2y+8x_{22}
\ge s+6t.
\)
Conversely, every \(s,t>0\) with \(s+6t\le1\) is attained by setting \(y=t\), \(x_{11}=s+t\), \(x_{22}=t/2\), and \(x_{12}=x_{21}=0\). Hence the planner problem reduces to
\[
\max_{s,t>0}\{\log s+\log t:s+6t\le1\}.
\]
Its unique solution is \(s^*=1/2\) and \(t^*=1/12\). Equality in the preceding feasibility bounds then gives \(y^*=1/12\), \(x_{22}^*=1/24\), \(x_{11}^*=7/12\), and \(x_{12}^*=x_{21}^*=0\).

We next verify buyer optimality at \(\bbp^*=(2,16)\), \(q_1^*=-2\), and \(q_2^*=4\). For buyer \(1\), affordability implies
\(
2x_{11}+16x_{12}-2y
=
2u_1(\bbx_1,y)+16x_{12}
\le1,
\)
and therefore \(u_1(\bbx_1,y)\le1/2\). The proposed bundle attains utility \(1/2\). Any utility maximizer must have \(x_{12}=0\), and hence expenditure exactly \(1\), so \((\bbx_1^*,y^*)\in\widetilde{\mathcal D}_1(\bbp^*,q_1^*,1)\).
For buyer \(2\), let \(t=u_2(\bbx_2,y)\). Since \(x_{22}\ge t/2\) and \(y\ge t\), affordability gives
\(
1\ge2x_{21}+16x_{22}+4y\ge12t.
\)
Thus \(u_2(\bbx_2,y)\le1/12\). The proposed bundle attains \(1/12\), and equality requires \(x_{21}=0\), \(x_{22}=1/24\), and \(y=1/12\). Hence it is also expenditure-minimal, so \((\bbx_2^*,y^*)\in\widetilde{\mathcal D}_2(\bbp^*,q_2^*,1)\).

Finally, the aggregate public price is \(\bar q^*=q_1^*+q_2^*=2\). For every \((\bar x_1,\bar x_2,y)\ge0\) with \(G(\bar x_1,\bar x_2,y)<+\infty\), producer revenue satisfies
\(
2\bar x_1+16\bar x_2+2y
=
2(\bar x_1+8\bar x_2+y)
\le2.
\)
At the proposed allocation, \(\bar x_1^*+8\bar x_2^*+y^*=1\), so this upper bound is attained. The producer therefore maximizes profit, and the proposed allocation and prices form a signed mixed Fisher--Lindahl equilibrium with \(\sigma=+1\). \qed

\paragraph{Negative support characterization} The following two auxiliary lemmas provide the producer- and buyer-side conditions used in the proof of \cref{thm:sl-negative-characterization}. \Cref{lem:sl-neg-price-representation} translates the subgradient condition for \(G^{\rm ext}\) into mixed-price support conditions, while \cref{lem:sl-negative-demand-support} uses concavity and degree-one homogeneity to derive budget equality and a utility supergradient from negative-income buyer demand.

Recall that
$
G^{\rm ext}\bigl((\bbx_i)_i,\bby\bigr)
:=
G\left(\sum_{i=1}^N\bbx_i,\bby\right)
+
I_{\R_+^{NM+K}}\bigl((\bbx_i)_i,\bby\bigr).
$
In contrast, \(G+I_{\mathbb R_+^{M+K}}\) is defined on the aggregate production space \(\mathbb R^{M+K}\) and imposes nonnegativity on \((\bar{\bbx},\bby)\), whereas \(G^{\rm ext}\) is defined on the full allocation space \(\mathbb R^{NM+K}\) and imposes nonnegativity separately on each private bundle \(\bbx_i\) and the public bundle \(\bby\).

\begin{lemma}[Price representation of first-order support]
\label{lem:sl-neg-price-representation}
Let \(a^*=((\bbx_i^*)_i,\bby^*)\) be feasible and satisfy \(u_i(\bbx_i^*,\bby^*)<0\) for every \(i\in[N]\), and write \(w_i^*:=B_i/[-u_i(\bbx_i^*,\bby^*)]\). Then \(a^*\) is a first-order support point of Program~\eqref{eq:sl-neg-program} if and only if there exist supergradients \((\bbg_i^{x,*},\bbg_i^{y,*})\in\partial^+u_i(\bbx_i^*,\bby^*)\) and a vector \(\widehat{\bbp}^*\in\R^M\) such that
\begin{equation}
\label{eq:sl-neg-kkt-mixed-private}
\widehat{\bbp}^*-w_i^*\bbg_i^{x,*}\in\R_+^M,
\qquad
\left\langle\widehat{\bbp}^*-w_i^*\bbg_i^{x,*},\bbx_i^*\right\rangle=0
\quad\forall i\in[N],
\end{equation}
and
\begin{equation}
\label{eq:sl-neg-kkt-mixed-public}
\left(\widehat{\bbp}^*,\sum_{i=1}^Nw_i^*\bbg_i^{y,*}\right)
\in
\partial\!\left(G+I_{\R_+^{M+K}}\right)(\bar{\bbx}^*,\bby^*).
\end{equation}
Thus the common private vector \(\widehat{\bbp}^*\) is reconstructed from the aggregate-production structure of \(G^{\rm ext}\).
\end{lemma}

\begin{proof}[Proof of \cref{lem:sl-neg-price-representation}]

We first establish an auxiliary characterization of \(\partial G^{\rm ext}(a^*)\), which will then be used to derive the price representation of first-order support.
By \cref{def:sl-neg-kkt-support-point}, the first-order support condition \eqref{eq:sl-neg-abstract-kkt-support} requires the vector of weighted utility supergradients to belong to \(\partial G^{\rm ext}(a^*)\).
Fix a feasible \(a^*=((\bbx_i^*)_i,\bby^*)\), put \(\bar{\bbx}^*:=\sum_i\bbx_i^*\), and let
\(
\boldsymbol{s}=((\boldsymbol{s}_i)_{i=1}^N,\boldsymbol{t})\in\R^{NM+K}.
\)
Working directly in the mixed economy, we recover a common private-good price through an allocation–aggregation structure also present in publicization.
The claim is that \(\boldsymbol{s}\in\partial G^{\rm ext}(a^*)\) if and only if the vector defined by
\begin{equation}
\label{eq:app-sl-neg-p-from-full-subgrad}
p_j:=\max_{i\in[N]}s_{ij}\qquad(j\in[M]),
\end{equation}
satisfies the coordinatewise inequalities and complementary slackness conditions
\begin{equation}
\label{eq:app-sl-neg-full-subgrad-private}
\bbp-\boldsymbol{s}_i\in\R_+^M,
\qquad
\langle\bbp-\boldsymbol{s}_i,\bbx_i^*\rangle=0
\quad(i\in[N]),
\end{equation}
and the aggregate condition
\begin{equation}
\label{eq:app-sl-neg-full-subgrad-aggregate}
(\bbp,\boldsymbol{t})\in\partial\!\left(G+I_{\R_+^{M+K}}\right)(\bar{\bbx}^*,\bby^*).
\end{equation}

For necessity, assume \(\boldsymbol{s}\in\partial G^{\rm ext}(a^*)\). Applying the subgradient inequality to every nonnegative decomposition \(\bar{\bbx}^*=\sum_i\bbx_i\) with \(\bby=\bby^*\) shows that \((\bbx_i^*)_i\) maximizes \(\sum_i\langle\boldsymbol{s}_i,\bbx_i\rangle\) over those decompositions. Taking the maximum coordinatewise gives
\begin{equation}
\label{eq:app-sl-neg-full-subgrad-revenue-equality}
\begin{aligned}
\sum_i\langle\boldsymbol{s}_i,\bbx_i^*\rangle
&=\max_{\substack{\bbx_i\ge0\\\sum_i\bbx_i=\bar{\bbx}^*}}
\sum_i\langle\boldsymbol{s}_i,\bbx_i\rangle
=\sum_{j=1}^M p_j\bar x_j^*
=\langle\bbp,\bar{\bbx}^*\rangle.
\end{aligned}
\end{equation}
Since \(\bbp-\boldsymbol{s}_i\ge0\) by \eqref{eq:app-sl-neg-p-from-full-subgrad} and \(\sum_i\langle\bbp-\boldsymbol{s}_i,\bbx_i^*\rangle=0\), each term vanishes; this is \eqref{eq:app-sl-neg-full-subgrad-private}.
To prove \eqref{eq:app-sl-neg-full-subgrad-aggregate}, fix \((\boldsymbol{\xi},\boldsymbol{\eta})\ge0\) and choose a decomposition \(\sum_i\boldsymbol{\xi}_i=\boldsymbol{\xi}\) with \(\sum_i\langle\boldsymbol{s}_i,\boldsymbol{\xi}_i\rangle=\langle\bbp,\boldsymbol{\xi}\rangle\), assigning each \(\xi_j\) to an index \(i\) attaining \(p_j\). The subgradient inequality and \eqref{eq:app-sl-neg-full-subgrad-revenue-equality} give
\[
G(\boldsymbol{\xi},\boldsymbol{\eta})
\ge
G(\bar{\bbx}^*,\bby^*)
+\langle\bbp,\boldsymbol{\xi}-\bar{\bbx}^*\rangle
+\langle\boldsymbol{t},\boldsymbol{\eta}-\bby^*\rangle.
\]
Hence \((\bbp,\boldsymbol{t})\in\partial(G+I_{\R_+^{M+K}})(\bar{\bbx}^*,\bby^*)\), as in \eqref{eq:app-sl-neg-full-subgrad-aggregate}.

For sufficiency, assume \eqref{eq:app-sl-neg-full-subgrad-private}--\eqref{eq:app-sl-neg-full-subgrad-aggregate}. For \(a=((\bbx_i)_i,\bby)\) in the domain of \(G^{\rm ext}\), these conditions imply
\[
\begin{aligned}
G^{\rm ext}(a)-G^{\rm ext}(a^*)
&\ge\left\langle\bbp,\sum_i\bbx_i-\bar{\bbx}^*\right\rangle
+\langle\boldsymbol{t},\bby-\bby^*\rangle\\
&=\sum_i\langle\boldsymbol{s}_i,\bbx_i-\bbx_i^*\rangle
+\langle\boldsymbol{t},\bby-\bby^*\rangle
+\sum_i\langle\bbp-\boldsymbol{s}_i,\bbx_i\rangle\\
&\ge\sum_i\langle\boldsymbol{s}_i,\bbx_i-\bbx_i^*\rangle
+\langle\boldsymbol{t},\bby-\bby^*\rangle.
\end{aligned}
\]
The inequality is automatic outside that domain, so \(\boldsymbol{s}\in\partial G^{\rm ext}(a^*)\).

Substituting \(s_i=w_i^*g_i^{x,*}\) and \(t=\sum_{i=1}^N w_i^*g_i^{y,*}\) in this characterization, we obtain the equivalence between the first-order support condition \eqref{eq:sl-neg-abstract-kkt-support} and the price conditions \eqref{eq:sl-neg-kkt-mixed-private}--\eqref{eq:sl-neg-kkt-mixed-public}, as claimed.
\end{proof}

\begin{lemma}[Automatic first-order support of negative demand]
\label{lem:sl-negative-demand-support}
Let \(u:\R_+^d\to\R\) be continuous, concave, and homogeneous of degree one. Let \(B>0\), let \(\boldsymbol{a}\in\R^d\) be finite, and suppose \(\boldsymbol{z}^*\) maximizes \(u\) over \(\{\boldsymbol{z}\ge0:\langle\boldsymbol{a},\boldsymbol{z}\rangle\le-B\}\) with \(u(\boldsymbol{z}^*)<0\). Then the budget binds,
\[
\langle\boldsymbol{a},\boldsymbol{z}^*\rangle=-B,
\]
and, with \(\tau:=-u(\boldsymbol{z}^*)/B>0\),
\[
\tau\boldsymbol{a}\in\partial^+u(\boldsymbol{z}^*).
\]
Equivalently, if \(w:=B/[-u(\boldsymbol{z}^*)]=1/\tau\), then \(\boldsymbol{a}=w\boldsymbol{g}\) for the supporting supergradient \(\boldsymbol{g}:=\tau\boldsymbol{a}\).
\end{lemma}

\begin{proof}
We first prove budget equality. If \(c^*:=\langle\boldsymbol{a},\boldsymbol{z}^*\rangle<-B\), then \(t:=-B/c^*\in(0,1)\) satisfies \(\langle\boldsymbol{a},t\boldsymbol{z}^*\rangle=-B\) and \(u(t\boldsymbol{z}^*)=t u(\boldsymbol{z}^*)>u(\boldsymbol{z}^*)\), contradicting optimality. Hence \(c^*=-B\).

We next establish \(u(\boldsymbol{z})\le\tau\langle\boldsymbol{a},\boldsymbol{z}\rangle\) for all \(\boldsymbol{z}\ge0\). Put \(c:=\langle\boldsymbol{a},\boldsymbol{z}\rangle\). If \(c<0\), set \(t:=B/(-c)>0\). Then \(\langle\boldsymbol{a},t\boldsymbol{z}\rangle=-B\), and optimality gives
\[
u(\boldsymbol{z})\le\frac{u(\boldsymbol{z}^*)}{t}=\tau c.
\]
If \(c\ge0\), choose \(\varepsilon>0\) with \(\varepsilon c<B\) and set \(t:=B/(B-\varepsilon c)\). Then \(\langle\boldsymbol{a},t(\boldsymbol{z}^*+\varepsilon\boldsymbol{z})\rangle=-B\). Superadditivity of the concave homogeneous \(u\), followed by optimality, gives
\[
u(\boldsymbol{z}^*)+\varepsilon u(\boldsymbol{z})
\le u(\boldsymbol{z}^*+\varepsilon\boldsymbol{z})
\le\frac{u(\boldsymbol{z}^*)}{t}
=u(\boldsymbol{z}^*)+\varepsilon\tau c.
\]
Thus \(u(\boldsymbol{z})\le\tau c\) in both cases. Since \(u(\boldsymbol{z}^*)=\tau\langle\boldsymbol{a},\boldsymbol{z}^*\rangle\),
\[
u(\boldsymbol{z})\le\tau\langle\boldsymbol{a},\boldsymbol{z}\rangle
=u(\boldsymbol{z}^*)+\langle\tau\boldsymbol{a},\boldsymbol{z}-\boldsymbol{z}^*\rangle
\qquad(\boldsymbol{z}\ge0),
\]
and therefore \(\tau\boldsymbol{a}\in\partial^+u(\boldsymbol{z}^*)\).
\end{proof}

\begin{proof}[Proof of \cref{thm:sl-negative-characterization}]
From first-order support conditions to equilibrium, we construct prices satisfying producer support and negative-income buyer demand. Let \(a^*=((\bbx_i^*)_i,\bby^*)\) be a first-order support point. By \cref{lem:sl-neg-price-representation}, choose \((\bbg_i^{x,*},\bbg_i^{y,*})\in\partial^+u_i(\bbx_i^*,\bby^*)\) and \(\widehat{\bbp}^*\) satisfying \eqref{eq:sl-neg-kkt-mixed-private}--\eqref{eq:sl-neg-kkt-mixed-public}. Define \(\bbp^*:=\widehat{\bbp}^*\), \(\bbq_i^*:=w_i^*\bbg_i^{y,*}\), \(\bar{\bbq}^*:=\sum_i\bbq_i^*\), and \(e_i(\bbx,\bby):=\langle\bbp^*,\bbx\rangle+\langle\bbq_i^*,\bby\rangle\). Then
\[
(\bbp^*,\bar{\bbq}^*)
=\left(\widehat{\bbp}^*,\sum_iw_i^*\bbg_i^{y,*}\right)
\in\partial\!\left(G+I_{\R_+^{M+K}}\right)(\bar{\bbx}^*,\bby^*),
\]
which is producer profit maximization.
For buyer \(i\), set \(\bbr_i^{x,*}:=\bbp^*-w_i^*\bbg_i^{x,*}\). By \eqref{eq:sl-neg-kkt-mixed-private}, \(\bbr_i^{x,*}\ge0\) and \(\langle\bbr_i^{x,*},\bbx_i^*\rangle=0\). Euler's identity gives the budget equality
\[
e_i(\bbx_i^*,\bby^*)
=w_i^*\bigl(\langle\bbg_i^{x,*},\bbx_i^*\rangle
+\langle\bbg_i^{y,*},\bby^*\rangle\bigr)
=w_i^*u_i(\bbx_i^*,\bby^*)=-B_i.
\]
For every \((\bbx,\bby)\ge0\), supergradient support and \(\bbr_i^{x,*}\ge0\) yield
\[
u_i(\bbx,\bby)
\le\langle\bbg_i^{x,*},\bbx\rangle+\langle\bbg_i^{y,*},\bby\rangle
=\frac{e_i(\bbx,\bby)-\langle\bbr_i^{x,*},\bbx\rangle}{w_i^*}
\le\frac{e_i(\bbx,\bby)}{w_i^*}.
\]
Consequently,
\[
\begin{aligned}
e_i(\bbx,\bby)\le-B_i
&\ \Longrightarrow\ u_i(\bbx,\bby)\le u_i(\bbx_i^*,\bby^*),\\
e_i(\bbx,\bby)\le-B_i,\quad u_i(\bbx,\bby)=u_i(\bbx_i^*,\bby^*)
&\ \Longrightarrow\ e_i(\bbx,\bby)=-B_i.
\end{aligned}
\]
Thus \((\bbx_i^*,\bby^*)\in\widetilde{\mathcal D}_i(\bbp^*,\bbq_i^*,-B_i)\) for every \(i\), and the prices form a negative signed mixed equilibrium.

For equilibrium to first-order support conditions, we verify \eqref{eq:sl-neg-kkt-mixed-private}--\eqref{eq:sl-neg-kkt-mixed-public}. Let \(((\bbx_i^*)_i,\bby^*,\bbp^*,(\bbq_i^*)_i,-1)\) be a signed mixed equilibrium. By \cref{lem:sl-demand-signs}, \(u_i(\bbx_i^*,\bby^*)<0\), so \(w_i^*:=B_i/[-u_i(\bbx_i^*,\bby^*)]>0\). Applying \cref{lem:sl-negative-demand-support} to \((u_i,(\bbp^*,\bbq_i^*),B_i)\) gives
\[
\langle\bbp^*,\bbx_i^*\rangle+\langle\bbq_i^*,\bby^*\rangle=-B_i,\qquad
(\bbg_i^{x,*},\bbg_i^{y,*})
:=\frac{1}{w_i^*}(\bbp^*,\bbq_i^*)
\in\partial^+u_i(\bbx_i^*,\bby^*).
\]
Hence \(\bbp^*-w_i^*\bbg_i^{x,*}=0\), which satisfies \eqref{eq:sl-neg-kkt-mixed-private}. Producer optimality, with \(\bar{\bbq}^*:=\sum_i\bbq_i^*\), gives
\[
(\bbp^*,\bar{\bbq}^*)\in
\partial\!\left(G+I_{\R_+^{M+K}}\right)(\bar{\bbx}^*,\bby^*),
\qquad
\bar{\bbq}^*=\sum_i w_i^*\bbg_i^{y,*}.
\]
Thus \eqref{eq:sl-neg-kkt-mixed-private}--\eqref{eq:sl-neg-kkt-mixed-public} hold, and \cref{lem:sl-neg-price-representation} yields \eqref{eq:sl-neg-abstract-kkt-support}.
\end{proof}

\subsection{Zero-Income Characterization}
\label{subsec:app-sl-nonexistence}

\begin{proof}[Proof of \cref{thm:sl-zero-income-characterization}]
For necessity, suppose that
\(
\bigl((\bbx_i^*)_{i\in[N]},\bby^*,\bbp,(\bbq_i)_{i\in[N]},0\bigr)
\)
is a signed mixed Fisher--Lindahl equilibrium. By \cref{lem:sl-demand-signs}, every buyer has zero utility. Since the zero bundle is a zero-utility maximizer with expenditure zero, expenditure minimality gives equilibrium expenditure at most zero; it cannot be strictly negative, because positive scaling would preserve zero utility and drive expenditure to \(-\infty\). Hence
\(
\langle\bbp,\bbx_i^*\rangle+\langle\bbq_i,\bby^*\rangle=0.
\)
Any positive-utility bundle must have strictly positive expenditure, or it would be affordable at zero income. Likewise, every zero-utility bundle must have nonnegative expenditure, since a zero-utility bundle with negative expenditure could be scaled to make expenditure unbounded below among utility maximizers. Producer optimality is equivalent to \eqref{eq:appendix-zero-income}, thus establishes the forward direction.

Conversely, suppose that some given allocation and prices satisfy the stated conditions, so each candidate bundle is affordable and yields zero utility. The buyer-side conditions imply that no affordable bundle yields positive utility and that every affordable zero-utility bundle has zero expenditure. Thus each candidate bundle is an expenditure-minimal utility maximizer, while the aggregate subgradient condition ensures producer profit maximization. Consequently, the allocation and prices constitute a zero-income signed mixed Fisher--Lindahl equilibrium.
\end{proof}

\end{document}